\documentclass[12pt]{article}
 
\usepackage[margin=1in]{geometry} 
\usepackage{amsmath,amsthm,amssymb,scrextend}
\usepackage{fancyhdr}
\usepackage[svgnames]{xcolor}
\usepackage{tikz}
\usepackage{tikz-cd}
\usepackage{pgfplots}
\usepackage{amsmath}
\usepackage[mathscr]{euscript}
 \let\mathscr\relax% just so we can load this and rsfs
\usepackage[scr]{rsfso}
\usepackage{amsthm}
\usepackage{amssymb}
\usepackage{mathtools}
\usepackage{multicol}
\usepackage[colorlinks=true, pdfstartview=FitV, linkcolor=blue,
citecolor=blue, urlcolor=blue]{hyperref}

\usepackage[T1]{fontenc}
\usepackage[utf8]{inputenc}
\usepackage{multicol}
\usepackage{tikz}
\usetikzlibrary{shapes.geometric}
\usetikzlibrary{fit}
\usetikzlibrary{graphs}

\DeclareMathOperator{\dom}{dom}

\newtheorem{remark}{Remark}
\newtheorem{proposition}{Proposition}
\newtheorem{definition}{Definition}
\newtheorem{theorem}{Theorem}[section]

\newtheorem{corollary}{Corollary}[theorem]
\newtheorem{lemma}[theorem]{Lemma}
\newtheorem{observation}[theorem]{Observation}
\begin{document}

% ********* myexample **********
%  A custom example environment. I think that the main feature is that it finishes with a box, so that it is clear where the example ends.
\newcounter{ourexamplecounter}
\newenvironment{myexample}{
\medskip
\refstepcounter{ourexamplecounter}
\smallskip\noindent{\textbf{{Example \arabic{ourexamplecounter}. }}}}{
$\Box$ \smallskip 
}

\title{
    Alice, Bob, and Relational Structures
}
%\author{Omid Yaghoubi\\o.yaghoubi@uw.edu.pl \and Thomas Filasto\\thomas.filasto@ens-lyon.fr \\ \and Rafa\l{} Stefa\'nski \\rafal.stefanski@mimuw.edu.pl}
\author{Omid Yaghoubi\\o.yaghoubi@uw.edu.pl \and Thomas Filasto\\thomas.filasto@ens-lyon.fr}
\lhead{
    Alice, Bob, and Relational Structures
}
%\chead{}
\rhead{\today}
 
\maketitle

\begin{abstract}
We propose an extension of the protocol-based characterization from string inputs to finite relational structures. This class of characterizations uses the communication complexity framework of Yao and Abelson for characterizing different classes of functions. It has been shown that modified versions of these protocols for functions with string inputs, are strongly connected to Nerode-style characterizations for several important classes. In our model, an adversary distributes the universe of the input structure between two parties, Alice and Bob. Each party receives only the induced substructure on its part. Each party extends its read-only local input by fresh elements and by relations of a richer working vocabulary. The input structure is kept by a third party, the aggregator, which combines the two local outputs with the input structure into the middle structure and evaluates a fixed first-order sentence on it. A protocol is cut-invariant if its verdict does not depend on the adversary's choice of distribution. The structural properties recognized by cut-invariant protocols form the class $\mathsf{RAB}[\mathrm{FO}]$. On structures representing strings, these protocols recognize exactly the regular languages. Over arbitrary vocabularies, $\mathsf{RAB}[\mathrm{FO}]$ is closed under Boolean operations, strictly contains monadic second-order logic, and contains an undecidable structural property, which we show using the Hex theorem. Finally, we introduce a variant in which the parties may create only a constant number of fresh elements. It retains closure under Boolean operations, contains order-invariant first-order logic strictly, and on strings it recognizes exactly the regular languages when the adversary is restricted to prefix--suffix cuts. We show that this variant does not recognize connectivity, nor several $\mathrm{NP}$-complete structural properties, such as Hamiltonicity and three-colourability. The proofs use a new notion of reduction, the polynomial structural projection, which extends the $p$-projection of Valiant from Boolean functions to structures: if parity reduces to a structural property by such a projection in which every bit-dependent tuple is shared between Alice and Bob, then the variant does not recognize this property. 
%We conjecture that the class it characterizes is strictly contained in the decidable properties of relational structures, while avoiding the classical expressivity gaps of logical characterizations, such as counting modulo $k$.
\end{abstract}

{
\color{red}
\textbf{
\paragraph*{Note.}
This is a draft of ongoing research.
It is not complete, and it may contain errors.
We will update this version soon.
}
}
\section{Introduction}
%page 5
\newcommand{\ju}[1]{{\color{red} J : #1}}

Our model is inspired by two-party communication complexity.
An input is distributed between two computationally unbounded parties, Alice and Bob, by an adversary. However, the input is not a string but a finite relational structure, and the adversary may split its universe arbitrarily.
Since the split selects an arbitrary subset of the universe, the two local inputs are connected by the \emph{connection structure}, which records the relational tuples between them.
In contrast with the classical prefix--suffix model, where this connection is trivial, the connection structure plays a significant role throughout the present model.

Alice and Bob are able to compute \emph{any} (isomorphism-invariant) function of their local information. This is inspired by the protocol-based characterization of rational functions~\cite{yaghoubi2026regularity}, which coincides exactly with the Nerode-style characterization of Reutenauer and Schützenberger~\cite{reutenauerSchutzenberger1991}, and in which the parties may compute arbitrary string outputs from their local inputs. Here, each party produces a relational structure as its local output.
The two local outputs are then combined, together with the input structure, into a single \emph{middle structure}, and a fixed mapping (the evaluation of a first-order sentence) maps this middle structure to the final output, which in our Boolean setting is a verdict in $\{\top, \bot\}$, where $\top$ refers to yes and $\bot$ to no.

The parties' unbounded power is compensated by the requirement that protocols be \emph{cut-invariant}: the final verdict must not depend on the adversary's choice of the split.
%The cut-invariance principle is inspired by the homomorphism principle: a mapping recognized by a protocol is defined by two local transformations, applied to the two induced substructures, whose results are combined by a simple composition operation, which we call the aggregator; the composition depends on three objects: the two local outputs and the connection structure.
The cut-invariance principle is inspired by compositionality, in the
spirit of the Feferman--Vaught theorem~\cite{fefermanVaught1959}: a
mapping recognized by a protocol is defined by two local transformations,
applied to the two induced substructures, whose results are combined by a
simple composition operation, which we call the aggregator. The
composition depends on three objects: the two local outputs and the
connection structure. For strings, the connection structure is a single
edge or nothing, and compositionality takes the familiar form of a
homomorphism: the value on a concatenation $uv$ is determined by the
values on $u$ and on $v$.

\paragraph*{Results.}
We call the cut-invariant protocols of our model \emph{$\mathsf{RAB}[\mathrm{FO}]$ protocols}, and we write $\mathsf{RAB}[\mathrm{FO}]$ for the class of structural properties that they recognize.
We write $\mathsf{RAB}_{0}[\mathrm{FO}]$ and $\mathsf{RAB}_{\mathrm{poly}}[\mathrm{FO}]$ for the variants in which each party may create only a constant, respectively a polynomial, number of fresh elements.
Every structural property definable in monadic second-order logic is in $\mathsf{RAB}[\mathrm{FO}]$ (Theorem~\ref{thm:msoinclusion}).
The class $\mathsf{RAB}[\mathrm{FO}]$ is closed under complement, union and intersection (Proposition~\ref{prop:boolean}).
On strings, the $\mathsf{RAB}[\mathrm{FO}]$ protocols recognize exactly the regular languages (Theorem~\ref{thm:strings-regular}).
Some simple structural properties are not in $\mathsf{RAB}[\mathrm{FO}]$, for example that a structure has as many black elements as white elements (Theorem~\ref{thm:equal-cardinality}).
On the other hand, $\mathsf{RAB}[\mathrm{FO}]$ contains an undecidable structural property (Corollary~\ref{cor:undecidable}).
Connectivity is not in $\mathsf{RAB}_{\mathrm{poly}}[\mathrm{FO}]$ (Theorem~\ref{thm:conn}).
Several $\mathrm{NP}$-complete structural properties are not in $\mathsf{RAB}_{0}[\mathrm{FO}]$ (Theorem~\ref{thm:threecol-lower}).
The proofs of these lower bounds use a new notion of reduction, the polynomial structural projection (Definition~\ref{def:projection}), which extends the $p$-projection of Valiant~\cite{valiant1982} from Boolean functions to structures.
If parity reduces to a structural property by such a projection with an Alice--Bob bit-dependent colouring, then the property is not in $\mathsf{RAB}_{0}[\mathrm{FO}]$ (Corollary~\ref{cor:method}).
Proving that such a reduction exists for every $\mathrm{NP}$-complete structural property is at least as hard as proving $\mathrm{P} \neq \mathrm{NP}$ (Proposition~\ref{prop:npc-barrier}).
%Proving this for every $\mathrm{NP}$-complete language of bit strings is at least as hard as $\mathrm{P} \neq \mathrm{NP}$ (Proposition~\ref{prop:npc-barrier}).

%=================
\newcommand{\vocin}{\tau_{\mathrm{in}}}
\newcommand{\vocwk}{\tau_{\mathrm{work}}}
\newcommand{\bdry}{\partial}
\newcommand{\RABb}[1]{\mathsf{RAB}_{#1}[\mathrm{FO}]}
\newcommand{\RABzero}{\RABb{0}}
\newcommand{\RABpoly}{\RABb{\mathrm{poly}}}
\newcommand{\RABFO}{\mathsf{RAB}[\mathrm{FO}]}

\section{The Model}\label{sec:model}

\paragraph*{From strings to structures.}
In the classical setting, the input string $s$ is split into a concatenation $s = s_A s_B$, Alice receiving the prefix $s_A$ and Bob the suffix $s_B$.
A string over an alphabet $\Sigma$ may itself be viewed as a finite relational structure: its positions form the universe, a binary relation $\mathrm{Succ}$ joins consecutive positions, and a unary relation $U_a$ marks the positions carrying the letter $a$, for each $a \in \Sigma$. The structures arising in this way are exactly the finite models of the usual axioms of coloured successor chains.\footnote{There is another common way to encode strings, using a total linear order. We think this encoding does not preserve an important property of strings, namely the boundedness of the prefix--suffix cut: when a structure representing a string with a linear order is split, the crossing tuples form a biclique, while with the successor encoding the cut has only two shapes, a single edge or nothing. In the theory of computation and of free monoids, the nature of strings is closer to finite labelled chains: the information carried by each letter should not grow with the length of the input, that is, each letter carries only local information about its neighbours (its predecessor and its successor).}
Under this identification, a prefix--suffix split is a split in the sense of Definition~\ref{def:split} below, and its cut is \emph{local} in the following strong sense.
Only the binary relation $\mathrm{Succ}$ can produce \textit{crossing tuples}, and at most one of its tuples crosses: if $s_A$ or $s_B$ is empty, there is no crossing tuple and the connection structure is empty. Otherwise, the unique crossing tuple is the successor pair joining the last position of $s_A$ to the first position of $s_B$, and the connection structure is a chain of two elements.
The boundary thus has at most two elements (a bound independent of the input) and each party can get complete knowledge of the cut with a single signal: Alice knows that her interface can only be her last position, Bob that his can only be his first, and one exchanged bit (``my part is empty/nonempty'') settles the rest.
This locality has two consequences.
First, no information about $s$ is lost by splitting.
Second, the aggregation of the two local outcomes need not be modelled as a separate component: since the parties know everything about the cut (up to a single exchanged signal), they can perform the aggregation themselves.
For relational structures both consequences fail.
The elements of the two induced substructures may be connected in complex ways, and the boundary of a cut is in general not bounded by any constant.
Consequently, a party cannot be assumed to know how its part is attached to the other side.
We therefore detach aggregation from the parties: a third party, the \emph{aggregator}, keeps the input structure, and it alone combines the two local outputs into the final verdict.
Withholding the cut from Alice and Bob is a deliberate design choice: it mirrors the locality of the string setting, in which each party's local output is determined by its local input together with a constant amount of information about the global input. In Remark~\ref{rem:locality} we will see that imposing locality, even in this weak sense, limits the expressive power of the model, which would otherwise trivialize.

\paragraph*{Structures.}
A \emph{vocabulary} $\tau$ is a finite set of relation symbols, each $R \in \tau$ equipped with an arity $\mathrm{ar}(R) \geq 1$.
A \emph{finite $\tau$-structure} $\mathfrak{A}$ consists of a finite universe $\dom(\mathfrak{A})$ together with a relation $R^{\mathfrak{A}} \subseteq \dom(\mathfrak{A})^{\mathrm{ar}(R)}$ for each $R \in \tau$.
For $X \subseteq \dom(\mathfrak{A})$, the \emph{induced substructure} $\mathfrak{A}[X]$ is the $\tau$-structure with universe $X$ and relations $R^{\mathfrak{A}[X]} = R^{\mathfrak{A}} \cap X^{\mathrm{ar}(R)}$.
An element $e$ \emph{occurs} in a tuple $\bar{e} = (e_1, \dots, e_k)$ if $e = e_i$ for some $i$.
An \emph{embedding} of one structure into another is an injective map between their universes that preserves all relations in both directions. An \emph{isomorphism} is a surjective embedding. A \emph{structural property} is an isomorphism-closed class of finite structures over a fixed vocabulary.

As machine models such as Turing machines distinguish an input alphabet from a richer working (tape) alphabet, we fix two vocabularies
\[
  \vocin \subseteq \vocwk ,
\]
the \emph{input} and \emph{working} vocabularies: inputs to the protocol are finite $\vocin$-structures, while the local outputs of the parties are finite $\vocwk$-structures.

\paragraph*{Splits.}
Fix a finite $\vocin$-structure $\mathfrak{A}$ with universe $D$, the \emph{input structure}.

\begin{definition}[Split, boundary, crossing tuples]\label{def:split}
Let $D_A \subseteq D$ and $D_B \coloneqq D \setminus D_A$.
A tuple $\bar{e} \in R^{\mathfrak{A}}$, for $R \in \vocin$, is \emph{crossing} (with respect to $D_A$) if at least one element of $D_A$ and at least one element of $D_B$ occur in it.
The \emph{boundary} of the split consists of
\[
  \bdry D_A \coloneqq \{ e \in D_A : e \text{ occurs in some crossing tuple} \},\]
\[
  \bdry D_B \coloneqq \{ e \in D_B : e \text{ occurs in some crossing tuple} \},
\]
and we write $\bdry D \coloneqq \bdry D_A \cup \bdry D_B$. We call $\bdry D_A$ the \emph{interface of Alice} and $\bdry D_B$ the \emph{interface of Bob}.
The \emph{split of $\mathfrak{A}$ along $D_A$} consists of the two induced substructures $\mathfrak{A}[D_A]$ and $\mathfrak{A}[D_B]$.
The adversary chooses $D_A$ and hands $\mathfrak{A}[D_A]$ to Alice (her \emph{local input}) and $\mathfrak{A}[D_B]$ to Bob. The aggregator keeps the input structure $\mathfrak{A}$.
\end{definition}

\paragraph*{Local outputs.}
It remains to specify how the parties' outputs relate to their inputs and attach to the cut.
The input is read-only: a local output \emph{extends} the local input without altering it, and a party expresses itself through newly created elements and through the relations of $\vocwk \setminus \vocin$.
Attachability is guaranteed globally: every element and every tuple of the local input persists in the output, and the union with the input structure reattaches the crossing tuples to the original elements.
As a consequence, the input structure embeds in the middle structure (Definition~\ref{def:gluing}).

\begin{definition}[Flat extension]\label{def:flat}
Let $\sigma \supseteq \vocin$ be a vocabulary, and let $\mathfrak{B}$ be a finite $\vocin$-structure.
A \emph{flat $\sigma$-extension} of $\mathfrak{B}$ is a finite nonempty\footnote{Requiring nonemptiness is a convention that avoids the well-known trouble with first-order logic over the empty universe. Nothing in the model depends on it.} $\sigma$-structure $\mathfrak{O}$ such that $\dom(\mathfrak{B}) \subseteq \dom(\mathfrak{O})$ and, for each $R \in \vocin$,
\[
  R^{\mathfrak{O}} = R^{\mathfrak{B}} .
\]
We call this the \emph{read-only condition}.
The elements of $\dom(\mathfrak{O}) \setminus \dom(\mathfrak{B})$ are the \emph{fresh elements} of $\mathfrak{O}$.
\end{definition}

\begin{definition}[Local transformation]\label{def:localtrans}
A \emph{local transformation} is a map $f$ assigning to every finite $\vocin$-structure $\mathfrak{B}$ a flat $\vocwk$-extension $f(\mathfrak{B})$ of $\mathfrak{B}$, the \emph{local output}.
The input part is thus read-only. Equivalently, the $\vocin$-reduct of the local output is $\mathfrak{B}$ together with isolated fresh elements.
Otherwise the party is unconstrained: the local output may contain arbitrarily (but finitely) many fresh elements and arbitrary tuples in the relations of $\vocwk \setminus \vocin$.

We require local transformations to be \emph{isomorphism-invariant}:
whenever $\mathfrak{B}_1 \cong \mathfrak{B}_2$, also $f(\mathfrak{B}_1)
\cong f(\mathfrak{B}_2)$.
\end{definition}

\begin{remark}[Cut-locality]\label{rem:locality}
For strings, the locality of the cut, that is, the property that the parties can get only a bounded amount of information about the other side, follows from a simple observation: every prefix--suffix split has a boundary of at most two elements, and the connection structure is one of two fixed shapes.
For general relational structures, the natural analogue fails: the boundary of a split is not bounded by any constant, and the connection structure may be as rich as the input itself.
Locality can therefore no longer be enjoyed as a \emph{property of splits}, so we impose it: each party receives exactly its local input, the induced substructure, and nothing else. There is, however, a caveat. It is shown in \cite{yaghoubi2026regularity} that there is a relationship between locality in two-party communication protocols on strings and the finite-index property of known Nerode-like characterizations of functions on strings. Locality is necessary for such a Nerode-like characterization, but it is not sufficient, and this is not a by-product of introducing the aggregator: unrestricted aggregation, whether performed by the parties themselves or by a third party, explodes the expressive power. For example, without a limit on the aggregator's power, we can build a protocol that recognizes every mapping from strings to some output domain: Alice and Bob simply apply the identity to their local inputs, and the aggregator maps the resulting string to any output. Therefore, in the current model, we must carefully limit the aggregator's power to preserve the spirit of locality: the connection structure is available only to the aggregator, through the input structure, whose combining power is deliberately limited (see Remark~\ref{rem:aggregator} below). We nevertheless believe that the current model does not yet capture locality in the sense required for a corresponding Nerode-like characterization, because the indirect information flow between the two parties through the aggregator is not limited enough: we let the parties create arbitrarily (but finitely) many fresh elements. We later mention a similar model with a limit on the creation of fresh elements.
%; for the sake of exploration, we introduce and study the current model first.

\end{remark}

\paragraph*{Gluing.}
The aggregator combines the two local outputs and the input structure into a single structure, on which the verdict is computed.

\begin{definition}[Middle structure]\label{def:gluing}
Consider the split of $\mathfrak{A}$ along $D_A$, and let
\[
  \mathfrak{O}_A \coloneqq f_A\bigl(\mathfrak{A}[D_A]\bigr),
  \qquad
  \mathfrak{O}_B \coloneqq f_B\bigl(\mathfrak{A}[D_B]\bigr)
\]
be the parties' local outputs under local transformations $f_A, f_B$. Recall that $D_A \subseteq \dom(\mathfrak{O}_A)$ and $D_B \subseteq \dom(\mathfrak{O}_B)$.
We assume $\dom(\mathfrak{O}_A) \cap \dom(\mathfrak{O}_B) = \emptyset$. Since $D_A \cap D_B = \emptyset$, this only requires renaming elements created by the parties. This does not matter. The middle structure is then determined up to isomorphism. 
The \emph{middle structure} (or \emph{glued structure}) $\mathfrak{M}$ is the union of the three structures $\mathfrak{O}_A$, $\mathfrak{O}_B$ and $\mathfrak{A}$: its universe is $\dom(\mathfrak{O}_A) \cup \dom(\mathfrak{O}_B)$, which contains $D$, and, for each $R \in \vocwk$,
\[
  R^{\mathfrak{M}} \coloneqq R^{\mathfrak{O}_A} \cup R^{\mathfrak{O}_B} \cup R^{\mathfrak{A}},
\]
where the third set is empty for $R \in \vocwk \setminus \vocin$.
Note that the input structure \emph{embeds} in the middle structure: for every $R \in \vocin$, the read-only condition of Definition~\ref{def:localtrans} gives $R^{\mathfrak{O}_A} \cup R^{\mathfrak{O}_B} \subseteq R^{\mathfrak{A}}$, and therefore
\[
  R^{\mathfrak{M}} = R^{\mathfrak{A}} ,
\]
that is, the $\vocin$-reduct of $\mathfrak{M}$ is $\mathfrak{A}$ extended by isolated fresh elements. In particular, the crossing tuples reattach to the original input elements.
\end{definition}

\begin{remark}[The crossing tuples are enough]\label{rem:crossing-enough}
Observe that the aggregator does not need the whole input structure.
The crossing tuples are enough.
Indeed, every other tuple of $\mathfrak{A}$ lies inside $D_A$ or inside $D_B$, so it is already in a local output, by the read-only condition.
This agrees with the beginning of this section: the composition depends on three objects, the two local outputs and the connection structure, that is, the crossing tuples.
Roughly speaking, a party annotates its local input without touching it.
So the crossing tuples attach to the original elements.
We let the aggregator keep the whole input structure only because this makes the definitions simpler.
\end{remark}

\begin{remark}[The embedding diagram]\label{rem:diagram}
The flat extensions of Definition~\ref{def:localtrans} and the embedding of Definition~\ref{def:gluing} assemble into a single picture:
\[
\begin{tikzcd}[column sep=1.6em, row sep=2.4em]
 & \mathfrak{M} & \\
\mathfrak{O}_A \arrow[ur, hook] & \mathfrak{A} \arrow[u, hook] & \mathfrak{O}_B \arrow[ul, hook'] \\
\mathfrak{A}[D_A] \arrow[u, hook, "f_A"] \arrow[ur, hook'] & & \mathfrak{A}[D_B] \arrow[u, hook', "f_B"'] \arrow[ul, hook]
\end{tikzcd}
\]
Every arrow is a literal embedding.
The outer verticals are the extensions performed by the parties.
The upper diagonals are induced substructure inclusions in the full working vocabulary, $\mathfrak{O}_A = \mathfrak{M}[\dom(\mathfrak{O}_A)]$ and symmetrically for Bob, since crossing tuples involve both sides and the outputs are disjoint.
The lower diagonals are the adversary's split, and the middle arrow is the embedding of Definition~\ref{def:gluing}: the guarantee that the input survives gluing intact.
\end{remark}

\paragraph*{Protocols.}

\begin{definition}[Protocol]\label{def:protocol}
A \emph{protocol} $\Pi$ over $\vocin$ is specified by the following ingredients. A working vocabulary $\vocwk \supseteq \vocin$. Two local transformations $f_A$ and $f_B$, one for Alice and one for Bob. A first-order sentence $\varphi$ over $\vocwk$ for the aggregator. We record the ingredients of $\Pi$ as $(\vocwk, f_A, f_B, \varphi)$. Given an input structure $\mathfrak{A}$ and an adversarial choice $D_A \subseteq \dom(\mathfrak{A})$, the \emph{run} of $\Pi$ proceeds as follows: the input is split along $D_A$ as in Definition~\ref{def:split}. Alice and Bob apply $f_A$ and $f_B$ to their local inputs and send the results to the aggregator, which keeps the input structure. The aggregator forms the middle structure $\mathfrak{M}$ of Definition~\ref{def:gluing} and outputs the \emph{verdict}
\[
  \Pi(\mathfrak{A}, D_A) = \top
  \quad \Longleftrightarrow \quad
  \mathfrak{M} \models \varphi .
\]
\end{definition}

\begin{remark}\label{rem:aggregator}
The three parties are of different natures.
Alice and Bob are computationally unbounded but blind to the cut. The aggregator sees the input structure but has no computational freedom of its own: the union involves no choices, and the evaluation of the fixed sentence $\varphi$ is entirely mechanical.
This mirrors machine-based models, where a decider's output is a single bit, a fixed map from halting configurations to $\{\mathrm{accept}, \mathrm{reject}\}$, independent of the richness of the working tape.
The mapping from the middle structure to the verdict is a design choice. As a starting point we adopt the most studied one, the evaluation of a first-order sentence. First-order logic is also chosen because it is weak enough to limit the information flow between the two local outputs. 
%Also we deliberately refrain from parametrizing the model by other logics or classes of combining functions for now.

\end{remark}

\begin{definition}[Cut-invariance]\label{def:cutinv}
A protocol $\Pi$ is \emph{cut-invariant} if for every input structure $\mathfrak{A}$ its verdict is independent of the adversary's choice: for all $D_A, D_A' \subseteq \dom(\mathfrak{A})$,
\[
  \Pi(\mathfrak{A}, D_A) = \Pi(\mathfrak{A}, D_A') .
\]
A cut-invariant protocol $\Pi$ \emph{recognizes} the class
\[
  \mathcal{P}(\Pi) \coloneqq \{ \mathfrak{A} : \Pi(\mathfrak{A}, D_A) = \top \text{ for some, equivalently every, } D_A \subseteq \dom(\mathfrak{A}) \} .
\]
\end{definition}

Throughout, we consider only cut-invariant protocols. We call them \emph{$\RABFO$ protocols} (\emph{relational Alice--Bob protocols with first-order aggregation}), and we denote by $\RABFO$ the class of structural properties they recognize.
\paragraph*{Budgets.}
We will also study restricted variants of the model, which limit the creation of fresh elements, as announced in Remark~\ref{rem:locality}.
Let $\mathcal{C}$ be a class of functions from $\mathbb{N}$ to $\mathbb{N}$.
A protocol has \emph{budget} $\mathcal{C}$ if there is a function $g \in \mathcal{C}$ such that each party creates at most $g(m)$ fresh elements on every local input with $m$ elements.
We denote by $\RABb{\mathcal{C}}$ the class of structural properties recognized by cut-invariant protocols with budget $\mathcal{C}$.
Everything else in the model is unchanged.
Two budgets have a name.
\begin{itemize}
\item The \emph{constant budget}: $\mathcal{C}$ is the class of constant functions. We write $\RABzero$.
\item The \emph{polynomial budget}: $\mathcal{C}$ is the class of polynomials. We write $\RABpoly$.
\end{itemize}
So $\RABzero \subseteq \RABpoly \subseteq \RABFO$.

\begin{lemma}\label{lem:iso-closed}
For every cut-invariant protocol $\Pi$, the class $\mathcal{P}(\Pi)$ is closed under isomorphism.
\end{lemma}

\begin{proof}
Let $(\vocwk, f_A, f_B, \varphi)$ be the ingredients of $\Pi$, let $\mathfrak{A} \cong \mathfrak{A}'$, and consider on both inputs the split that gives the whole universe to Alice.
Bob's local input is then empty, there are no crossing tuples, and by the read-only condition every tuple of the input already belongs to Alice's local output. So the two middle structures are the disjoint unions $f_A(\mathfrak{A}) \sqcup f_B(\emptyset)$ and $f_A(\mathfrak{A}') \sqcup f_B(\emptyset)$.
Since $f_A$ is isomorphism-invariant, $f_A(\mathfrak{A}) \cong f_A(\mathfrak{A}')$. So the two middle structures are isomorphic, and the two verdicts agree.
By cut-invariance, the verdict on this split decides membership in $\mathcal{P}(\Pi)$. Hence $\mathfrak{A} \in \mathcal{P}(\Pi)$ if and only if $\mathfrak{A}' \in \mathcal{P}(\Pi)$.
\end{proof}

For simplicity we begin with this Boolean setting, structural properties of finite relational structures, leaving richer output domains to future variants of the model.

\begin{remark}[No communication between the parties]\label{rem:signals}
In classical communication complexity with string inputs, the parties interact by exchanging signals.
The restriction to a constant number of signals over a finite set is itself a locality device (see Remark~\ref{rem:locality}): it bounds what a party may learn about the part of the input it does not hold.
Indeed, such communication can be eliminated entirely by lifting the necessary information into the local outputs and defining one aggregation operator that combines the two local outputs into a single verdict. We have also argued that the complex structure of the cut forces this third party upon us. Direct communication between the parties, when the aggregator is present, is therefore no longer necessary and only adds overhead to the model.
%: each party produces, for every signal it could possibly receive, the corresponding candidate local output, suitably tagged, and additionally encodes the signal it would itself send; the sentence $\varphi$ then selects the pair of candidates consistent with the encoded signals and proceeds on it.
Hence we decided to define the model without any communication between the parties.
%: a run is one-shot and simultaneous.
% Cite Yao's simultaneous messages model and Babai--Kimmel here ?
The resulting architecture resembles the simultaneous messages model with a referee \cite{babai2003communication}. The difference is that our referee also sees the input structure.
%Cut locality, however, cannot enforce the locality principle here on its own in our model, since nothing stops the parties from inflating their input structures with arbitrarily large output structures.
%That is, the parties can encode information about the other side in the middle structure without any restriction on the number of elements. But the new elements can distinguished only by first-order logic with the relations of the working vocabulary which is fixed and finite. For the sake of exploration we decided to give the parties the freedom to add as many elements and tuples to their local outputs as they wish. As expected, this breaking of locality has consequences: we will see that in this model, protocols are able to recognize some undecidable properties of relational structures, and, surprisingly, some polynomial-time recognizable properties of relational structures are not recognizable by any protocol in this model.

\end{remark}

%=================
% ---------------------------------------------------------------------------
% Illustration.tex 
% ---------------------------------------------------------------------------
\begin{figure}[!h]
\begin{center}
\scalebox{0.5}
{\begin{tikzpicture}[scale=0.27,
  main/.style={draw,minimum width=15pt,shape=circle,inner sep=3pt},
  a/.style={draw,minimum width=15pt,shape=circle,fill=red,inner sep=3pt},
  b/.style={draw,minimum width=15pt,shape=circle,fill=blue,inner sep=3pt},
  f/.style={draw,minimum width=15pt,shape=circle,fill=green!60!black,inner sep=3pt}]
% ============================ input graph (top) ============================
\node[a] (A0) at (-1,22) {};
\node[a] (A1) at (-1,26) {};
\node[a] (A2) at (-1,30) {};
\node[b] (B0) at (4,20) {};
\node[b] (B1) at (4,24) {};
\node[b] (B2) at (4,28) {};
\node[b] (B3) at (4,32) {};
\node[main] (A3) at (-5,22) {};
\node[main] (A4) at (-5,26) {};
\node[main] (A5) at (-9,22) {};
\node[main] (A6) at (-9,26) {};
\node[main] (B4) at (8,29) {};
\node[main] (B5) at (12,29) {};
\node[main] (B6) at (12,20) {};

\draw [thick] (A2) -- (B0);
\draw [thick] (A2) -- (B1);
\draw [thick] (A1) -- (B0);
\draw [thick] (A1) -- (B1);
\draw [thick] (A1) -- (B2);
\draw [thick] (A1) -- (B3);
\draw [thick] (A0) -- (B0);

\draw [thick] (A0) -- (A3);
\draw [thick] (A1) -- (A4);
\draw [thick] (A3) -- (A4);
\draw [thick] (A3) -- (A5);
\draw [thick] (A4) -- (A6);
\draw [thick] (A5) -- (A6);
\draw [thick] (A2) -- (A6);
\draw [thick] (A2) -- (A1);

\draw [thick] (B3) -- (B4);
\draw [thick] (B2) -- (B4);
\draw [thick] (B1) -- (B4);
\draw [thick] (B4) -- (B5);
\draw [thick] (B1) -- (B5);
\draw [thick] (B0) -- (B6);

\draw [ultra thick,dashed] (1.5,17) -- (1.5,35);
\draw [very thick,red,fill=red,fill opacity=0.1] (-11,18) rectangle (1,34);
\draw [very thick,blue,fill=blue,fill opacity=0.1] (2,18) rectangle (14,34);
\draw [ultra thick] (-3,17) rectangle (6,35);

\node (A) at (-8.5,35.5) {\Large{\color{red}{$ Alice $}}};
\node (B) at (12,35.5) {\Large{\color{blue}{$ Bob $}}};
\node (Agg) at (1.5,36.5) {\Large{$ Aggregator $}};

\draw [->,thick] (1.5,16.5) to (1.5,14);
\draw [->,thick,red] (-9,17.5) to (-10,12.5);
\draw [->,thick,blue] (12,17.5) to (13,14);

% ==================== Alice's local input (middle left) ====================
\node[a] (A'0) at (-7,6.5) {};
\node[a] (A'1) at (-7,9.5) {};
\node[a] (A'2) at (-7,12.5) {};
\node[main] (A'3) at (-10,6.5) {};
\node[main] (A'4) at (-10,9.5) {};
\node[main] (A'5) at (-13,6.5) {};
\node[main] (A'6) at (-13,9.5) {};

\draw [thick] (A'0) -- (A'3);
\draw [thick] (A'1) -- (A'4);
\draw [thick] (A'3) -- (A'4);
\draw [thick] (A'3) -- (A'5);
\draw [thick] (A'4) -- (A'6);
\draw [thick] (A'5) -- (A'6);
\draw [thick] (A'2) -- (A'6);
\draw [thick] (A'2) -- (A'1);

% ================= crossing tuples of the input (middle centre) ============
\node[a] (AA0) at (0,6.5) {};
\node[a] (AA1) at (0,9.5) {};
\node[a] (AA2) at (0,12.5) {};
\node[b] (BB0) at (3,5) {};
\node[b] (BB1) at (3,8) {};
\node[b] (BB2) at (3,11) {};
\node[b] (BB3) at (3,14) {};
\draw [thick] (AA2) -- (BB0);
\draw [thick] (AA2) -- (BB1);
\draw [thick] (AA1) -- (BB0);
\draw [thick] (AA1) -- (BB1);
\draw [thick] (AA1) -- (BB2);
\draw [thick] (AA1) -- (BB3);
\draw [thick] (AA0) -- (BB0);
% label centred under the group (x = 1.5, midway between the two columns)
\node at (1.5,2.4) {\large crossing tuples of $\mathfrak{A}$};

% ===================== Bob's local input (middle right) ====================
\node[b] (B'0) at (10,5) {};
\node[b] (B'1) at (10,8) {};
\node[b] (B'2) at (10,11) {};
\node[b] (B'3) at (10,14) {};
\node[main] (B'4) at (13,12.5) {};
\node[main] (B'5) at (16,12.5) {};
\node[main] (B'6) at (16,5) {};
\draw [thick] (B'3) -- (B'4);
\draw [thick] (B'2) -- (B'4);
\draw [thick] (B'1) -- (B'4);
\draw [thick] (B'4) -- (B'5);
\draw [thick] (B'1) -- (B'5);
\draw [thick] (B'0) -- (B'6);

% ===================== Alice's local output (bottom left) ==================
% The output extends the local input, which is read-only and fully preserved;
% Alice adds fresh elements and new tuples in working relations outside the
% input vocabulary (green edges); the input's E-edges are untouched. The
% uniform red fill depicts the side of the output.
\node[a] (O0) at (-7,-12) {};
\node[a] (O1) at (-7,-9) {};
\node[a] (O2) at (-7,-6) {};
\node[main] (O3) at (-10,-12) {};
\node[main] (O4) at (-10,-9) {};
\node[main] (O5) at (-13,-12) {};
\node[main] (O6) at (-13,-9) {};
\node[f] (ON1) at (-10,-5) {};
\node[f] (ON2) at (-16,-5.5) {};
\node[f] (ON3) at (-16,-8.5) {};
\node[f] (ON4) at (-16,-11.5) {};
\node[f] (ON5) at (-16,-14.5) {};
% the local input, preserved
\draw [thick] (O0) -- (O3);
\draw [thick] (O1) -- (O4);
\draw [thick] (O3) -- (O4);
\draw [thick] (O3) -- (O5);
\draw [thick] (O4) -- (O6);
\draw [thick] (O5) -- (O6);
\draw [thick] (O2) -- (O6);
\draw [thick] (O2) -- (O1);
\draw [thick,Green] (O0) -- (O1);
\draw [thick,Green] (ON3) -- (O6);
\draw [thick,Green] (ON4) -- (O5);
\draw [thick,Green] (ON5) -- (O5);
\draw [thick,Green] (ON5) -- (O6);
% new material
\draw [thick,Green] (ON1) -- (O4);
\draw [thick,Green] (ON1) -- (O2);

% ====================== Bob's local output (bottom right) ==================
% Bob outputs his local input unchanged (marked U_B).
\node[b] (P0) at (10,-12) {};
\node[b] (P1) at (10,-9.5) {};
\node[b] (P2) at (10,-7) {};
\node[b] (P3) at (10,-4.5) {};
\node[main] (P4) at (13,-5.5) {};
\node[main] (P5) at (16,-5.5) {};
\node[main] (P6) at (16,-12) {};
\node[f] (PN1) at (12.75,-10.5) {};
\node[f] (PN2) at (16,-8.75) {};
\draw [thick] (P3) -- (P4);
\draw [thick] (P2) -- (P4);
\draw [thick] (P1) -- (P4);
\draw [thick] (P4) -- (P5);
\draw [thick] (P1) -- (P5);
\draw [thick] (P0) -- (P6);
\draw [thick,Green] (P0) -- (P1);
\draw [thick,Green] (P1) -- (P2);
\draw [thick,Green] (P2) -- (P3);
\draw [thick,Green] (P1) to[bend right=15] (P5);
\draw [thick,Green] (P3) -- (P6);
\draw [thick,Green] (PN1) -- (P0);
\draw [thick,Green] (PN1) -- (P1);
\draw [thick,Green] (PN1) -- (P6);
\draw [thick,Green] (PN2) -- (P4);
\draw [thick,Green] (PN2) -- (P5);
\draw [thick,Green] (PN2) -- (P6);

% ===================== middle structure (bottom centre) ====================
% Fusion: both outputs in full, plus the crossing edges of the input,
% reattached to the original elements.
\node[a] (MA0) at (-1,-25) {};
\node[a] (MA1) at (-1,-22) {};
\node[a] (MA2) at (-1,-19) {};
\node[main] (MA3) at (-4,-25) {};
\node[main] (MA4) at (-4,-22) {};
\node[main] (MA5) at (-7,-25) {};
\node[main] (MA6) at (-7,-22) {};
\node[f] (MAN1) at (-4,-18) {};
\node[f] (MAN2) at (-10,-18.5) {};
\node[f] (MAN3) at (-10,-21.5) {};
\node[f] (MAN4) at (-10,-24.5) {};
\node[f] (MAN5) at (-10,-27.5) {};
\node[b] (MB0) at (2,-26) {};
\node[b] (MB1) at (2,-23.5) {};
\node[b] (MB2) at (2,-21) {};
\node[b] (MB3) at (2,-18.5) {};
\node[main] (MB4) at (5,-19.5) {};
\node[main] (MB5) at (8,-19.5) {};
\node[main] (MB6) at (8,-26) {};
\node[f] (MBN1) at (4.75,-24.5) {};
\node[f] (MBN2) at (8,-22.75) {};
% crossing edges of the input, between original elements
\draw [thick] (MA2) -- (MB0);
\draw [thick] (MA2) -- (MB1);
\draw [thick] (MA1) -- (MB0);
\draw [thick] (MA1) -- (MB1);
\draw [thick] (MA1) -- (MB2);
\draw [thick] (MA1) -- (MB3);
\draw [thick] (MA0) -- (MB0);
% Alice's output edges (her local input, preserved, plus new material)
\draw [thick] (MA0) -- (MA3);
\draw [thick] (MA1) -- (MA4);
\draw [thick] (MA3) -- (MA4);
\draw [thick] (MA3) -- (MA5);
\draw [thick] (MA4) -- (MA6);
\draw [thick] (MA5) -- (MA6);
\draw [thick] (MA2) -- (MA6);
\draw [thick] (MA2) -- (MA1);
\draw [thick,Green] (MA0) -- (MA1);
\draw [thick,Green] (MAN3) -- (MA6);
\draw [thick,Green] (MAN4) -- (MA5);
\draw [thick,Green] (MAN5) -- (MA5);
\draw [thick,Green] (MAN5) -- (MA6);
\draw [thick,Green] (MAN1) -- (MA4);
\draw [thick,Green] (MAN1) -- (MA2);
% Bob's output edges (his local input, preserved)
\draw [thick] (MB3) -- (MB4);
\draw [thick] (MB2) -- (MB4);
\draw [thick] (MB1) -- (MB4);
\draw [thick] (MB4) -- (MB5);
\draw [thick] (MB1) -- (MB5);
\draw [thick] (MB0) -- (MB6);
\draw [thick,Green] (MB0) -- (MB1);
\draw [thick,Green] (MB1) -- (MB2);
\draw [thick,Green] (MB2) -- (MB3);
\draw [thick,Green] (MB1)  to[bend right=15] (MB5);
\draw [thick,Green] (MB3) -- (MB6);
\draw [thick,Green] (MBN1) -- (MB0);
\draw [thick,Green] (MBN1) -- (MB1);
\draw [thick,Green] (MBN1) -- (MB6);
\draw [thick,Green] (MBN2) -- (MB4);
\draw [thick,Green] (MBN2) -- (MB5);
\draw [thick,Green] (MBN2) -- (MB6);
\node at (-5.5,-27) {\large $\mathfrak{M}$};

% ============================ arrows and glue ==============================
\draw [|->,very thick,red] (-10,5) to (-10,-3.3);
\draw [|->,very thick,blue] (13,4.5) to (13,-3.8);
\node (fA) at (-13,1) {\LARGE{\color{red}{$ f_A $}}};
\node (fB) at (16,1) {\LARGE{\color{blue}{$ f_B $}}};

\draw [->,thick] (1.5,1.0) to (1.5,-16.5);
\draw [->,thick] (-9,-13.5) to (-6.5,-17.5);
\draw [->,thick] (12,-13.5) to (8.5,-17.5);
\draw [->,thick] (0.5,-27.5) to (0.5,-30.5);

\node (u1) at (2.6,-6) {\large{$ \cup $}};
\node (u2) at (11.5,-16.5) {\large{$ \cup $}};
\node (u3) at (-9,-16.5) {\large{$ \cup $}};
\node (phi) at (4.3,-29) {\LARGE{$ \vDash \varphi \;? $}};
\node (BOOL) at (0.5,-32.3) {\Large{\emph{\textbf{Bool}}}};
\end{tikzpicture}}
\end{center}
\caption{A run of a $\RABFO$ protocol on a graph.
Top: the adversary splits the input. The filled vertices form the interfaces $\bdry D_A$ (red) and $\bdry D_B$ (blue), and the aggregator keeps the entire input structure.
Middle: Alice's and Bob's local inputs, and the crossing tuples of $\mathfrak{A}$, which the aggregator keeps as part of the input structure.
Bottom: the local outputs extend the corresponding local input without altering it (the input is read-only): Alice and Bob add fresh elements and tuples in working relations outside $\vocin$ (pictured in green). The input's $E$-edges are untouched.
The middle structure $\mathfrak{M}$ is the union of the two outputs with the input structure. The crossing edges reattach to the original elements, so the entire input structure embeds in $\mathfrak{M}$.
The verdict is $\mathfrak{M} \models \varphi$.}
\label{fig:illustration}
\end{figure}
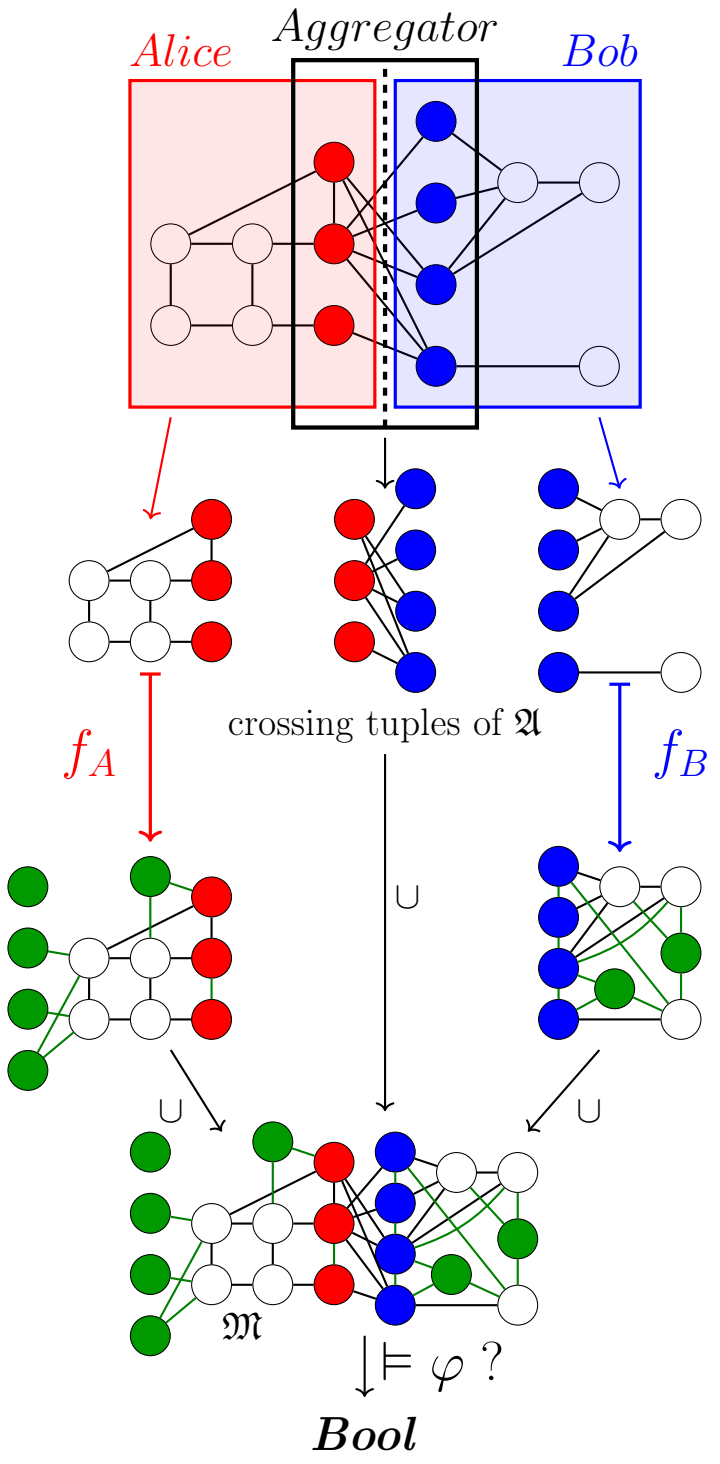

% ---------------------------------------------------------------------------
% two examples of RAB[FO]-recognizable structural properties.
% ---------------------------------------------------------------------------

\paragraph*{Examples.}
We illustrate the model with two structural properties.

Let $\vocin \coloneqq \{E\}$ with $E$ binary, so that input structures are finite directed graphs.
Call $u, v \in D$ \emph{adjacent} if $u \neq v$ and $E(u,v)$ or $E(v,u)$ holds.
A \emph{proper $3$-colouring} of a graph $\mathfrak{B}$ is a map $c \colon \dom(\mathfrak{B}) \to \{\mathrm{r}, \mathrm{g}, \mathrm{b}\}$ with $c(u) \neq c(v)$ for all adjacent $u, v$. We write $\mathrm{PC}(\mathfrak{B})$ for the set of proper $3$-colourings of $\mathfrak{B}$, and
\[
  \mathcal{P}_{3\mathrm{COL}} \coloneqq \{ \mathfrak{A} : \mathrm{PC}(\mathfrak{A}) \neq \emptyset \} .
\]

\begin{proposition}\label{prop:threecol}
$\mathcal{P}_{3\mathrm{COL}} \in \RABFO$.
\end{proposition}

\begin{proof}
We describe the ingredients $(\vocwk, f_A, f_B, \varphi)$ of a cut-invariant protocol $\Pi$ recognizing $\mathcal{P}_{3\mathrm{COL}}$.
\paragraph{Working vocabulary.}
$\vocwk \coloneqq \{E\} \cup \{u_A, r_A, g_A, b_A,\, u_B, r_B, g_B, b_B\}$, all binary, except $u_A$ and $u_B$, which are unary.

\paragraph{Local transformations.}
Given a finite graph $\mathfrak{B}$ with universe $V$, the output $f_A(\mathfrak{B})$ extends $\mathfrak{B}$ by one fresh element
\emph{for each} proper $3$-colouring $c \in \mathrm{PC}(\mathfrak{B})$: a \emph{witness} $w_c$, which represents the colouring $c$ as a function.
The relations are
\[
  E^{f_A(\mathfrak{B})} \coloneqq E^{\mathfrak{B}}, \qquad
  u_A^{f_A(\mathfrak{B})} \coloneqq \bigl\{ w_c : c \in \mathrm{PC}(\mathfrak{B}) \bigr\},
\]
\[
  \rho_A^{f_A(\mathfrak{B})} \coloneqq \bigl\{ (w_c, v) : c \in \mathrm{PC}(\mathfrak{B}),\ v \in V,\ c(v) = \rho \bigr\}
  \qquad \text{for } \rho \in \{\mathrm{r},\mathrm{g},\mathrm{b}\},
\]
all remaining relations empty. Thus $r_A(w_c, v)$ reads ``$w_c$ colours $v$ red''.
Since $|\mathrm{PC}(\mathfrak{B})|$ may be exponential in $|V|$, the local output may be exponentially larger than the local input. Therefore, the middle structure in this example can be exponentially larger than the global input.
The map $f_B$ is defined identically with the $B$-indexed symbols.

\noindent \emph{The sentence.}
Abbreviate
\[
  \mathrm{red}(v) \;\coloneqq\;  r_A(w, v) \vee r_B(w', v) ,
\]
with $\mathrm{green}(v)$ and $\mathrm{blue}(v)$ defined analogously from $g_A, g_B$ and $b_A, b_B$.
Let
\begin{align*}
  \mathrm{confl} \;\coloneqq\; \exists v \exists v'\, \Bigl( v \neq v' \wedge \bigl( E(v,v') \vee E(v',v) \bigr) \wedge \bigl( &(\mathrm{red}(v) \wedge \mathrm{red}(v')) \vee {}\\
  &(\mathrm{green}(v) \wedge \mathrm{green}(v')) \vee {}\\
  &(\mathrm{blue}(v) \wedge \mathrm{blue}(v')) \bigr) &\Bigr)
\end{align*}
and
\[
  \varphi \;\coloneqq\; \exists w  \exists w' \,
  \bigl(u_A(w) \wedge u_B(w') \wedge \neg \mathrm{confl} \bigr).
\]
We leave it to the reader to verify that the protocol $\Pi$ expresses the existence of a proper $3$-colouring of the input graph.
\end{proof}

\noindent For the second example, let $\vocin \coloneqq \emptyset$, so that input structures are finite bare sets, and let
\[
  \mathcal{P}_{\mathrm{EVEN}} \coloneqq \{ \mathfrak{A} : |\dom(\mathfrak{A})| \equiv 0 \pmod 2 \} .
\]

\begin{proposition}\label{prop:even}
$\mathcal{P}_{\mathrm{EVEN}} \in \RABFO$.
\end{proposition}

\begin{proof}
Take $\vocwk \coloneqq \{\mathrm{even}_A, \mathrm{odd}_A, \mathrm{even}_B, \mathrm{odd}_B\}$, all unary.
On input $\mathfrak{B}$, Alice outputs $\mathfrak{B}$ extended by a single fresh element $m$, with $\mathrm{even}_A \coloneqq \{m\}$ if $|\dom(\mathfrak{B})|$ is even and $\mathrm{odd}_A \coloneqq \{m\}$ otherwise, all other relations empty. Bob acts symmetrically with the $B$-indexed symbols.
Let
\[
  \varphi \;\coloneqq\; \exists x \exists y\, \bigl( (\mathrm{even}_A(x) \wedge \mathrm{even}_B(y)) \vee (\mathrm{odd}_A(x) \wedge \mathrm{odd}_B(y)) \bigr) .
\]
Since $\vocin = \emptyset$, the input structure carries no tuples, and the middle structure is simply the disjoint union of the two outputs.
For every split, $|D| = |D_A| + |D_B|$ is even if and only if $|D_A|$ and $|D_B|$ have equal parities, which is exactly what $\varphi$ asserts of the two markers.
Hence the protocol is cut-invariant and recognizes $\mathcal{P}_{\mathrm{EVEN}}$.
\end{proof}

\begin{corollary}\label{cor:msonotabove}
$\RABFO \not\subseteq \mathrm{MSO}$: the structural property $\mathcal{P}_{\mathrm{EVEN}}$ is $\RABFO$-recognizable but not definable in monadic second-order logic over the empty vocabulary.
\end{corollary}

\begin{proof}
By Proposition~\ref{prop:even}, $\mathcal{P}_{\mathrm{EVEN}} \in \RABFO$.
Over the empty vocabulary, it is well known that $\mathcal{P}_{\mathrm{EVEN}}$ is not definable in monadic second-order logic (see, e.g., \cite{libkin2004elements}). Later we will see that $\mathrm{MSO} \subseteq \RABFO$ (Theorem~\ref{thm:msoinclusion}), so that the corollary implies that $\RABFO$ strictly contains $\mathrm{MSO}$.
\end{proof}

% ---------------------------------------------------------------------------
% inclusion_mso.tex --- MSO is contained in RAB_fin[FO].
% ---------------------------------------------------------------------------

% Semantic brackets: inside stmaryrd

\providecommand{\llbracket}{[\mkern-3.5mu[}
\providecommand{\rrbracket}{]\mkern-3.5mu]}

\paragraph*{Monadic second-order logic.}
We assume the standard syntax and semantics of monadic second-order logic $\mathrm{MSO}$ over $\vocin$: individual variables $x, y, \dots$ range over elements, set variables $X, Y, \dots$ range over subsets of the universe, and atomic formulas are $R(\bar{x})$ for $R \in \vocin$, $x = y$, and $x \in X$ (see, e.g.,~ \cite{libkin2004elements}).
For an $\mathrm{MSO}$ sentence $\psi$, let $\mathcal{P}_{\psi} \coloneqq \{ \mathfrak{A} : \mathfrak{A} \models \psi \}$. We say a structural property is $\mathrm{MSO}$-definable if it is of this form.

\begin{theorem}\label{thm:msoinclusion}
Every $\mathrm{MSO}$-definable structural property of finite $\vocin$-structures belongs to $\RABFO$.
\end{theorem}

\begin{proof}
Fix an $\mathrm{MSO}$ sentence $\psi$ over $\vocin$.
We construct a cut-invariant protocol $\Pi$ with the ingredients
$$(\vocwk, f_A, f_B, \varphi_{\psi})$$
with $\mathcal{P}(\Pi) = \mathcal{P}_{\psi}$.

\paragraph{Working vocabulary.}
$\vocwk \coloneqq \vocin \cup \{\ni_A, \ni_B\}$, both binary.

\paragraph{Local transformations.}
Given a finite $\vocin$-structure $\mathfrak{B}$ with universe $V$, the output $f_A(\mathfrak{B})$ extends $\mathfrak{B}$ by one fresh element $s_X$ \emph{for each} subset $X \subseteq V$, and interprets
\[
  \ni_A^{f_A(\mathfrak{B})} \coloneqq \{ (s_X, v) : X \subseteq V,\ v \in X \},
\]
with all $\vocin$-relations unchanged and $\ni_B$ empty. Thus $\ni_A(s, v)$ reads ``$v$ belongs to the subset represented by $s$''.
In particular $s_{\emptyset}$ has no outgoing $\ni_A$-edge, and the output is nonempty even on the empty input.
The map is an isomorphism-invariant local transformation in the sense of Definition~\ref{def:localtrans}: it extends its input, all new tuples lie in the relation $\ni_A \in \vocwk \setminus \vocin$, and the construction is canonical in $\mathfrak{B}$.
Its output has $2^{|V|}$ fresh elements. As in Proposition~\ref{prop:threecol}.
The map $f_B$ is defined identically with $\ni_B$.

\emph{The input domain is definable.}
Fix an input $\mathfrak{A}$ with universe $D$, a split $D_A \subseteq D$, and let $\mathfrak{M}$ be the resulting middle structure.
Let
\[
  \mathrm{D}(x) \;\coloneqq\; \exists s\, \bigl( \ni_A(s, x) \vee \ni_B(s, x) \bigr) .
\]
Membership edges point only to input elements, and every input element lies in its own singleton subset on its own side. Hence $\mathrm{D}(x)$ defines exactly $D$ in $\mathfrak{M}$.

\paragraph{Represented subsets.}
For $a, b \in \dom(\mathfrak{M})$, let
\[
  \llbracket a, b \rrbracket \;\coloneqq\; \{ v \in D : \mathfrak{M} \models \ni_A(a, v) \vee \ni_B(b, v) \} .
\]
Two observations.
First, $\llbracket a, b \rrbracket \subseteq D$ for \emph{all} $a, b$: if $a$ is not an Alice-subset element, then $\ni_A(a, \cdot)$ is empty, and it contributes nothing, and likewise for $b$. No typing constraint on $a, b$ is needed.
Second, every subset $X \subseteq D$ is represented: $X = \llbracket s_{X \cap D_A},\, s_{X \cap D_B} \rrbracket$.
Thus, as $(a,b)$ ranges over $\dom(\mathfrak{M})^2$, the set $\llbracket a, b \rrbracket$ ranges exactly over the powerset of $D$.

\paragraph{The translation.}
Assign to each set variable $X$ two fresh individual variables $s_X, t_X$, and define $T$ by induction:
\begin{align*}
  T\bigl(R(\bar{x})\bigr) &\coloneqq R(\bar{x}), &T(x = y) &\coloneqq (x = y),\\
  T(x \in X) &\coloneqq \ni_A(s_X, x) \vee \ni_B(t_X, x), &T(\neg \vartheta) &\coloneqq \neg T(\vartheta)\\
  T(\vartheta_1 \vee \vartheta_2) &\coloneqq T(\vartheta_1) \vee T(\vartheta_2) &T(\vartheta_1 \wedge \vartheta_2) &\coloneqq T(\vartheta_1) \wedge T(\vartheta_2),\\
  T(\exists x\, \vartheta) &\coloneqq \exists x\, \bigl( \mathrm{D}(x) \wedge T(\vartheta) \bigr), &T(\forall x\, \vartheta) &\coloneqq \forall x\, \bigl( \mathrm{D}(x) \rightarrow T(\vartheta) \bigr),\\
  T(\exists X\, \vartheta) &\coloneqq \exists s_X \exists t_X\, T(\vartheta), &T(\forall X\, \vartheta) &\coloneqq \forall s_X \forall t_X\, T(\vartheta),
\end{align*}
and set $\varphi_{\psi} \coloneqq T(\psi)$.

\paragraph{Correctness.}
We show by induction on the $\mathrm{MSO}$ formula $\vartheta$: for every assignment sending each free individual variable $x$ to some $a_x \in D$ and each free set variable $X$ to a pair $(a_X, b_X) \in \dom(\mathfrak{M})^2$,
\[
  \mathfrak{M} \models T(\vartheta)\,[x \mapsto a_x,\ s_X \mapsto a_X,\ t_X \mapsto b_X]
  \iff
  \mathfrak{A} \models \vartheta\,[x \mapsto a_x,\ X \mapsto \llbracket a_X, b_X \rrbracket] .
\]
For atomic $R(\bar{x})$ this is the embedding of Definition~\ref{def:gluing}: since all arguments lie in $D$ and $R^{\mathfrak{M}} = R^{\mathfrak{A}}$, the atom holds in $\mathfrak{M}$ if and only if it holds in $\mathfrak{A}$.
For $x = y$ the claim is trivial, and for $x \in X$ it is the definition of $\llbracket \cdot, \cdot \rrbracket$.
Boolean connectives are immediate.
For individual quantifiers, the relativization to $\mathrm{D}$ makes the range of $x$ in $\mathfrak{M}$ exactly $D$, matching the range in $\mathfrak{A}$.
For set quantifiers, the pairs $(a_X, b_X)$ range over $\dom(\mathfrak{M})^2$, and by the two observations above the represented sets $\llbracket a_X, b_X \rrbracket$ range, possibly with repetitions, exactly over the subsets of $D$. Existential and universal set quantification therefore transfer in both directions.

For the sentence $\psi$ this yields $\mathfrak{M} \models \varphi_{\psi} \iff \mathfrak{A} \models \psi$, for every input and every split.
Hence $\Pi$ is cut-invariant and $\mathcal{P}(\Pi) = \mathcal{P}_{\psi}$.
\end{proof}

\begin{corollary}\label{cor:strict}
$\mathrm{MSO} \subsetneq \RABFO$: every $\mathrm{MSO}$-definable structural property also belongs to $\RABFO$, and the inclusion is strict.
\end{corollary}

\begin{proof}
Inclusion is Theorem~\ref{thm:msoinclusion}.
Strictness is Corollary~\ref{cor:msonotabove}: over the empty input vocabulary, $\mathcal{P}_{\mathrm{EVEN}}$ belongs to $\RABFO$ but is not $\mathrm{MSO}$-definable.
\end{proof}

The local transformations in this proof create $2^{|V|}$ fresh elements, so the construction does not adapt to the restricted variant $\RABzero$.
%===========new==================

\paragraph*{Second-order sentences in the aggregator.}
In a protocol, the aggregator uses a first-order sentence.
It can also use an $\mathrm{MSO}$ sentence, and this gives no new structural properties.

An \emph{$\mathrm{MSO}$ protocol} is specified by the same ingredients $(\vocwk, f_A, f_B, \varphi)$ as in Definition~\ref{def:protocol}, with one difference: $\varphi$ is an $\mathrm{MSO}$ sentence over $\vocwk$.
Its runs, its verdicts and cut-invariance are defined as for protocols.
We write $\mathsf{RAB}[\mathrm{MSO}]$ for the class of structural properties that are recognized by cut-invariant $\mathrm{MSO}$ protocols.

\begin{corollary}\label{cor:mso-aggregator}
$\mathsf{RAB}[\mathrm{MSO}] = \RABFO$.
More precisely, for every $\mathrm{MSO}$ protocol $\Pi$, there is a protocol $\Pi'$ with a first-order sentence that gives the same verdict as $\Pi$ on every input structure and every split.
\end{corollary}

\begin{proof}
Every first-order sentence is an $\mathrm{MSO}$ sentence, so $\RABFO \subseteq \mathsf{RAB}[\mathrm{MSO}]$.
For the other inclusion let $(\vocwk, f_A, f_B, \varphi)$ be the ingredients of $\Pi$.
The sentence $\varphi$ is evaluated in the middle structure, so its set variables range over sets of elements of the two local outputs.
Therefore the parties of $\Pi'$ add one subset element for each set of elements of their local output.
This is the construction of the proof of Theorem~\ref{thm:msoinclusion}, with the local outputs in place of the local inputs.

Let $\vocwk' \coloneqq \vocwk \cup \{\ni_A, \ni_B\}$.
On a local input $\mathfrak{B}$, Alice first computes $\mathfrak{O} \coloneqq f_A(\mathfrak{B})$.
Her output $f'_A(\mathfrak{B})$ extends $\mathfrak{O}$ by one fresh element $s_X$ for each subset $X \subseteq \dom(\mathfrak{O})$, and interprets
\[
  \ni_A^{f'_A(\mathfrak{B})} \coloneqq \{ (s_X, v) : X \subseteq \dom(\mathfrak{O}),\ v \in X \},
\]
with all relations of $\vocwk$ unchanged and $\ni_B$ empty.
Bob does the same with $f_B$ and $\ni_B$.
The map $f'_A$ is a local transformation.
Its output extends $\mathfrak{B}$, and its relations of $\vocin$ are those of $\mathfrak{O}$.
It is isomorphism-invariant: if $\mathfrak{B} \cong \mathfrak{B}'$, then there is an isomorphism $h$ from $f_A(\mathfrak{B})$ onto $f_A(\mathfrak{B}')$, and $h$ extends to the new outputs by sending $s_X$ to $s_{h(X)}$.
The same holds for $f'_B$.

Now consider an input structure and a split.
Let $\mathfrak{M}$ be the middle structure for $f_A$ and $f_B$, and let $\mathfrak{M}'$ be the middle structure for $f'_A$ and $f'_B$.
Then $\mathfrak{M}'$ is $\mathfrak{M}$ together with the subset elements and the two membership relations.
The formula $\mathrm{D}(x)$ of the proof of Theorem~\ref{thm:msoinclusion} now defines the universe of $\mathfrak{M}$ in $\mathfrak{M}'$, and the pairs of elements of $\mathfrak{M}'$ represent exactly the subsets of this universe.
Let $T$ be the translation of that proof, applied to $\mathrm{MSO}$ formulas over $\vocwk$.
The same induction as there shows that $\mathfrak{M}' \models T(\varphi)$ if and only if $\mathfrak{M} \models \varphi$.
Hence the protocol $\Pi'$ with the ingredients $(\vocwk', f'_A, f'_B, T(\varphi))$ gives the same verdict as $\Pi$.
\end{proof}

% ============ Reletevization to input ==================

\paragraph*{Relativization to the input.}
The sentence of the aggregator is evaluated in the middle structure.
Sometimes it has to say something about the input structure alone.
This is done by relativization, when the parties mark the elements of their local inputs.

Let $W \notin \vocin$ be a unary symbol.
For an $\mathrm{MSO}$ formula $\vartheta$ over $\vocin$, let $\vartheta^{\mathrm{in}}$ be the relativization of $\vartheta$ to $W$.
It restricts the quantifiers over elements to $W$, in the same way as the translation $T$ in the proof of Theorem~\ref{thm:msoinclusion} restricts them to $\mathrm{D}$.
Nothing else is changed, and in particular the quantifiers over sets are not changed.
We write $\vartheta^{\mathrm{in}}$ because, in our protocols, $W$ marks the elements of the input.

\begin{lemma}[Relativization to the input]\label{lem:input-sentence}
Let $f_A$ and $f_B$ be local transformations over a working vocabulary that contains $W$, and suppose that on every local input $\mathfrak{B}$ both of them interpret $W$ by $\dom(\mathfrak{B})$.
Then, for every $\mathrm{MSO}$ sentence $\chi$ over $\vocin$, every input structure $\mathfrak{A}$ and every split, the middle structure $\mathfrak{M}$ satisfies
\[
  \mathfrak{M} \models \chi^{\mathrm{in}}
  \quad \Longleftrightarrow \quad
  \mathfrak{A} \models \chi .
\]
\end{lemma}
\noindent
So $\chi^{\mathrm{in}}$ says that the input satisfies $\chi$.

\begin{proof}
This is the usual relativization argument.
Consider an input structure $\mathfrak{A}$ with universe $D$, a split, and the middle structure $\mathfrak{M}$.
In $\mathfrak{M}$ the symbol $W$ is interpreted by $D$, and $R^{\mathfrak{M}} = R^{\mathfrak{A}}$ for every $R \in \vocin$, by the read-only condition.
So the element variables of $\chi^{\mathrm{in}}$ range over $D$.
A set variable ranges over all sets of elements of $\mathfrak{M}$, but only the elements of such a set that lie in $D$ matter.
More precisely, an induction on the formula $\vartheta$ shows the following.
Assign elements of $D$ to the element variables and sets $Y \subseteq \dom(\mathfrak{M})$ to the set variables.
Then $\vartheta^{\mathrm{in}}$ holds in $\mathfrak{M}$ if and only if $\vartheta$ holds in $\mathfrak{A}$ when every set $Y$ is replaced by $Y \cap D$.
For the sentence $\chi$ this is the claim.
\end{proof}
% ---------------------------------------------------------------------------
% closure_properties.tex --- Boolean closure of RAB_fin[FO].
% ---------------------------------------------------------------------------

\paragraph*{Closure under Boolean operations.}
Structural properties here are properties of finite $\vocin$-structures over a fixed input vocabulary $\vocin$. The complement $\overline{\mathcal{P}}$ of a structural property $\mathcal{P}$ is taken within the class of all finite $\vocin$-structures.

\begin{proposition}\label{prop:boolean}
$\RABFO$ is closed under complement, union and intersection: if $\mathcal{P}_1, \mathcal{P}_2 \in \RABFO$, then $\overline{\mathcal{P}_1},\ \mathcal{P}_1 \cup \mathcal{P}_2,\ \mathcal{P}_1 \cap \mathcal{P}_2 \in \RABFO$. The same holds for the restricted variant $\RABzero$.
\end{proposition}

\begin{proof}
Let $(\tau^i, f_A^i, f_B^i, \varphi_i)$, for $i \in \{1,2\}$, be the ingredients of cut-invariant protocols $\Pi_i$ with $\mathcal{P}(\Pi_i) = \mathcal{P}_i$.

\paragraph{Complement.}
The protocol $(\tau^1, f_A^1, f_B^1, \neg\varphi_1)$ has, on every input $\mathfrak{A}$ and every split, the same runs as $\Pi_1$ and the negated verdict.
It is therefore cut-invariant, and it recognizes $\overline{\mathcal{P}_1}$.

\paragraph{Union and intersection.}

The natural idea is to let each party produce the local outputs of both protocols at once, superposed on its local input. The aggregator then evaluates $\varphi_1$ on the part that belongs to $\Pi_1$, and $\varphi_2$ on the part that belongs to $\Pi_2$.

On every single run this works (Lemma~\ref{lem:superposed-runs}). However, the map that superposes the two outputs is in general \emph{not} a local transformation, because it need not be isomorphism-invariant (Example~\ref{ex:superposition}). The solution is to fix the superposition once for each isomorphism type of local inputs, and to copy it to all local inputs of that type (Definitions~\ref{def:templates} and~\ref{def:combined}). A run of the resulting protocol on an input $\mathfrak{A}$ then reproduces the runs of $\Pi_1$ and $\Pi_2$, not on $\mathfrak{A}$ itself, but on an isomorphic copy of $\mathfrak{A}$ (Lemma~\ref{lem:combined-runs}).
This is enough, because $\mathcal{P}_1$ and $\mathcal{P}_2$ are closed under isomorphism (Lemma~\ref{lem:iso-closed}).

\paragraph*{The vocabulary of the combined protocol.}
Renaming the symbols of $\tau^1 \setminus \vocin$ if necessary, which affects neither cut-invariance nor the recognized structural property, we assume $\tau^1 \cap \tau^2 = \vocin$.
We fix two unary symbols $W_1, W_2 \notin \tau^1 \cup \tau^2$ and set
\[
  \tau \;\coloneqq\; \tau^1 \cup \tau^2 \cup \{W_1, W_2\},
  \qquad
  \delta_1(x) \coloneqq \neg W_2(x),
  \qquad
  \delta_2(x) \coloneqq \neg W_1(x) .
\]
The symbol $W_i$ will mark the fresh elements created on behalf of $\Pi_i$, so that $\delta_i$ selects the elements that $\Pi_i$ is allowed to see.

\paragraph*{Relativization.}
For a first-order formula $\vartheta$ and a unary formula $\delta(x)$, let $\vartheta^{\delta}$ denote the standard relativization: atomic formulas are unchanged, Boolean connectives commute with the operation, and $(\exists x\, \vartheta)^{\delta} = \exists x (\delta(x) \wedge \vartheta^{\delta})$, $(\forall x\, \vartheta)^{\delta} = \forall x (\delta(x) \rightarrow \vartheta^{\delta})$.
A routine induction shows: if $\delta$ defines a nonempty subset $S$ of a structure $\mathfrak{N}$, then $\mathfrak{N} \models \vartheta^{\delta}$ if and only if $\mathfrak{N}[S] \models \vartheta$, where the evaluation on the right reads only the symbols occurring in $\vartheta$.

\paragraph*{Renaming.}
Let $\mathfrak{O}$ be a structure and let $\rho$ be an injective map defined on $\dom(\mathfrak{O})$.
For a relation $R$ on $\dom(\mathfrak{O})$, we write $\rho(R)$ for the set of all tuples $(\rho(e_1), \dots, \rho(e_k))$ with $(e_1, \dots, e_k) \in R$.
The \emph{renaming of $\mathfrak{O}$ along $\rho$} is the structure $\rho[\mathfrak{O}]$ over the same vocabulary, with universe $\{ \rho(e) : e \in \dom(\mathfrak{O}) \}$ and relations $R^{\rho[\mathfrak{O}]} \coloneqq \rho(R^{\mathfrak{O}})$.
By construction, $\rho$ is an isomorphism from $\mathfrak{O}$ onto $\rho[\mathfrak{O}]$.
We shall use two elementary facts.

\begin{itemize}
\item[(R1)] \emph{Renaming preserves flat $\sigma$-extension.}
Let $\mathfrak{O}$ be a flat $\sigma$-extension of $\mathfrak{B}_0$, let $\iota \colon \mathfrak{B}_0 \to \mathfrak{B}$ be an isomorphism, and let $\rho$ be an injective map on $\dom(\mathfrak{O})$ that agrees with $\iota$ on $\dom(\mathfrak{B}_0)$.
Then $\rho[\mathfrak{O}]$ is a flat $\sigma$-extension of $\mathfrak{B}$ with the same number of fresh elements as $\mathfrak{O}$.
Indeed, $\dom(\mathfrak{B}) = \rho(\dom(\mathfrak{B}_0)) \subseteq \dom(\rho[\mathfrak{O}])$, and for $R \in \vocin$ we have
$R^{\rho[\mathfrak{O}]} = \rho(R^{\mathfrak{O}}) = \iota(R^{\mathfrak{B}_0}) = R^{\mathfrak{B}}$.
\item[(R2)] \emph{Renaming commutes with unions.}
Suppose that a structure $\mathfrak{N}$ is the union of structures $\mathfrak{N}_1, \dots, \mathfrak{N}_l$: its universe is the union of their universes, and each of its relations is the union of the corresponding relations (a symbol that is not in the vocabulary of some $\mathfrak{N}_m$ is read as empty there).
If $\rho$ is an injective map on $\dom(\mathfrak{N})$, then $\rho[\mathfrak{N}]$ is the union of $\rho[\mathfrak{N}_1], \dots, \rho[\mathfrak{N}_l]$, where each $\mathfrak{N}_m$ is renamed along the restriction of $\rho$ to its universe.
\end{itemize}

\paragraph*{Flat copies.}
A \emph{flat copy} of a flat $\sigma$-extension $\mathfrak{O}$ of $\mathfrak{B}$ is a renaming $\rho[\mathfrak{O}]$ along an injective map $\rho$ that fixes every element of $\mathfrak{B}$.
By (R1), applied to the identity of $\mathfrak{B}$, a flat copy is again a flat $\sigma$-extension of $\mathfrak{B}$. It differs from $\mathfrak{O}$ only in the names of the fresh elements.

The word \emph{copy} is used in two other fixed phrases, in which no element has to stay fixed: an \emph{isomorphic copy} of a structure is any structure isomorphic to it, and the \emph{standard copies} are introduced in Definition~\ref{def:templates}.

\paragraph*{Gluing.}
Let $\mathfrak{A}$ be an input structure with universe $D$, split along $D_A$, and let $D_B = D \setminus D_A$.
Let $\mathfrak{O}_A$ be a flat $\sigma$-extension of $\mathfrak{A}[D_A]$ and $\mathfrak{O}_B$ a flat $\sigma$-extension of $\mathfrak{A}[D_B]$ such that $\dom(\mathfrak{O}_A) \cap \dom(\mathfrak{O}_B) = \emptyset$.
We write
\[
  \bigsqcup(\mathfrak{A},\, \mathfrak{O}_A,\, \mathfrak{O}_B)
\]
for the union of the three structures $\mathfrak{O}_A$, $\mathfrak{O}_B$ and $\mathfrak{A}$, exactly as in Definition~\ref{def:gluing}: its universe is $\dom(\mathfrak{O}_A) \cup \dom(\mathfrak{O}_B)$, and $R^{\mathfrak{O}_A} \cup R^{\mathfrak{O}_B} \cup R^{\mathfrak{A}}$ interprets each $R \in \sigma$, where the third set is empty for $R \notin \vocin$.
In this notation, the middle structure of the run of a protocol $(\sigma, f_A, f_B, \varphi)$ on $\mathfrak{A}$ split along $D_A$ is $\bigsqcup(\mathfrak{A},\, \mathfrak{O}_A,\, \mathfrak{O}_B)$, where $\mathfrak{O}_A$ is a flat copy of $f_A(\mathfrak{A}[D_A])$ and $\mathfrak{O}_B$ is a flat copy of $f_B(\mathfrak{A}[D_B])$ with disjoint universes.

%==============Super Position========================

\paragraph{Superposition}\label{app:boolean-superposition}
\begin{definition}[Superposition]\label{def:superposition}
Let $\mathfrak{B}$ be a finite $\vocin$-structure, let $\mathfrak{O}^1$ be a flat $\tau^1$-extension of $\mathfrak{B}$ and $\mathfrak{O}^2$ a flat $\tau^2$-extension of $\mathfrak{B}$, and suppose that they have no fresh element in common, that is, $\dom(\mathfrak{O}^1) \cap \dom(\mathfrak{O}^2) = \dom(\mathfrak{B})$.
Let $N^i \coloneqq \dom(\mathfrak{O}^i) \setminus \dom(\mathfrak{B})$ be the set of fresh elements of $\mathfrak{O}^i$.
The \emph{superposition} $\mathfrak{O}^1 \boxplus \mathfrak{O}^2$ is the $\tau$-structure with universe $\dom(\mathfrak{O}^1) \cup \dom(\mathfrak{O}^2)$ and relations
\[
  R^{\mathfrak{O}^1 \boxplus \mathfrak{O}^2} \coloneqq
  \begin{cases}
    R^{\mathfrak{B}} & \text{if } R \in \vocin,\\
    R^{\mathfrak{O}^i} & \text{if } R \in \tau^i \setminus \vocin,\\
    N^i & \text{if } R = W_i .
  \end{cases}
\]
\end{definition}

The superposition is a flat $\tau$-extension of $\mathfrak{B}$.
Its fresh elements are those of $\mathfrak{O}^1$, marked by $W_1$, together with those of $\mathfrak{O}^2$, marked by $W_2$.

The following lemma shows how we can combine two protocols using the idea of superposition. While this lemma alone is not enough to prove the main theorem (closure under union and intersection), it serves as an intermediate step for showing the existence of union and intersection protocols.

\begin{lemma}[Superposed runs]\label{lem:superposed-runs}
Let $\mathfrak{A}$ be an input structure with universe $D$, split along $D_A$.
For $i \in \{1,2\}$, let $\mathfrak{O}^i_A$ be a flat copy of $f^i_A(\mathfrak{A}[D_A])$ and let $\mathfrak{O}^i_B$ be a flat copy of $f^i_B(\mathfrak{A}[D_B])$, such that the sets of fresh elements of these four structures are pairwise disjoint and disjoint from $D$.
Then the structure
\[
  \mathfrak{M}^{\boxplus} \;\coloneqq\; \bigsqcup \bigl( \mathfrak{A},\;\, \mathfrak{O}^1_A \boxplus \mathfrak{O}^2_A,\;\, \mathfrak{O}^1_B \boxplus \mathfrak{O}^2_B \bigr)
\]
satisfies, for $i \in \{1,2\}$,
\[
  \mathfrak{M}^{\boxplus} \models \varphi_i^{\delta_i}
  \quad \Longleftrightarrow \quad
  \mathfrak{A} \in \mathcal{P}_i .
\]
\end{lemma}
\noindent
We call a structure $\mathfrak{M}^{\boxplus}$ of this form a \emph{superposed middle structure} of $\mathfrak{A}$ split along $D_A$.

\begin{proof}
We treat $i = 1$. The case $i = 2$ is symmetric.
Write $N^i_A$ and $N^i_B$ for the sets of fresh elements of $\mathfrak{O}^i_A$ and $\mathfrak{O}^i_B$.
The universe of $\mathfrak{M}^{\boxplus}$ is $D \cup N^1_A \cup N^2_A \cup N^1_B \cup N^2_B$, and by Definition~\ref{def:superposition} we have $W_2^{\mathfrak{M}^{\boxplus}} = N^2_A \cup N^2_B$.
Hence $\delta_1$ defines in $\mathfrak{M}^{\boxplus}$ the set
\[
  S_1 \;\coloneqq\; D \cup N^1_A \cup N^1_B .
\]
Let $\mathfrak{M}_1 \coloneqq \bigsqcup(\mathfrak{A},\, \mathfrak{O}^1_A,\, \mathfrak{O}^1_B)$.
This is the middle structure of the run of $\Pi_1$ on $\mathfrak{A}$ split along $D_A$, and its universe is $S_1$.
We claim that
\[
  \mathfrak{M}^{\boxplus}[S_1] \mathbin{\restriction} \tau^1 \;=\; \mathfrak{M}_1 .
\]
Let $R \in \tau^1$.
If $R \in \tau^1 \setminus \vocin$, then the two superpositions interpret $R$ as $\mathfrak{O}^1_A$ and $\mathfrak{O}^1_B$ do, and $\mathfrak{A}$ contributes no tuple. So $R^{\mathfrak{M}^{\boxplus}} = R^{\mathfrak{O}^1_A} \cup R^{\mathfrak{O}^1_B} = R^{\mathfrak{M}_1}$, and all these tuples lie within $S_1$.
If $R \in \vocin$, then the two superpositions interpret $R$ as the local inputs do, so $R^{\mathfrak{M}^{\boxplus}} = R^{\mathfrak{A}[D_A]} \cup R^{\mathfrak{A}[D_B]} \cup R^{\mathfrak{A}} = R^{\mathfrak{A}}$. Likewise $R^{\mathfrak{M}_1} = R^{\mathfrak{A}}$ by the read-only condition, and all these tuples lie within $D \subseteq S_1$.
This proves the claim.

The set $S_1$ is nonempty, since local outputs are nonempty.
By the relativization lemma and the claim,
\[
  \mathfrak{M}^{\boxplus} \models \varphi_1^{\delta_1}
  \iff \mathfrak{M}^{\boxplus}[S_1] \models \varphi_1
  \iff \mathfrak{M}_1 \models \varphi_1
  \iff \mathfrak{A} \in \mathcal{P}_1 ,
\]
where the second step uses that $\varphi_1$ is a sentence over $\tau^1$, and the last step is the definition of $\mathcal{P}_1 = \mathcal{P}(\Pi_1)$ for the cut-invariant protocol $\Pi_1$ (Definition~\ref{def:cutinv}).
\end{proof}

It is tempting to define the combined transformation of Alice as the map that sends a local input $\mathfrak{B}$ to the superposition of (flat copies of) $f^1_A(\mathfrak{B})$ and $f^2_A(\mathfrak{B})$.
This map assigns to every $\mathfrak{B}$ a flat $\tau$-extension of $\mathfrak{B}$, so it satisfies every requirement of Definition~\ref{def:localtrans} except, possibly, isomorphism-invariance.
The following example shows that isomorphism-invariance can indeed fail.

%=============== Example =================================================

\begin{myexample}\label{ex:superposition}
Let $\vocin = \emptyset$, so that local inputs are finite sets, and let $\tau^1 = \{P\}$ and $\tau^2 = \{Q\}$, where $P$ and $Q$ are unary.
Let $f^1$ be a map that marks exactly one element of every nonempty local input with $P$ and creates no fresh element (on the empty local input, it creates one fresh element, which is not marked).
Which element is marked is up to $f^1$. The choice may depend, for instance, on the names of the elements.
Whatever the choices are, $f^1$ is isomorphism-invariant: two isomorphic local inputs have the same number $n$ of elements, both outputs are sets with $n$ elements exactly one of which is in $P$, and any bijection that maps the marked element to the marked element is an isomorphism between the two outputs.
Hence $f^1$ is a local transformation.
Let $f^2$ be a local transformation of the same kind, with $Q$ in place of $P$.
Such transformations do occur in cut-invariant protocols: for example, if both parties apply $f^1$ and the sentence is $\exists x\, P(x)$, the protocol is cut-invariant and recognizes the nonempty sets.

Now suppose that, on the local input with universe $\{1,2\}$, both $f^1$ and $f^2$ mark the element $1$, while on the local input with universe $\{3,4\}$, the map $f^1$ marks $3$ and the map $f^2$ marks $4$.
The two superpositions are
\[
  \bigl( \{1,2\};\; P = \{1\},\; Q = \{1\} \bigr)
  \qquad \text{and} \qquad
  \bigl( \{3,4\};\; P = \{3\},\; Q = \{4\} \bigr) ,
\]
with $W_1$ and $W_2$ empty, since there are no fresh elements.
Each transformation alone behaves consistently on the two inputs: the two outputs of $f^1$ are isomorphic, and the two outputs of $f^2$ are isomorphic too.
But the two superpositions are not isomorphic, although the local inputs $\{1,2\}$ and $\{3,4\}$ are: the first superposition satisfies $\exists x\, (P(x) \wedge Q(x))$, and the second does not.
Hence the map $\mathfrak{B} \mapsto f^1(\mathfrak{B}) \boxplus f^2(\mathfrak{B})$ is not isomorphism-invariant, although $f^1$ and $f^2$ are.
\end{myexample}

The example isolates the difficulty.
For two isomorphic local inputs, isomorphism-invariance of $f^1$ provides an isomorphism between the two outputs of $f^1$, and isomorphism-invariance of $f^2$ provides an isomorphism between the two outputs of $f^2$.
Nothing relates these two isomorphisms.
An isomorphism between the two superpositions would have to do both at once.

One might wonder how to use the intermediate lemma for superposed runs to construct the combined protocols. As discussed earlier, we do not ask a combined run to contain the runs of both protocols on the \emph{same} local inputs. Instead, we fix the superposition once for each isomorphism type of local inputs. Then we copy it to all local inputs of that type (Definitions~\ref{def:templates} and~\ref{def:combined}). A run of the resulting protocol on an input $\mathfrak{A}$ then reproduces the runs of $\Pi_1$ and $\Pi_2$, not on $\mathfrak{A}$ itself, but on an isomorphic copy of $\mathfrak{A}$ (Lemma~\ref{lem:combined-runs}).

%=============== Standard copy and Template ==========

Two finite $\vocin$-structures have the same \emph{isomorphism type} if they are isomorphic. We write $\mathrm{tp}(\mathfrak{B})$ for the isomorphism type of $\mathfrak{B}$.
The construction has three ingredients: a \emph{standard copy} of each isomorphism type. A \emph{template}, which is the superposition fixed once, on the standard copy. And \emph{attachment maps}, which copy the template onto each concrete local input.

\begin{definition}[Standard copies, templates, attachment maps]\label{def:templates}
Fix two disjoint infinite sets $\mathcal{N}_A$ and $\mathcal{N}_B$, whose elements we call \emph{names}.
For every isomorphism type $t$ of finite $\vocin$-structures, fix the following objects.
\begin{enumerate}
\item A structure $\mathfrak{S}_A(t)$ of type $t$ whose universe is a subset of $\mathcal{N}_A$.
We call it the \emph{standard copy of $t$ for Alice}.
\item A flat copy $\mathfrak{O}^1_A(t)$ of $f^1_A(\mathfrak{S}_A(t))$ and a flat copy $\mathfrak{O}^2_A(t)$ of $f^2_A(\mathfrak{S}_A(t))$ whose fresh elements are names in $\mathcal{N}_A$, and which have no fresh element in common.
Their superposition
\[
  \mathfrak{T}_A(t) \;\coloneqq\; \mathfrak{O}^1_A(t) \boxplus \mathfrak{O}^2_A(t)
\]
is the \emph{template of $t$ for Alice}.
It is a flat $\tau$-extension of $\mathfrak{S}_A(t)$, and its universe is a subset of $\mathcal{N}_A$.
\end{enumerate}
Moreover, for every finite $\vocin$-structure $\mathfrak{B}$, with $t = \mathrm{tp}(\mathfrak{B})$, fix the following object.
\begin{enumerate}
\setcounter{enumi}{2}
\item An injective map $\alpha_{\mathfrak{B}}$, defined on the universe of $\mathfrak{T}_A(t)$, whose restriction to the universe of $\mathfrak{S}_A(t)$ is an isomorphism from $\mathfrak{S}_A(t)$ onto $\mathfrak{B}$.
We call it the \emph{attachment map of $\mathfrak{B}$ for Alice}.
\end{enumerate}
The standard copies $\mathfrak{S}_B(t)$, the templates $\mathfrak{T}_B(t) = \mathfrak{O}^1_B(t) \boxplus \mathfrak{O}^2_B(t)$ and the attachment maps $\beta_{\mathfrak{B}}$ for Bob are fixed in the same way, from $f^1_B$, $f^2_B$ and the names in $\mathcal{N}_B$.
\end{definition}

All these objects exist.
An infinite set of names contains an isomorphic copy of every finite structure, and enough further names for the finitely many fresh elements of the two outputs.
Since $\mathfrak{S}_A(t)$ and $\mathfrak{B}$ have the same isomorphism type, there is an isomorphism from $\mathfrak{S}_A(t)$ onto $\mathfrak{B}$. It extends to an injective map on the universe of the template: send the fresh elements of the template to pairwise distinct elements outside $\dom(\mathfrak{B})$.

The names in $\mathcal{N}_A$ and $\mathcal{N}_B$ are disjoint so that a standard copy for Alice and a standard copy for Bob can always be the two local inputs of one and the same input structure. This is used in Lemma~\ref{lem:combined-runs}.

\begin{definition}[The combined transformations]\label{def:combined}
For every finite $\vocin$-structure $\mathfrak{B}$, with $t = \mathrm{tp}(\mathfrak{B})$, let
\[
  g_A(\mathfrak{B}) \;\coloneqq\; \alpha_{\mathfrak{B}}\bigl[ \mathfrak{T}_A(t) \bigr],
  \qquad
  g_B(\mathfrak{B}) \;\coloneqq\; \beta_{\mathfrak{B}}\bigl[ \mathfrak{T}_B(t) \bigr] .
\]
\end{definition}

That is, the output of Alice on a local input $\mathfrak{B}$ is the template of the isomorphism type of $\mathfrak{B}$, attached to $\mathfrak{B}$ along the fixed isomorphism from the standard copy.

In Example~\ref{ex:superposition}, all two-element sets have the same isomorphism type, with a single template: either $P$ and $Q$ mark the same element in it, or they mark different elements.
The local inputs $\{1,2\}$ and $\{3,4\}$ both receive a renaming of this one template, so their outputs are isomorphic.
Note that the output on $\{3,4\}$ no longer contains the outputs of $f^1$ and $f^2$ on $\{3,4\}$ itself. It contains the outputs of $f^1$ and $f^2$ on the standard copy, renamed.

\begin{lemma}\label{lem:combined-local}
The maps $g_A$ and $g_B$ are local transformations over $\tau$.
Moreover, on a local input of isomorphism type $t$, the output of $g_A$ has as many fresh elements as $f^1_A(\mathfrak{S}_A(t))$ and $f^2_A(\mathfrak{S}_A(t))$ have together, and similarly for $g_B$.
\end{lemma}

\begin{proof}
We consider $g_A$. The argument for $g_B$ is the same.
Let $\mathfrak{B}$ be a finite $\vocin$-structure and $t = \mathrm{tp}(\mathfrak{B})$.
The template $\mathfrak{T}_A(t)$ is a flat $\tau$-extension of $\mathfrak{S}_A(t)$, and $\alpha_{\mathfrak{B}}$ is an injective map on its universe that agrees on $\dom(\mathfrak{S}_A(t))$ with an isomorphism from $\mathfrak{S}_A(t)$ onto $\mathfrak{B}$.
By (R1), $g_A(\mathfrak{B}) = \alpha_{\mathfrak{B}}[\mathfrak{T}_A(t)]$ is a flat $\tau$-extension of $\mathfrak{B}$ with as many fresh elements as $\mathfrak{T}_A(t)$, that is, as many as $\mathfrak{O}^1_A(t)$ and $\mathfrak{O}^2_A(t)$ have together.

For isomorphism-invariance, let $\mathfrak{B} \cong \mathfrak{B}'$.
Then $\mathfrak{B}$ and $\mathfrak{B}'$ have the same isomorphism type $t$, so $g_A(\mathfrak{B}) = \alpha_{\mathfrak{B}}[\mathfrak{T}_A(t)]$ and $g_A(\mathfrak{B}') = \alpha_{\mathfrak{B}'}[\mathfrak{T}_A(t)]$ are renamings of the same template $\mathfrak{T}_A(t)$.
A renaming transports every relation of the structure, that is, every relation of $\tau$ and not only those of $\vocin$: for every $R \in \tau$,
\[
  R^{g_A(\mathfrak{B})} = \alpha_{\mathfrak{B}}\bigl(R^{\mathfrak{T}_A(t)}\bigr)
  \qquad \text{and} \qquad
  R^{g_A(\mathfrak{B}')} = \alpha_{\mathfrak{B}'}\bigl(R^{\mathfrak{T}_A(t)}\bigr) .
\]
Let $h \coloneqq \alpha_{\mathfrak{B}'} \circ \alpha_{\mathfrak{B}}^{-1}$.
Since both attachment maps are injective, $h$ is a bijection from the universe of $g_A(\mathfrak{B})$ onto the universe of $g_A(\mathfrak{B}')$, and for every $R \in \tau$,
\[
  h\bigl(R^{g_A(\mathfrak{B})}\bigr)
  = \alpha_{\mathfrak{B}'}\bigl(R^{\mathfrak{T}_A(t)}\bigr)
  = R^{g_A(\mathfrak{B}')} .
\]
Hence $h$ is an isomorphism from $g_A(\mathfrak{B})$ onto $g_A(\mathfrak{B}')$. 
\end{proof}

The following diagram shows a run with the transformations $g_A$ and $g_B$ on an input structure $\mathfrak{A}$ split along $D_A$.
Here $t_A = \mathrm{tp}(\mathfrak{A}[D_A])$ and $t_B = \mathrm{tp}(\mathfrak{A}[D_B])$ are the isomorphism types of the two local inputs, and $\alpha = \alpha_{\mathfrak{A}[D_A]}$ and $\beta = \beta_{\mathfrak{A}[D_B]}$ are their attachment maps.
The upper half is the side of Alice and the lower half is the side of Bob.
\[
\begin{tikzcd}[column sep=3.6em, row sep=2.6em]
\mathfrak{S}_A(t_A)
  \arrow[r, "{f^1_A,\ f^2_A}", "(2)"']
& \bigl( \mathfrak{O}^1_A(t_A),\ \mathfrak{O}^2_A(t_A) \bigr)
  \arrow[r, "\boxplus", "(3)"']
& \mathfrak{T}_A(t_A)
  \arrow[d, "\alpha", "(4)"']
\\
\mathfrak{A}[D_A]
  \arrow[u, "(1)"]
  \arrow[rr, dashed, "g_A"]
& & g_A(\mathfrak{A}[D_A])
  \arrow[d, "(5)"']
\\
\mathfrak{A}
  \arrow[u]
  \arrow[d]
  \arrow[rr, "(5)"']
& & \mathfrak{M}
\\
\mathfrak{A}[D_B]
  \arrow[d, "(1)"']
  \arrow[rr, dashed, "g_B"']
& & g_B(\mathfrak{A}[D_B])
  \arrow[u, "(5)"]
\\
\mathfrak{S}_B(t_B)
  \arrow[r, "(2)", "{f^1_B,\ f^2_B}"']
& \bigl( \mathfrak{O}^1_B(t_B),\ \mathfrak{O}^2_B(t_B) \bigr)
  \arrow[r, "(3)", "\boxplus"']
& \mathfrak{T}_B(t_B)
  \arrow[u, "\beta"', "(4)"]
\end{tikzcd}
\]
The solid arrows are the steps of the construction, and the dashed arrows are the resulting transformations $g_A$ and $g_B$.
The two arrows without a label split $\mathfrak{A}$ into the two local inputs.
We describe the steps for Alice. The steps for Bob are the same.
\begin{enumerate}
\item[(1)] Alice passes from her actual local input $\mathfrak{A}[D_A]$ to the standard copy $\mathfrak{S}_A(t_A)$ of its isomorphism type.
The two structures are isomorphic, but in general they have different elements.
\item[(2)] The local transformations $f^1_A$ and $f^2_A$ of the two protocols are applied to the standard copy, and not to the actual local input.
This gives the flat copies $\mathfrak{O}^1_A(t_A)$ and $\mathfrak{O}^2_A(t_A)$ of $f^1_A(\mathfrak{S}_A(t_A))$ and $f^2_A(\mathfrak{S}_A(t_A))$ from Definition~\ref{def:templates}.
\item[(3)] The two flat copies are superposed.
The result is the template $\mathfrak{T}_A(t_A)$, which is a flat $\tau$-extension of the standard copy.
\item[(4)] Alice goes back to her actual local input: the template is renamed along the attachment map $\alpha$.
This map sends the standard copy isomorphically onto $\mathfrak{A}[D_A]$, and the fresh elements of the template to fresh elements.
The result is the local output $g_A(\mathfrak{A}[D_A]) = \alpha[\mathfrak{T}_A(t_A)]$, which is a flat $\tau$-extension of $\mathfrak{A}[D_A]$ (Lemma~\ref{lem:combined-local}).
\item[(5)] As in every run, the middle structure is $\mathfrak{M} = \bigsqcup(\mathfrak{A},\, \mathfrak{O}_A,\, \mathfrak{O}_B)$, where $\mathfrak{O}_A$ and $\mathfrak{O}_B$ are flat copies of the two local outputs with disjoint universes.
\end{enumerate}
Steps (2) and (3) are the same for all local inputs of isomorphism type $t_A$: the first row of the diagram is fixed once for each isomorphism type, and only steps (1) and (4) depend on the actual local input.
The same holds for the last row and Bob.

The next lemma states that a run with the transformations $g_A$ and $g_B$ is, up to renaming, a superposed run on an isomorphic copy of the input whose local inputs are standard copies.

\begin{lemma}[Runs of the combined protocol]\label{lem:combined-runs}
Let $\mathfrak{A}$ be an input structure with universe $D$, split along $D_A$, and let $t_A \coloneqq \mathrm{tp}(\mathfrak{A}[D_A])$ and $t_B \coloneqq \mathrm{tp}(\mathfrak{A}[D_B])$.
Let $\mathfrak{M}$ be the middle structure of this run for the local transformations $g_A$ and $g_B$.
Then there are an input structure $\mathfrak{A}^{\circ}$ with universe $D^{\circ}$ and a set $D^{\circ}_A \subseteq D^{\circ}$, with $D^{\circ}_B \coloneqq D^{\circ} \setminus D^{\circ}_A$, such that:
\begin{enumerate}
\item $\mathfrak{A}^{\circ} \cong \mathfrak{A}$.
\item The local inputs of $\mathfrak{A}^{\circ}$ split along $D^{\circ}_A$ are the standard copies: $\mathfrak{A}^{\circ}[D^{\circ}_A] = \mathfrak{S}_A(t_A)$ and $\mathfrak{A}^{\circ}[D^{\circ}_B] = \mathfrak{S}_B(t_B)$.
\item $\mathfrak{M} \;\cong\; \bigsqcup\bigl( \mathfrak{A}^{\circ},\; \mathfrak{T}_A(t_A),\; \mathfrak{T}_B(t_B) \bigr)$.
\end{enumerate}
\end{lemma}

\begin{proof}
Let $\alpha \coloneqq \alpha_{\mathfrak{A}[D_A]}$ and $\beta \coloneqq \beta_{\mathfrak{A}[D_B]}$ be the attachment maps of the two local inputs, so that $g_A(\mathfrak{A}[D_A]) = \alpha[\mathfrak{T}_A(t_A)]$ and $g_B(\mathfrak{A}[D_B]) = \beta[\mathfrak{T}_B(t_B)]$.
The two local outputs $\alpha[\mathfrak{T}_A(t_A)]$ and $\beta[\mathfrak{T}_B(t_B)]$ need not have disjoint universes: the attachment maps are fixed separately for each local input, so a fresh element of the local output of Alice may also be an element of the local output of Bob.
As in every run, the fresh elements are therefore renamed before gluing (Definition~\ref{def:gluing}).
In the notation of the paragraph on gluing, $\mathfrak{M} = \bigsqcup(\mathfrak{A},\, \mathfrak{O}_A,\, \mathfrak{O}_B)$, where $\mathfrak{O}_A$ is a flat copy of $\alpha[\mathfrak{T}_A(t_A)]$ and $\mathfrak{O}_B$ is a flat copy of $\beta[\mathfrak{T}_B(t_B)]$, with disjoint universes.

Consider the side of Alice.
By Lemma~\ref{lem:combined-local}, the local output $\alpha[\mathfrak{T}_A(t_A)]$ is a flat $\tau$-extension of the local input $\mathfrak{A}[D_A]$, whose universe is $D_A$.
By the definition of a flat copy, $\mathfrak{O}_A = \kappa\bigl[\alpha[\mathfrak{T}_A(t_A)]\bigr]$ for an injective map $\kappa$ that fixes every element of $D_A$, that is, $\kappa(e) = e$ for every $e \in D_A$.
Thus $\kappa$ leaves the elements of the local input where they are, and gives new names only to the fresh elements of the local output.
Altogether, the template is renamed twice: first along $\alpha$, which gives the local output, and then along $\kappa$, which gives its flat copy.
Let
\[
  \alpha' \;\coloneqq\; \kappa \circ \alpha .
\]
Then $\mathfrak{O}_A = \alpha'[\mathfrak{T}_A(t_A)]$.
Moreover, $\alpha'$ agrees with $\alpha$ on the universe of $\mathfrak{S}_A(t_A)$: the map $\alpha$ sends an element $s$ of this universe to an element of $D_A$, and $\kappa$ fixes this element, so $\alpha'(s) = \alpha(s)$.
The maps $\alpha$ and $\alpha'$ can differ only on the fresh elements of the template.
In the same way, $\mathfrak{O}_B = \beta'[\mathfrak{T}_B(t_B)]$ for an injective map $\beta'$ that agrees with $\beta$ on the universe of $\mathfrak{S}_B(t_B)$.
To summarize:
\begin{itemize}
\item[(i)] $\alpha'$ is an injective map on the universe of $\mathfrak{T}_A(t_A)$, and its restriction to the universe of $\mathfrak{S}_A(t_A)$ is an isomorphism from $\mathfrak{S}_A(t_A)$ onto $\mathfrak{A}[D_A]$.
\item[(ii)] $\beta'$ is an injective map on the universe of $\mathfrak{T}_B(t_B)$, and its restriction to the universe of $\mathfrak{S}_B(t_B)$ is an isomorphism from $\mathfrak{S}_B(t_B)$ onto $\mathfrak{A}[D_B]$.
\item[(iii)] the images of $\alpha'$ and $\beta'$ are disjoint, since they are the universes of $\mathfrak{O}_A$ and $\mathfrak{O}_B$.
\end{itemize}
The universes of $\mathfrak{T}_A(t_A)$ and $\mathfrak{T}_B(t_B)$ are disjoint, because the first consists of names in $\mathcal{N}_A$ and the second of names in $\mathcal{N}_B$.
Hence
\[
  \rho \;\coloneqq\; \alpha' \cup \beta'
\]
is a well-defined map on the union of the two universes, and it is injective by (i)--(iii).

\emph{The structure $\mathfrak{A}^{\circ}$.}
Let $D^{\circ}_A$ be the universe of $\mathfrak{S}_A(t_A)$, let $D^{\circ}_B$ be the universe of $\mathfrak{S}_B(t_B)$, let $D^{\circ} \coloneqq D^{\circ}_A \cup D^{\circ}_B$, and let $\lambda$ be the restriction of $\rho$ to $D^{\circ}$.
By (i) and (ii), $\lambda$ maps $D^{\circ}_A$ bijectively onto $D_A$ and $D^{\circ}_B$ bijectively onto $D_B$. So $\lambda$ is a bijection from $D^{\circ}$ onto $D$.
We define
\[
  \mathfrak{A}^{\circ} \;\coloneqq\; \lambda^{-1}[\mathfrak{A}] ,
\]
the renaming of $\mathfrak{A}$ along $\lambda^{-1}$.
Its universe is $D^{\circ}$, and $\lambda$ is an isomorphism from $\mathfrak{A}^{\circ}$ onto $\mathfrak{A}$.
This proves item~1.

\emph{Item~2.}
Since $\lambda$ is an isomorphism from $\mathfrak{A}^{\circ}$ onto $\mathfrak{A}$ that maps $D^{\circ}_A$ onto $D_A$, its restriction to $D^{\circ}_A$ is an isomorphism from $\mathfrak{A}^{\circ}[D^{\circ}_A]$ onto $\mathfrak{A}[D_A]$.
By (i), the same map is an isomorphism from $\mathfrak{S}_A(t_A)$ onto $\mathfrak{A}[D_A]$.
The structures $\mathfrak{A}^{\circ}[D^{\circ}_A]$ and $\mathfrak{S}_A(t_A)$ have the same universe $D^{\circ}_A$ and are mapped by the same injective map onto the same structure. Therefore they are equal.
The same argument, with (ii), gives $\mathfrak{A}^{\circ}[D^{\circ}_B] = \mathfrak{S}_B(t_B)$.

\emph{Item~3.}
By item~2, $\mathfrak{T}_A(t_A)$ is a flat $\tau$-extension of $\mathfrak{A}^{\circ}[D^{\circ}_A]$ and $\mathfrak{T}_B(t_B)$ is a flat $\tau$-extension of $\mathfrak{A}^{\circ}[D^{\circ}_B]$, and their universes are disjoint.
Hence the structure
\[
  \mathfrak{M}^{\circ} \;\coloneqq\; \bigsqcup\bigl( \mathfrak{A}^{\circ},\; \mathfrak{T}_A(t_A),\; \mathfrak{T}_B(t_B) \bigr)
\]
is defined, and its universe is the domain of $\rho$.
By (R2), the renaming $\rho[\mathfrak{M}^{\circ}]$ is the union of the three structures
\[
  \rho[\mathfrak{T}_A(t_A)] = \alpha'[\mathfrak{T}_A(t_A)] = \mathfrak{O}_A ,
  \qquad
  \rho[\mathfrak{T}_B(t_B)] = \beta'[\mathfrak{T}_B(t_B)] = \mathfrak{O}_B ,
  \qquad
  \rho[\mathfrak{A}^{\circ}] = \lambda[\mathfrak{A}^{\circ}] = \mathfrak{A} .
\]
That is, $\rho[\mathfrak{M}^{\circ}] = \bigsqcup(\mathfrak{A},\, \mathfrak{O}_A,\, \mathfrak{O}_B) = \mathfrak{M}$.
Since $\rho$ is an isomorphism from $\mathfrak{M}^{\circ}$ onto $\rho[\mathfrak{M}^{\circ}]$, we obtain $\mathfrak{M}^{\circ} \cong \mathfrak{M}$.
\end{proof}

The proof is summarized by the following diagram, in which the horizontal maps are isomorphisms and the vertical maps are the embeddings of the input structures into the middle structures:
\[
\begin{tikzcd}[column sep=3.2em, row sep=2.2em]
\bigsqcup \bigl( \mathfrak{A}^{\circ},\, \mathfrak{T}_A(t_A),\, \mathfrak{T}_B(t_B) \bigr) \arrow[r, "\rho"] & \mathfrak{M} \\
\mathfrak{A}^{\circ} \arrow[u, hook] \arrow[r, "\lambda"] & \mathfrak{A} \arrow[u, hook]
\end{tikzcd}
\]

Finally, we want to show that for any two protocols, there exist combined protocols for their union and intersection. Let $\Pi_{\cup}$ and $\Pi_{\cap}$ be the protocols with the ingredients
\[
  \bigl( \tau,\, g_A,\, g_B,\, \varphi_1^{\delta_1} \vee \varphi_2^{\delta_2} \bigr)
  \qquad \text{and} \qquad
  \bigl( \tau,\, g_A,\, g_B,\, \varphi_1^{\delta_1} \wedge \varphi_2^{\delta_2} \bigr) ,
\]
with $g_A$ and $g_B$ from Definition~\ref{def:combined}.
By Lemma~\ref{lem:combined-local}, these are protocols.
The relativizations are necessary: without them, a universally quantified $\varphi_1$ would inspect the elements created on behalf of $\Pi_2$, and its truth value could change (and similarly for existential quantifiers).

Fix an input structure $\mathfrak{A}$ and a split $D_A$, and let $\mathfrak{M}$ be the middle structure of the run of the combined protocols on $\mathfrak{A}$ split along $D_A$ (the two protocols have the same runs).
Let $\mathfrak{A}^{\circ}$, $D^{\circ}_A$, $t_A$ and $t_B$ be as in Lemma~\ref{lem:combined-runs}, and let
\[
  \mathfrak{M}^{\circ} \;\coloneqq\; \bigsqcup\bigl( \mathfrak{A}^{\circ}, \; \mathfrak{T}_A(t_A),\; \mathfrak{T}_B(t_B) \bigr) .
\]
We first observe that $\mathfrak{M}^{\circ}$ is a superposed middle structure of $\mathfrak{A}^{\circ}$ split along $D^{\circ}_A$, in the sense of Lemma~\ref{lem:superposed-runs}.
Indeed, by item~2 of Lemma~\ref{lem:combined-runs}, the local inputs of this split are $\mathfrak{S}_A(t_A)$ and $\mathfrak{S}_B(t_B)$.
By Definition~\ref{def:templates}, $\mathfrak{T}_A(t_A) = \mathfrak{O}^1_A(t_A) \boxplus \mathfrak{O}^2_A(t_A)$, where $\mathfrak{O}^i_A(t_A)$ is a flat copy of $f^i_A(\mathfrak{S}_A(t_A)) = f^i_A(\mathfrak{A}^{\circ}[D^{\circ}_A])$, and $\mathfrak{T}_B(t_B) = \mathfrak{O}^1_B(t_B) \boxplus \mathfrak{O}^2_B(t_B)$, where $\mathfrak{O}^i_B(t_B)$ is a flat copy of $f^i_B(\mathfrak{A}^{\circ}[D^{\circ}_B])$.
The sets of fresh elements of these four flat copies are pairwise disjoint and disjoint from $D^{\circ}$: those of Alice's two copies are distinct names in $\mathcal{N}_A$ outside $\mathfrak{S}_A(t_A)$, those of Bob's two copies are distinct names in $\mathcal{N}_B$ outside $\mathfrak{S}_B(t_B)$, and $\mathcal{N}_A \cap \mathcal{N}_B = \emptyset$.

Now, for $i \in \{1,2\}$,
\[
  \mathfrak{M} \models \varphi_i^{\delta_i}
  \;\iff\;
  \mathfrak{M}^{\circ} \models \varphi_i^{\delta_i}
  \;\iff\;
  \mathfrak{A}^{\circ} \in \mathcal{P}_i
  \;\iff\;
  \mathfrak{A} \in \mathcal{P}_i .
\]
The first equivalence holds because $\mathfrak{M} \cong \mathfrak{M}^{\circ}$ (item~3 of Lemma~\ref{lem:combined-runs}) and isomorphic structures satisfy the same sentences.
The second is Lemma~\ref{lem:superposed-runs}, applied to the input structure $\mathfrak{A}^{\circ}$ and the split $D^{\circ}_A$. This is where cut-invariance of $\Pi_i$ is used.
The third holds because $\mathfrak{A}^{\circ} \cong \mathfrak{A}$ (item~1 of Lemma~\ref{lem:combined-runs}) and $\mathcal{P}_i$ is closed under isomorphism (Lemma~\ref{lem:iso-closed}). This is where isomorphism-invariance of the local transformations of $\Pi_i$ is used.

Consequently, the verdict of $\Pi_{\cup}$ on $\mathfrak{A}$ split along $D_A$ is $\top$ if and only if $\mathfrak{A} \in \mathcal{P}_1 \cup \mathcal{P}_2$, and the verdict of $\Pi_{\cap}$ is $\top$ if and only if $\mathfrak{A} \in \mathcal{P}_1 \cap \mathcal{P}_2$.
Neither condition depends on the split.
Hence both protocols are cut-invariant. The first recognizes $\mathcal{P}_1 \cup \mathcal{P}_2$ and the second recognizes $\mathcal{P}_1 \cap \mathcal{P}_2$.

\emph{The restricted variant.}
Suppose that in $\Pi_i$ each party creates at most $c_i$ fresh elements, for $i \in \{1,2\}$.
The protocol for the complement creates the same fresh elements as $\Pi_1$.
By Lemma~\ref{lem:combined-local}, the transformations $g_A$ and $g_B$ create at most $c_1 + c_2$ fresh elements on every local input.
Hence $\RABzero$ is closed under complement, union and intersection as well.

\end{proof}

\begin{proposition}\label{prop:fo-in-constant}
The class $\RABzero$ contains every structural property defined by an order-invariant first-order sentence over $\vocin$, and the inclusion is strict.
\end{proposition}

\begin{proof}
We first recall order-invariance. See~\cite[Section~3]{schweikardt2013}.
Let $<$ be a binary symbol that is not in $\vocin$.
A first-order sentence $\psi$ over $\vocin \cup \{<\}$ is \emph{order-invariant} if, for every finite $\vocin$-structure $\mathfrak{A}$ and all linear orders $<_1$ and $<_2$ of $\dom(\mathfrak{A})$,
\[
  (\mathfrak{A}, <_1) \models \psi
  \quad \Longleftrightarrow \quad
  (\mathfrak{A}, <_2) \models \psi .
\]
Such a sentence \emph{defines} the structural property of all finite $\vocin$-structures $\mathfrak{A}$ with $(\mathfrak{A}, <) \models \psi$ for some, equivalently every, linear order $<$ of $\dom(\mathfrak{A})$.
A first-order sentence over $\vocin$ does not mention $<$, so it is order-invariant.

Fix an order-invariant sentence $\psi$, and let $\mathcal{P}$ be the structural property that it defines. For every finite $\vocin$-structure $\mathfrak{B}$ we fix a linear order $<_{\mathfrak{B}}$ of $\dom(\mathfrak{B})$, in such a way that
\begin{equation}\label{eq:order-choice}
  (\mathfrak{B}, <_{\mathfrak{B}}) \cong (\mathfrak{B}', <_{\mathfrak{B}'})
  \qquad \text{whenever } \mathfrak{B} \cong \mathfrak{B}' .
\end{equation}
This is possible.
As in Definition~\ref{def:templates}, in every isomorphism type of finite $\vocin$-structures we fix one structure $\mathfrak{B}_0$ and an arbitrary linear order $<_{\mathfrak{B}_0}$ of its universe.
For every other structure $\mathfrak{B}$ of this type we fix an isomorphism $\iota \colon \mathfrak{B}_0 \to \mathfrak{B}$, and we let $<_{\mathfrak{B}}$ be the image of $<_{\mathfrak{B}_0}$ under $\iota$.
Then $\iota$ is an isomorphism from $(\mathfrak{B}_0, <_{\mathfrak{B}_0})$ onto $(\mathfrak{B}, <_{\mathfrak{B}})$, which gives~\eqref{eq:order-choice}.

\emph{The protocol.}
The working vocabulary is $\vocwk \coloneqq \vocin \cup \{W_A, W_B, <_A, <_B\}$, where $W_A, W_B$ are new unary symbols and $<_A, <_B$ are new binary symbols.
On a local input $\mathfrak{B}$, Alice outputs $\mathfrak{B}$ extended by one fresh element, which keeps the output nonempty, with
\[
  W_A \coloneqq \dom(\mathfrak{B}), \qquad {<_A} \coloneqq {<_{\mathfrak{B}}},
\]
and with $W_B$ and $<_B$ empty.
Bob acts symmetrically with $W_B$ and $<_B$.
By~\eqref{eq:order-choice}, both maps are isomorphism-invariant.
Hence both maps are local transformations, and each party creates one fresh element. Let
\[
  \delta(x) \coloneqq W_A(x) \vee W_B(x)
\]
and
\[
  \lambda(x,y) \coloneqq
  \bigl( W_A(x) \wedge W_A(y) \wedge x <_A y \bigr)
  \vee \bigl( W_B(x) \wedge W_B(y) \wedge x <_B y \bigr)
  \vee \bigl( W_A(x) \wedge W_B(y) \bigr) .
\]
Let $\psi_\lambda$ be the sentence obtained from $\psi$ by replacing every atomic subformula $x < y$ by $\lambda(x,y)$.
The sentence of the protocol is the relativization $\varphi \coloneqq (\psi_\lambda)^{\delta}$, as in the proof of Proposition~\ref{prop:boolean}.

\emph{Correctness.}
Consider an input structure $\mathfrak{A}$ with universe $D$, a split along $D_A$ with $D_B = D \setminus D_A$, and the middle structure $\mathfrak{M}$ of the run.
In $\mathfrak{M}$, the symbol $W_A$ is interpreted by $D_A$ and $W_B$ by $D_B$, so $\delta$ defines $D$. And $R^{\mathfrak{M}} = R^{\mathfrak{A}}$ for every $R \in \vocin$, by the read-only condition.
The formula $\lambda$ defines on $D$ the following relation $\prec$: on $D_A$ it is the order $<_{\mathfrak{A}[D_A]}$, on $D_B$ it is the order $<_{\mathfrak{A}[D_B]}$, and every element of $D_A$ is below every element of $D_B$.
This is a linear order of $D$.
Therefore $\mathfrak{M} \models \varphi$ if and only if $(\mathfrak{A}, \prec) \models \psi$.
Since $\psi$ is order-invariant, $(\mathfrak{A}, \prec) \models \psi$ if and only if $\mathfrak{A} \in \mathcal{P}$.
Hence the verdict does not depend on the split.

\emph{Strictness.}
Let $\vocin = \emptyset$.
The protocol of Proposition~\ref{prop:even} creates one fresh element for each party, so $\mathcal{P}_{\mathrm{EVEN}} \in \RABzero$.
Suppose that $\mathcal{P}_{\mathrm{EVEN}}$ is defined by an order-invariant sentence $\psi$ over $\{<\}$.
Then a finite linear order satisfies $\psi$ if and only if it has an even number of elements.
This contradicts the fact that the finite linear orders with an even number of elements are not first-order definable~\cite[Corollary~3.12]{libkin2004elements}.
\end{proof}

\begin{proposition}\label{prop:oimso}
The class $\RABFO$ contains every structural property defined by an order-invariant $\mathrm{MSO}$ sentence over $\vocin$, and the inclusion is strict.
\end{proposition}

\begin{proof}
Order-invariant $\mathrm{MSO}$ sentences over $\vocin \cup \{<\}$, and the structural properties that they define, are defined as in the proof of Proposition~\ref{prop:fo-in-constant}, with $\mathrm{MSO}$ sentences in place of first-order sentences.
Fix such a sentence $\psi$, and let $\mathcal{P}$ be the structural property that it defines.

The proof is similar to that of Proposition~\ref{prop:fo-in-constant}.
The parties act as in that proof, and $\delta$, $\lambda$ and $\psi_\lambda$ are defined as there.
Let $\varphi \coloneqq (\psi_\lambda)^{\delta}$, where the relativization changes only the quantifiers over elements and leaves the set quantifiers as they are.
This is now an $\mathrm{MSO}$ sentence over $\vocwk$.
% A set variable of $\varphi$ ranges over all subsets of the middle structure.
% But only the elements of such a set that lie in $D$ matter, because the individual variables range over $D$.
% So the correctness argument of that proof still shows that, for every input structure $\mathfrak{A}$ and every split, the middle structure satisfies $\varphi$ if and only if $\mathfrak{A} \in \mathcal{P}$.
By Corollary~\ref{cor:mso-aggregator}, there is a protocol with the same verdicts.
It is cut-invariant and recognizes $\mathcal{P}$.

\emph{Strictness.}
The structural property $\mathcal{P}_{\mathrm{EVEN}}$ does not help here: with a linear order, an $\mathrm{MSO}$ sentence can say that the number of elements is even.
Instead, we use that every structural property defined by an order-invariant $\mathrm{MSO}$ sentence is decidable.
By Corollary~\ref{cor:undecidable}, the class $\RABFO$ contains an undecidable structural property.
\end{proof}
\section{Strings}\label{sec:strings}

In this section we prove the claim from the introduction: on structures
encoding strings, protocols recognize exactly the regular languages.
Throughout this section, fix a finite alphabet $\Sigma$,
let $\vocin$ be the vocabulary of coloured
successor chains from Section~\ref{sec:model}, and for a string
$u \in \Sigma^*$ write $\langle u \rangle_{s}$ for the structure encoding $u$.

For a protocol $\Pi$ whose verdict on $\langle w \rangle_{s}$ does not depend on
the cut, for every $w \in \Sigma^*$, we define its \emph{string language}
\begin{align*}
L_\Sigma(\Pi) \coloneqq \{\, w \in \Sigma^* : \text{the verdict of } \Pi
\text{ on } \langle w \rangle_{s} \text{ is } \top \,\}.
\end{align*}

\paragraph*{Background from model theory.}
We use the algebraic characterization of elementary equivalence, in the
notation of~\cite[Chapter XII]{ebbinghausFlumThomas}. The
\emph{quantifier rank} $\mathrm{qr}(\varphi)$ of a formula is the maximum
number of nested quantifiers in it. A \emph{partial isomorphism} from
$\mathfrak{A}$ to $\mathfrak{B}$~\cite[Definition
XII.1.1]{ebbinghausFlumThomas} is an injective map $p$ with
$\mathrm{dom}(p) \subseteq \dom(\mathfrak{A})$ and
$\mathrm{rg}(p) \subseteq \dom(\mathfrak{B})$ that preserves all relations
in both directions. For $k \geq 0$, the structures $\mathfrak{A}$ and
$\mathfrak{B}$ are \emph{$k$-isomorphic}, written
$\mathfrak{A} \cong_k \mathfrak{B}$, if there is a sequence
$(I_j)_{j \leq k}$ of nonempty sets of partial isomorphisms from
$\mathfrak{A}$ to $\mathfrak{B}$ with the following two properties for
every $j + 1 \leq k$ and $p \in I_{j+1}$:
\begin{itemize}
    \item (forth) for every $a \in \dom(\mathfrak{A})$ there is
    $q \in I_j$ with $q \supseteq p$ and $a \in \mathrm{dom}(q)$.
    \item (back) for every $b \in \dom(\mathfrak{B})$ there is
    $q \in I_j$ with $q \supseteq p$ and $b \in \mathrm{rg}(q)$.
\end{itemize}
We write $(I_j)_{j \leq k} : \mathfrak{A} \cong_k \mathfrak{B}$. Finally,
$\mathfrak{A} \equiv_k \mathfrak{B}$ means that $\mathfrak{A}$ and
$\mathfrak{B}$ satisfy the same sentences of quantifier rank at most $k$.
By a theorem of Fra\"{i}ss\'{e}~\cite{fraisse1955quelques}\footnote{Researchers are often more
familiar with the game-theoretic version of this theorem, due to
Ehrenfeucht~\cite{ehrenfeucht1967application}. We use the
classical notation of Fra\"{i}ss\'{e}'s original work~\cite{fraisse1955quelques}, which is algebraic
rather than game-theoretic.}, for a finite relational vocabulary and
$k \geq 1$,
\begin{equation}\label{eq:ef-iso}
\mathfrak{A} \equiv_k \mathfrak{B}
\quad \text{if and only if} \quad
\mathfrak{A} \cong_k \mathfrak{B},
\end{equation}
see~\cite[Theorem XII.3.10]{ebbinghausFlumThomas}. Moreover, over a finite
relational vocabulary, $\equiv_k$ has finitely many equivalence
classes~\cite[XII.3.4--3.5]{ebbinghausFlumThomas}.

\paragraph*{Composing local outputs.}
The direction from protocols to regular languages rests on the following
lemma. Consider a string $w \in \Sigma^*$ and a prefix--suffix cut $w = uv$, in
which Alice receives the positions of $u$ and Bob receives the positions of $v$.
The two local inputs are the induced substructures of $\langle w \rangle_{s}$ on
these positions. They are isomorphic to $\langle u \rangle_{s}$ and to
$\langle v \rangle_{s}$, respectively.
The only tuple of $\langle w \rangle_{s}$ with elements in both parts is the
successor edge from the last position of $u$ to the first position of
$v$, when both are nonempty. We call it the \emph{crossing edge}. For
local transformations $f_A, f_B$, we write $\mathfrak{M}(u,v)$ for the
middle structure of this run. By isomorphism-invariance, its two local
outputs are isomorphic to $f_A(\langle u \rangle_{s})$ and to
$f_B(\langle v \rangle_{s})$, respectively.
\begin{lemma}\label{lem:string-composition}
Let $f_A, f_B$ be local transformations over $\vocwk$, let $k \geq 1$, and
let $u, u', v, v' \in \Sigma^*$. If
\begin{align*}
f_A(\langle u \rangle_{s}) \cong_{k+1} f_A(\langle u' \rangle_{s})
\qquad \text{and} \qquad
f_B(\langle v \rangle_{s}) \cong_{k+1} f_B(\langle v' \rangle_{s}),
\end{align*}
then $\mathfrak{M}(u,v) \cong_k \mathfrak{M}(u',v')$. In particular, the
two middle structures satisfy the same sentences of quantifier rank at
most $k$.
\end{lemma}

\begin{proof}
Write $\mathfrak{O}_A, \mathfrak{O}_B$ for the two local outputs in
$\mathfrak{M}(u,v)$, and $\mathfrak{O}'_A, \mathfrak{O}'_B$ for the two local outputs in $\mathfrak{M}(u',v')$. They are isomorphic to $f_A(\langle u \rangle_{s})$, $f_B(\langle v \rangle_{s})$, $f_A(\langle u' \rangle_{s})$ and $f_B(\langle v' \rangle_{s})$, respectively, and the relation $\cong_{k+1}$ is preserved under isomorphism. Hence, by the assumption, there are
\begin{align*}
(I_j)_{j \leq k+1} : \mathfrak{O}_A \cong_{k+1} \mathfrak{O}'_A
\qquad \text{and} \qquad
(I'_j)_{j \leq k+1} : \mathfrak{O}_B \cong_{k+1} \mathfrak{O}'_B .
\end{align*}
For $j \leq k$, define
\begin{align*}
I''_j \coloneqq \{\, p \cup q \;:\; p \in I_{j+1},\ q \in I'_{j+1} \,\}.
\end{align*}
We show $(I''_j)_{j \leq k} : \mathfrak{M}(u,v) \cong_k
\mathfrak{M}(u',v')$. The last claim of the lemma then follows from Fra\"{\i}ss\'{e}'s correspondence, stated in~\eqref{eq:ef-iso}. Each $I''_j$ is nonempty.
Note that each $p \cup q$ is a well-defined injective map, because the two
local outputs of a middle structure have disjoint universes.

We first record a \emph{boundary fact}: every $p \in I_j$ with $j \geq 1$
maps the last position of $u$, if it is in $\mathrm{dom}(p)$, to the last
position of $u'$. Towards a contradiction, suppose that $p$ maps the last
position of $u$ to an element $a_1$ that is not the last position of $u'$.
Because $p$ is a partial isomorphism and the last position of $u$ is a letter inside the input structure, $a_1$ is also a letter inside the input structure embedded in the local output: a position of $u'$. Since $a_1$ is not the last position, it has a successor $a_2$ in $\mathfrak{O}'_A$. By the back property, there is an extension
$q \in I_{j-1}$ of $p$ with $a_2$ in its range. Since $q$ is a partial
isomorphism, the preimage of $a_2$ is a successor of the last position of
$u$ in $\mathfrak{O}_A$, which is a contradiction.
The symmetric statements hold for the inverse maps $p^{-1}$, using the
forth property, and on Bob's side. Moreover,
with a similar argument, emptiness of the input part is reflected, so $u$ is empty if
and only if $u'$ is.

\emph{Partial isomorphism.} Let $p \cup q \in I''_j$. Every tuple of
$\mathfrak{M}(u,v)$ lies in $\mathfrak{O}_A$, in $\mathfrak{O}_B$, or is
the crossing successor edge: the relations of $\vocwk \setminus \vocin$
are created by one party inside its own output, and the internal input
tuples already belong to the local outputs by the read-only condition.
Tuples inside one side are preserved and reflected by $p$ (or $q$) alone. 
For the crossing edge, suppose the last position of $u$ is in
$\mathrm{dom}(p)$ and the first position of $v$ is in $\mathrm{dom}(q)$.
Since $p \in I_{j+1}$ and $q \in I'_{j+1}$ with $j + 1 \geq 1$, the
boundary fact applies: the pair is mapped to the last position of $u'$ and
the first position of $v'$, which are joined by the crossing edge of
$\mathfrak{M}(u',v')$. Conversely, if a crossing edge of
$\mathfrak{M}(u',v')$ lies in the range of $p \cup q$, the boundary fact
for $p^{-1}$ and $q^{-1}$ shows that its preimage is the crossing edge of
$\mathfrak{M}(u,v)$. No other mixed tuples exist, so $p \cup q$ is a
partial isomorphism.

\emph{Forth and back.} Let $p \cup q \in I''_{j+1}$ with $j + 1 \leq k$,
so $p \in I_{j+2}$ and $q \in I'_{j+2}$, and let $e$ be an element of
$\mathfrak{M}(u,v)$, say on Alice's side. By the forth property, there is
$p^+ \in I_{j+1}$ with $p^+ \supseteq p$ and $e \in \mathrm{dom}(p^+)$. To
place the pair in $I''_j$, we also lower $q$ by one level: local outputs
are nonempty, so the forth property applied to $q$ and any element of
$\mathfrak{O}_B$ gives $q^+ \in I'_{j+1}$ with $q^+ \supseteq q$. Then
$p^+ \cup q^+ \in I''_j$ extends $p \cup q$ and has $e$ in its domain. The
remaining cases are symmetric.
\end{proof}

In this setting, the adversary promises that the input is $\langle w \rangle_{s}$
for some $w \in \Sigma^*$, but may still cut it arbitrarily. Accordingly, we
say that a protocol $\Pi$ is \emph{cut-invariant over strings} if, for every
$w \in \Sigma^*$, its verdict on $\langle w \rangle_{s}$ is the same for all cuts.
Such a protocol \emph{recognizes} the language
$\{\, w \in \Sigma^* : \text{the verdict of } \Pi \text{ on } \langle w \rangle_{s} \text{ is } \top \,\}$.

\begin{theorem}\label{thm:strings-regular}
A language $L \subseteq \Sigma^*$ is regular if and only if
$L = L_\Sigma(\Pi)$ for some protocol $\Pi$ that is cut-invariant over
strings.
\end{theorem}

\begin{proof}
We first show that every regular language is recognized, and then that every recognized language is regular.

Suppose that $L$ is regular. By the theorem of
B\"uchi, Elgot, and
Trakhtenbrot~\cite{buchi1960weak,elgot1961decision,trakhtenbrot1962finite},
there is an $\mathrm{MSO}$ sentence $\psi$ over the vocabulary of coloured
successor chains such that, for every $w \in \Sigma^*$,
$\langle w \rangle_{s} \models \psi$ if and only if $w \in L$. Let us remark
that the successor encoding is the original setting of the theorem:
B\"uchi's interpretation is built on the natural numbers with zero and the
successor function~\cite[\S 2 and Theorem 8]{buchi1960weak}. In any case,
the order of the positions is definable from the successor relation in
$\mathrm{MSO}$: $x < y$ holds if and only if every set that contains the
successor of $x$ and is closed under successors contains $y$. Therefore an
$\mathrm{MSO}$ sentence written with the order can be translated into one
over our vocabulary.
By Theorem~\ref{thm:msoinclusion}, the structural property defined by $\psi$ is recognized by a cut-invariant protocol $\Pi$, which in particular is cut-invariant over strings, and by the choice of $\psi$ we have $L_\Sigma(\Pi) = L$.

For the other direction, let $(\vocwk, f_A, f_B, \varphi)$ be the ingredients of a protocol $\Pi$ that is cut-invariant over strings, let $L = L_\Sigma(\Pi)$, and let
$r \coloneqq \max(\mathrm{qr}(\varphi), 1)$. Define an equivalence
relation on $\Sigma^*$ by
\begin{align*}
u \sim u'
\quad \text{if and only if} \quad
f_A(\langle u \rangle_{s}) \equiv_{r+1} f_A(\langle u' \rangle_{s}).
\end{align*}
The relation $\sim$ has finitely many classes, since $\equiv_{r+1}$
does~\cite[XII.3.4--3.5]{ebbinghausFlumThomas}. We claim that $\sim$
refines the syntactic right congruence of $L$: if $u \sim u'$, then for
every $z \in \Sigma^*$ we have $uz \in L$ iff $u'z \in L$. Indeed, by
Fra\"{i}ss\'{e}'s theorem, stated in~\eqref{eq:ef-iso},
$f_A(\langle u \rangle_{s}) \cong_{r+1} f_A(\langle u' \rangle_{s})$. Also
$f_B(\langle z \rangle_{s}) \cong_{r+1} f_B(\langle z \rangle_{s})$, witnessed by the
identity. By Lemma~\ref{lem:string-composition}, the middle structures
$\mathfrak{M}(u,z)$ and $\mathfrak{M}(u',z)$ satisfy the same sentences of
quantifier rank at most $r$, and in particular agree on $\varphi$. By
cut-invariance, $uz \in L$ iff $\mathfrak{M}(u,z) \models \varphi$, and
likewise for $u'z$, which proves the claim. Hence $L$ is regular by the Myhill--Nerode theorem.
\end{proof}

\paragraph*{Dropping the promise.}
For a language $L \subseteq \Sigma^*$, its \emph{associated structural property} $\mathcal{P}_L$ is the class of all finite $\vocin$-structures that are isomorphic to $\langle w \rangle_{s}$ for some $w \in L$. Conversely, $L$ is the \emph{associated language} of $\mathcal{P}_L$.
In Theorem~\ref{thm:strings-regular} the adversary promises that the input encodes a string.
For $\RABFO$ this promise is not needed, because the syntax of the input can be checked as well.

\begin{corollary}\label{cor:strings-no-promise}
A language $L \subseteq \Sigma^*$ is regular if and only if $\mathcal{P}_L \in \RABFO$.
\end{corollary}

\begin{proof}
Suppose that $\mathcal{P}_L = \mathcal{P}(\Pi)$ for a cut-invariant protocol $\Pi$.
Then $\Pi$ is in particular cut-invariant over strings.
Two strings with isomorphic encodings are equal, so $\langle w \rangle_{s} \in \mathcal{P}_L$ if and only if $w \in L$. Hence $L_\Sigma(\Pi) = L$, and $L$ is regular by Theorem~\ref{thm:strings-regular}.

Conversely, suppose that $L$ is regular, and let $\psi$ be the $\mathrm{MSO}$ sentence from the proof of Theorem~\ref{thm:strings-regular}, so that $\langle w \rangle_{s} \models \psi$ if and only if $w \in L$.
The finite structures that are isomorphic to $\langle w \rangle_{s}$ for some $w \in \Sigma^*$ are exactly the finite models of an $\mathrm{MSO}$ sentence $\chi$, which states the following four conditions:
\begin{enumerate}
    \item The relation $\mathrm{Succ}$ forms the graph of an injective partial function.
    \item At most one element has no predecessor.
    \item Every set that contains all elements without a predecessor and is closed under successors contains all elements.
    \item Every element carries exactly one letter.
\end{enumerate}
Hence $\mathcal{P}_L$ is defined by $\chi \wedge \psi$, and $\mathcal{P}_L \in \RABFO$ by Theorem~\ref{thm:msoinclusion}.
\end{proof}

\paragraph*{The restricted variant.}
For the variant $\RABzero$, the same characterization holds, but we need a stronger promise: the adversary cuts $\langle w \rangle_{s}$ only into a prefix and a suffix. We say that a protocol is \emph{cut-invariant under the prefix--suffix promise} if, for every $w \in \Sigma^*$, its verdict on $\langle w \rangle_{s}$ is the same for all prefix--suffix cuts $w = uv$.

\begin{theorem}\label{thm:strings-regular-constant}
A language $L \subseteq \Sigma^*$ is regular if and only if
$L = L_\Sigma(\Pi)$ for some $\RABzero$ protocol $\Pi$ that is
cut-invariant under the prefix--suffix promise.
\end{theorem}

\begin{proof}
For the right-to-left implication, the corresponding direction of
Theorem~\ref{thm:strings-regular} applies as it is: its proof uses only
prefix--suffix cuts, and it does not use the number of fresh elements.

For the left-to-right implication, fix a deterministic finite automaton
with states $Q$, initial state $q_0$, accepting states $F$, and transition
function $\delta$, recognizing $L$. The working vocabulary extends
$\vocin$ by the unary symbols $\mathrm{Last}_q$ and
$\mathrm{Pair}_{q,p}$, for $q, p \in Q$. On a local input isomorphic to
$\langle u \rangle_{s}$, Alice creates one fresh element, marked
$\mathrm{Last}_z$ for the state $z = \delta^*(q_0, u)$ reached by the
automaton on $u$. On a local input isomorphic to $\langle v \rangle_{s}$, Bob creates one
fresh element for each state $q \in Q$, marked
$\mathrm{Pair}_{q,\, \delta^*(q, v)}$. These elements describe the
function of type $Q \to Q$ associated to his suffix, which tells to which
state the automaton travels from each state when reading $v$. On every
other local input, each party creates one fresh element without a mark.
Both maps are isomorphism-invariant local transformations, because
isomorphic string structures encode the same string, and they create at most
$\max(1, |Q|)$ fresh elements. The sentence of the protocol is
\begin{align*}
\varphi \;\coloneqq\; \bigvee_{q \in Q} \, \bigvee_{p \in F}\,
\exists x\, \exists y\, \bigl( \mathrm{Last}_q(x) \wedge
\mathrm{Pair}_{q,p}(y) \bigr).
\end{align*}
On the prefix--suffix cut of $\langle uv \rangle_{s}$, the middle structure
satisfies $\varphi$ if and only if
$\delta^*(\delta^*(q_0, u), v) \in F$, that is, if and only if
$uv \in L$. The verdict therefore depends only on the string, and not on
the position of the cut, so the protocol is cut-invariant under the
prefix--suffix promise and recognizes $L$.
\end{proof}
% ---------------------------------------------------------------------------
% unrecognizable.tex 
% ---------------------------------------------------------------------------

\section{Unrecognizable Structural Properties}\label{sec:unrecognizable}

In this section we give two simple structural properties that are not recognized by any $\RABFO$ protocol. Both say that there are as many black elements as white elements.

\paragraph*{Coloured sets.}
The \emph{disjoint union} $\mathfrak{O} \sqcup \mathfrak{O}'$ of two structures over the same vocabulary, with disjoint universes, has the universe $\dom(\mathfrak{O}) \cup \dom(\mathfrak{O}')$ and the relations $R^{\mathfrak{O}} \cup R^{\mathfrak{O}'}$.
The next lemma is the analogue of Lemma~\ref{lem:string-composition} for middle structures without crossing tuples.

\begin{lemma}\label{lem:disjoint-composition}
Let $k \geq 1$, and let $\mathfrak{O}_A, \mathfrak{O}'_A, \mathfrak{O}_B, \mathfrak{O}'_B$ be nonempty finite structures over the same vocabulary, such that $\dom(\mathfrak{O}_A) \cap \dom(\mathfrak{O}_B) = \emptyset$ and $\dom(\mathfrak{O}'_A) \cap \dom(\mathfrak{O}'_B) = \emptyset$.
If
\[
  \mathfrak{O}_A \cong_k \mathfrak{O}'_A
  \qquad \text{and} \qquad
  \mathfrak{O}_B \cong_k \mathfrak{O}'_B ,
\]
then $\mathfrak{O}_A \sqcup \mathfrak{O}_B \cong_k \mathfrak{O}'_A \sqcup \mathfrak{O}'_B$.
\end{lemma}

\begin{proof}
The proof is similar to that of Lemma~\ref{lem:string-composition}, and simpler.
There is no crossing edge, so no level is lost: we take $I''_j \coloneqq \{\, p \cup q : p \in I_j,\ q \in I'_j \,\}$.
\end{proof}

Let $\vocin \coloneqq \{B\}$ with $B$ unary.
In a $\vocin$-structure $\mathfrak{A}$, we call the elements of $B^{\mathfrak{A}}$ \emph{black} and the other elements \emph{white}, and we let
\[
  \mathcal{P}_{\mathrm{EQ}} \coloneqq \{ \mathfrak{A} : \mathfrak{A} \text{ has as many black elements as white elements} \} .
\]

\begin{theorem}\label{thm:equal-cardinality}
$\mathcal{P}_{\mathrm{EQ}} \notin \RABFO$.
\end{theorem}

\begin{proof}
Suppose, towards a contradiction, that $\mathcal{P}_{\mathrm{EQ}} = \mathcal{P}(\Pi)$ for a cut-invariant protocol $\Pi$ with the ingredients $(\vocwk, f_A, f_B, \varphi)$, and let $k \coloneqq \max(\mathrm{qr}(\varphi), 1)$.

\emph{The inputs.}
Fix pairwise distinct elements $b_1, b_2, \dots$ and $w_1, w_2, \dots$.
For $m, n \geq 1$, let $\mathfrak{A}_{m,n}$ be the $\vocin$-structure with the universe $\{b_1, \dots, b_m\} \cup \{w_1, \dots, w_n\}$ in which the black elements are $b_1, \dots, b_m$.
Thus
\begin{equation}\label{eq:eq-membership}
  \mathfrak{A}_{m,n} \in \mathcal{P}_{\mathrm{EQ}}
  \quad \Longleftrightarrow \quad
  m = n .
\end{equation}
We split $\mathfrak{A}_{m,n}$ along $D_A \coloneqq \{b_1, \dots, b_m\}$, so that Alice receives the black elements and Bob the white elements.
The local input of Alice is the structure $\mathfrak{B}_m$ with the universe $\{b_1, \dots, b_m\}$, in which all elements are black. The local input of Bob is the structure $\mathfrak{W}_n$ with the universe $\{w_1, \dots, w_n\}$, in which all elements are white.
Note that $\mathfrak{B}_m$ does not depend on $n$, and $\mathfrak{W}_n$ does not depend on $m$.

\emph{The middle structures.}
Let $\mathfrak{O}^m_A \coloneqq f_A(\mathfrak{B}_m)$ and $\mathfrak{O}^n_B \coloneqq f_B(\mathfrak{W}_n)$, where, as in Definition~\ref{def:gluing}, the elements created by the parties are renamed so that the universe of every $\mathfrak{O}^m_A$ is disjoint from the universe of every $\mathfrak{O}^n_B$.
Let $\mathfrak{M}_{m,n}$ be the middle structure of the run of $\Pi$ on $\mathfrak{A}_{m,n}$ split along $D_A$.
The only relation of the input is the unary relation $B$, so there are no crossing tuples, and by the read-only condition $B^{\mathfrak{A}_{m,n}} = B^{\mathfrak{B}_m} = B^{\mathfrak{O}^m_A}$.
Hence, by Definition~\ref{def:gluing},
\begin{equation}\label{eq:eq-middle}
  \mathfrak{M}_{m,n} = \mathfrak{O}^m_A \sqcup \mathfrak{O}^n_B .
\end{equation}

\emph{Pigeonhole.}
Over the finite vocabulary $\vocwk$, the relation $\equiv_k$ has finitely many equivalence classes~\cite[XII.3.4--3.5]{ebbinghausFlumThomas}.
Hence there are numbers $i < j$ with $\mathfrak{O}^i_A \equiv_k \mathfrak{O}^j_A$, and therefore $\mathfrak{O}^i_A \cong_k \mathfrak{O}^j_A$ by~\eqref{eq:ef-iso}.
Trivially, also $\mathfrak{O}^i_B \cong_k \mathfrak{O}^i_B$.
By Lemma~\ref{lem:disjoint-composition} and~\eqref{eq:eq-middle},
\[
  \mathfrak{M}_{i,i} \cong_k \mathfrak{M}_{j,i} ,
\]
so by~\eqref{eq:ef-iso} the two middle structures satisfy the same sentences of quantifier rank at most $k$. In particular they agree on $\varphi$.
On the other hand, $\Pi$ recognizes $\mathcal{P}_{\mathrm{EQ}}$, so by~\eqref{eq:eq-membership} we have $\mathfrak{M}_{i,i} \models \varphi$ and $\mathfrak{M}_{j,i} \not\models \varphi$, which is a contradiction.
\end{proof}

\paragraph*{Strings.}
The same property is not recognizable when the coloured elements are arranged in a string.
Let $\Sigma \coloneqq \{\mathsf{b}, \mathsf{w}\}$, and let
\[
  L_{\mathrm{EQ}} \coloneqq \{ u \in \Sigma^* : u \text{ has as many occurrences of } \mathsf{b} \text{ as of } \mathsf{w} \} .
\]
Recall from Section~\ref{sec:strings} that $\mathcal{P}_{L_{\mathrm{EQ}}}$ is the structural property associated with $L_{\mathrm{EQ}}$.
\begin{theorem}\label{thm:equal-letters}
$\mathcal{P}_{L_{\mathrm{EQ}}} \notin \RABFO$.
\end{theorem}

\begin{proof}
The language $L_{\mathrm{EQ}}$ is not regular. Hence $\mathcal{P}_{L_{\mathrm{EQ}}} \notin \RABFO$ by Corollary~\ref{cor:strings-no-promise}.
\end{proof}

\newcommand{\hE}{\mathsf{E}}
\newcommand{\hNE}{\mathsf{NE}}
\newcommand{\hSE}{\mathsf{SE}}
\newcommand{\Hgrid}{\mathfrak{H}}

\section{An Undecidable Structural Property in \texorpdfstring{$\RABFO$}{RAB[FO]}}
\label{sec:undecidable}

We now show that $\RABFO$ contains undecidable structural properties.
Concretely, we define a structural property that is recognized by an $\RABFO$ protocol but is not decidable by any Turing machine.
Its members are grids of hexagonal cells, and the protocol uses the Hex theorem.

The proof has two parts.
The first part is the protocol (Theorem~\ref{thm:undecidable-conditional}).
It works under one assumption: the class of these grids can be defined by a sentence of monadic second-order logic.
The second part proves this assumption (Theorem~\ref{thm:syntax-check}).

\paragraph*{Hexagonal grids.}
In this section the input vocabulary is $\vocin \coloneqq \{\hE, \hNE, \hSE\}$, with three binary symbols.
For an integer $k \geq 0$ we write $[k] \coloneqq \{1, \dots, k\}$, so that $[0]$ is empty.

\begin{definition}[Hexagonal grid]\label{def:hexgrid}
Let $m, n \geq 1$.
The \emph{$m \times n$ hexagonal grid} $\Hgrid_{m,n}$ is the $\vocin$-structure with universe $[m] \times [n]$ and with the relations
\begin{align*}
  \hE  &\coloneqq \bigl\{ \bigl( (i,j),\, (i,j+1) \bigr) : i \in [m],\ j \in [n-1] \bigr\}, \\
  \hSE &\coloneqq \bigl\{ \bigl( (i,j),\, (i+1,j) \bigr) : i \in [m-1],\ j \in [n] \bigr\}, \\
  \hNE &\coloneqq \bigl\{ \bigl( (i,j),\, (i-1,j+1) \bigr) : i \in [m] \setminus \{1\},\ j \in [n-1] \bigr\} .
\end{align*}
The elements of the grid are called \emph{cells}.
The cell $(i,j)$ lies in \emph{row} $i$ and in \emph{column} $j$.
The grid is \emph{square} if $m = n$.
We write $\Hgrid_n \coloneqq \Hgrid_{n,n}$ and call $n$ the \emph{side length} of $\Hgrid_n$.
\end{definition}

\begin{figure}[ht]
    \centering
    \includegraphics[width=0.75\textwidth]{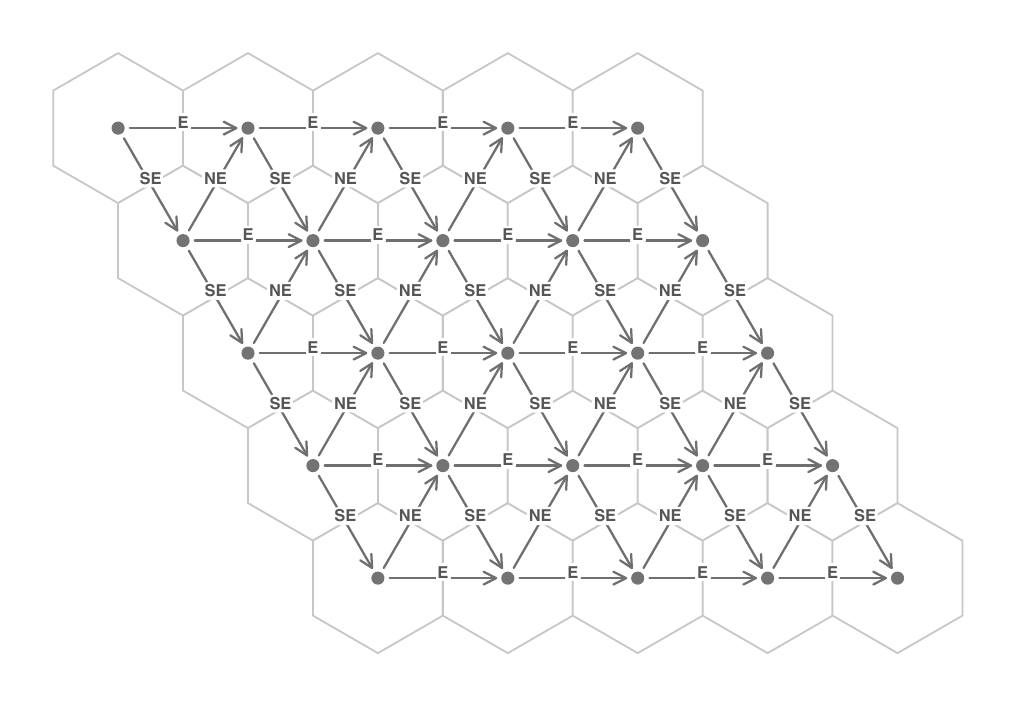}
    \caption{The square hexagonal grid $\Hgrid_5$ with its directed
    $\hE$-, $\hNE$-, and $\hSE$-edges.}
    \label{fig:hex-grid}
\end{figure}

We draw a grid with hexagonal cells, as in Figure~\ref{fig:hex-grid}.
Row $1$ is the top row, and every row is shifted to the right with respect to the row above it.
Such a grid is a directed graph whose vertices are the cells.
Each vertex has up to three outgoing edges, named after the directions east, north-east and south-east:
\begin{enumerate}
    \item an $\hE$-edge, which leads east, to the right neighbour.
    \item an $\hNE$-edge, which leads north-east, to the top-right neighbour.
    \item an $\hSE$-edge, which leads south-east, to the bottom-right neighbour.
\end{enumerate}

In a $\vocin$-structure, two elements are \emph{adjacent} if they are distinct and joined by an edge, in either direction.
So a cell of a hexagonal grid has up to six neighbours.
The neighbours of the cell $(i,j)$ are those of the six cells
\[
  (i,j-1), \qquad (i,j+1), \qquad (i-1,j), \qquad (i-1,j+1), \qquad (i+1,j-1), \qquad (i+1,j)
\]
that belong to the grid.
In Figure~\ref{fig:hex-grid} these are the cells whose hexagons have a common side with the hexagon of $(i,j)$.

\noindent
The four sides of a grid are defined by first-order formulas:
\begin{align*}
  \mathrm{top}(x) &\coloneqq \neg \exists y\, \hSE(y,x), &
  \mathrm{bottom}(x) &\coloneqq \neg \exists y\, \hSE(x,y), \\
  \mathrm{left}(x) &\coloneqq \neg \exists y\, \hE(y,x), &
  \mathrm{right}(x) &\coloneqq \neg \exists y\, \hE(x,y) .
\end{align*}
In $\Hgrid_{m,n}$, the formula $\mathrm{top}(x)$ holds exactly for the cells of row $1$, and $\mathrm{bottom}(x)$ exactly for the cells of row $m$.
The formula $\mathrm{left}(x)$ holds exactly for the cells of column $1$, and $\mathrm{right}(x)$ exactly for the cells of column $n$.
We call these four sets of cells the \emph{top side}, the \emph{bottom side}, the \emph{left side} and the \emph{right side} of the grid.

We write $\mathcal{G}$ for the class of all finite $\vocin$-structures that are isomorphic to $\Hgrid_n$ for some $n \geq 1$.
We call the members of $\mathcal{G}$ square hexagonal grids as well.

\begin{figure}[htbp]
    \centering
    \includegraphics[width=0.67\textwidth]{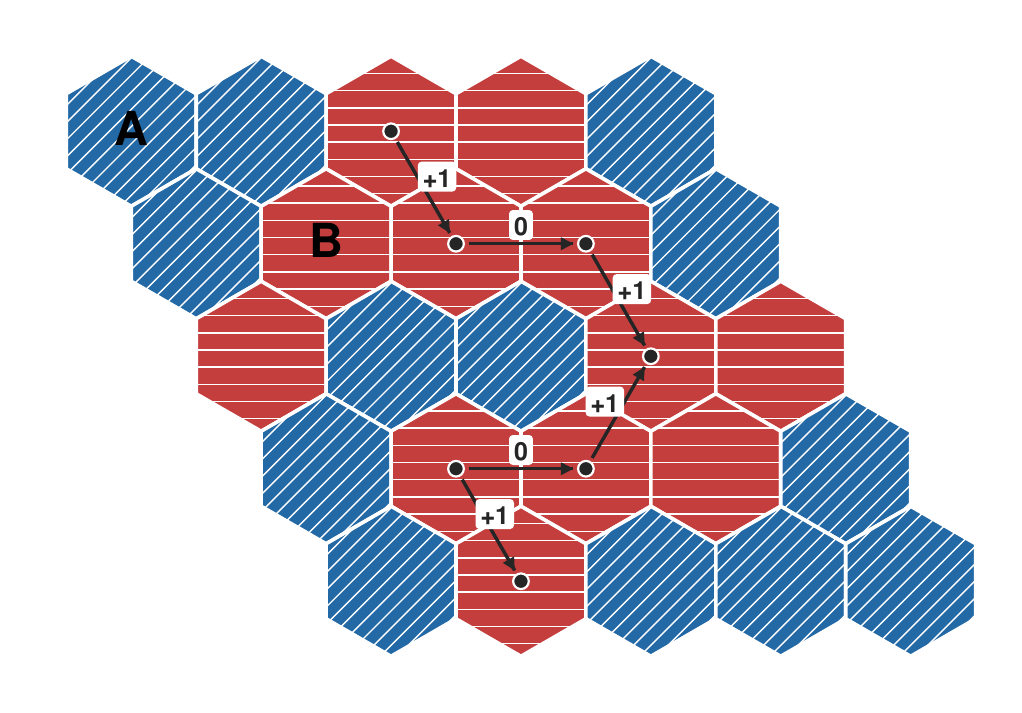}
    \caption{A partition of the grid into regions $A$ and $B$. The displayed
    top-to-bottom path in $B$ has signed contributions that sum to $4$. Adding
    $1$ gives the side length $5$.}
    \label{fig:hex-grid-split}
\end{figure}

\paragraph*{The Hex theorem.}
The key observation is the \emph{Hex theorem}~\cite{gale1979game}.
The grid $\Hgrid_n$, drawn with hexagonal cells, is the board of the game of Hex.
Suppose that every cell of this board belongs to exactly one of two players.
The first player wants to join the left side to the right side by a path of its own cells.
The second player wants to join the top side to the bottom side by a path of its own cells.
The theorem states that at least one of the two players succeeds.
Here a path may traverse the directed edges in either direction
(see Figure~\ref{fig:hex-grid-split} for an example).

More precisely, a \emph{path} in a set $X$ of elements of a $\vocin$-structure is a sequence of elements of $X$ in which every two consecutive elements are adjacent.
It is a path from its first element to its last element.

\begin{theorem}[Hex theorem~\cite{gale1979game}]\label{thm:hex}
Let $n \geq 1$, and let $X$ and $Y$ be two sets of cells of the square hexagonal grid $\Hgrid_n$ such that every cell belongs to exactly one of them.
Then there is a path in $X$ from a cell of the left side to a cell of the right side, or there is a path in $Y$ from a cell of the top side to a cell of the bottom side.
\end{theorem}

%The sets $X$ and $Y$ play different roles in this statement. But the theorem holds for every such pair of sets, so it also holds with $X$ and $Y$ exchanged.

Gale states the theorem for a board of hexagonal tiles~\cite[Section~2]{gale1979game}.
Every tile is marked either $\mathsf{x}$ or $\mathsf{o}$.
The theorem says that there is a path of tiles marked $\mathsf{x}$ that connects one pair of opposite sides of the board, or a path of tiles marked $\mathsf{o}$ that connects the other pair.
The tiles are our cells, and two tiles are adjacent if they have a common side, as in Figure~\ref{fig:hex-grid}.

\paragraph*{An undecidable set of grids.}
Let $S$ be an undecidable set of positive integers.
For example, $S$ can be the set of all $n$ such that the Turing machine encoded by $n$ halts on the empty word. Then the following set of grids is also undecidable:

\[
  \mathcal{P}_S \;\coloneqq\; \{ \mathfrak{A} : \mathfrak{A} \cong \Hgrid_n \text{ for some } n \in S \} .
\]
Note that it is a structural property over $\vocin$.

\paragraph*{Height and width.}
A path from the top side to the bottom side allows the party that holds it to recover the side length of the grid. The same holds for a path from the left side to the right side.
We now make this precise, for arbitrary local inputs.

Let $\mathfrak{B}$ be a finite $\vocin$-structure.
A set $C$ of elements of $\mathfrak{B}$ is \emph{connected} if it is nonempty and, for all $x, y \in C$, there is a path in $C$ from $x$ to $y$.
A \emph{component} of $\mathfrak{B}$ is a connected set that is not contained in a larger connected set.
Every element of $\mathfrak{B}$ lies in exactly one component, and adjacent elements lie in the same component.
A \emph{coordinate map} of a component $C$ is a map $\kappa \colon C \to \mathbb{Z}^2$ such that, for all $x, y \in C$,
\begin{align*}
  \hE(x,y)  &\quad \text{implies} \quad \kappa(y) - \kappa(x) = (0,1), \\
  \hSE(x,y) &\quad \text{implies} \quad \kappa(y) - \kappa(x) = (1,0), \\
  \hNE(x,y) &\quad \text{implies} \quad \kappa(y) - \kappa(x) = (-1,1) .
\end{align*}
These are the three kinds of edges of Definition~\ref{def:hexgrid}: the first coordinate is the row and the second coordinate is the column.
Since $C$ is connected, any two coordinate maps of $C$ differ by a constant vector.
So if $C$ has a coordinate map $\kappa = (\kappa_1, \kappa_2)$, then the following two numbers do not depend on the choice of $\kappa$.
The \emph{height} of $C$ is
\[
  \max_{x \in C} \kappa_1(x) \;-\; \min_{x \in C} \kappa_1(x) \;+\; 1 ,
\]
and the \emph{width} of $C$ is defined in the same way with $\kappa_2$.

A party can determine these numbers along paths, as in Figure~\ref{fig:hex-grid-split}.
For the height, traversing an $\hSE$-edge forward or an $\hNE$-edge backward
contributes $+1$, while traversing an $\hNE$-edge forward or an
$\hSE$-edge backward contributes $-1$.
Traversing an $\hE$-edge in either direction contributes $0$.
For the width, traversing an $\hE$-edge or an $\hNE$-edge forward contributes $+1$, and traversing it backward contributes $-1$.
Traversing an $\hSE$-edge in either direction contributes $0$.
The contributions along a path from $x$ to $y$ sum to $\kappa_1(y) - \kappa_1(x)$ for the height, and to $\kappa_2(y) - \kappa_2(x)$ for the width.

\begin{theorem}\label{thm:undecidable-conditional}
Suppose that the class $\mathcal{G}$ of square hexagonal grids is $\mathrm{MSO}$-definable.
Then $\mathcal{P}_S \in \RABFO$ for every set $S$ of positive integers.
In particular, $\RABFO$ contains an undecidable structural property.
\end{theorem}

\begin{proof}
Let $\chi$ be an $\mathrm{MSO}$ sentence over $\vocin$ that defines $\mathcal{G}$, and let $S$ be a set of positive integers.
We give a cut-invariant $\mathrm{MSO}$ protocol that recognizes $\mathcal{P}_S$, in which both parties use the same local transformation.
Then $\mathcal{P}_S \in \RABFO$ by Corollary~\ref{cor:mso-aggregator}.

\paragraph*{The local transformation.}
The working vocabulary is
\[
  \vocwk \;\coloneqq\; \vocin \cup \{W, \mathrm{In}, \mathrm{Row}, \mathrm{Col}\} ,
\]
where the symbol $\mathrm{In}$ is binary, and the symbols $W$, $\mathrm{Row}$ and $\mathrm{Col}$ are unary.
On a local input $\mathfrak{B}$, each party outputs $\mathfrak{B}$ extended by one fresh element $c_C$ for every component $C$ of $\mathfrak{B}$, and by one further fresh element, which keeps the output nonempty.
The new relations are
\begin{align*}
  W &\coloneqq \dom(\mathfrak{B}), \\
  \mathrm{In}  &\coloneqq \{ (x, c_C) : C \text{ is a component of } \mathfrak{B},\ x \in C \}, \\
  \mathrm{Row} &\coloneqq \{ c_C : C \text{ has a coordinate map, and the height of } C \text{ belongs to } S \}, \\
  \mathrm{Col} &\coloneqq \{ c_C : C \text{ has a coordinate map, and the width of } C \text{ belongs to } S \} .
\end{align*}
The set $S$ may be undecidable.
This is not a problem, since the parties have unbounded computational power.

This map is isomorphism-invariant.
Indeed, let $h$ be an isomorphism from $\mathfrak{B}$ onto $\mathfrak{B}'$.
It maps the components of $\mathfrak{B}$ onto the components of $\mathfrak{B}'$, and it preserves the existence of a coordinate map, the height and the width.
So $h$ extends to an isomorphism between the two outputs, which sends $c_C$ to $c_{h(C)}$ and the remaining fresh element to the remaining fresh element.
Hence the map is a local transformation.

\paragraph*{The sentence.}
The aggregator uses the $\mathrm{MSO}$ sentence
\[
  \varphi \;\coloneqq\; \chi^{\mathrm{in}} \wedge \varphi_0 .
\]
The first part is the relativization of $\chi$ to the input (Lemma~\ref{lem:input-sentence}).
It says that the input is a square hexagonal grid.
The second part reads the answer from a component that joins two opposite sides:
\begin{align*}
  \varphi_0 \;\coloneqq\; \exists c\, \Bigl(
    & \bigl( \mathrm{Row}(c) \wedge \exists x\, ( \mathrm{In}(x,c) \wedge \mathrm{top}(x) ) \wedge \exists x\, ( \mathrm{In}(x,c) \wedge \mathrm{bottom}(x) ) \bigr) \\
    {} \vee {} & \bigl( \mathrm{Col}(c) \wedge \exists x\, ( \mathrm{In}(x,c) \wedge \mathrm{left}(x) ) \wedge \exists x\, ( \mathrm{In}(x,c) \wedge \mathrm{right}(x) ) \bigr) \Bigr) .
\end{align*}

\paragraph*{Correctness.}
Consider an input structure $\mathfrak{A}$ with universe $D$, a split along $D_A$ with $D_B = D \setminus D_A$, and the middle structure $\mathfrak{M}$.
We show that
\begin{equation}\label{eq:hex-verdict}
  \mathfrak{M} \models \varphi
  \quad \Longleftrightarrow \quad
  \mathfrak{A} \in \mathcal{P}_S .
\end{equation}
If $\mathfrak{A} \notin \mathcal{G}$, then both sides are false: the left side because $\mathfrak{M}$ does not satisfy $\chi^{\mathrm{in}}$, and the right side because every member of $\mathcal{P}_S$ belongs to $\mathcal{G}$.
So suppose that $\mathfrak{A} \in \mathcal{G}$, and fix an isomorphism $\pi$ from $\mathfrak{A}$ onto $\Hgrid_n$.
Then $\mathfrak{M}$ satisfies $\chi^{\mathrm{in}}$, and $\mathfrak{A} \in \mathcal{P}_S$ if and only if $n \in S$.
So it remains to show that $\mathfrak{M} \models \varphi_0$ if and only if $n \in S$.

In $\mathfrak{M}$ the relations $\hE$, $\hNE$ and $\hSE$ are those of $\mathfrak{A}$, by the read-only condition.
So for an element $x \in D$, the formula $\mathrm{top}(x)$ holds in $\mathfrak{M}$ if and only if $\pi(x)$ lies on the top side of $\Hgrid_n$, and similarly for the three other sides.
The elements $c$ of $\mathfrak{M}$ with $\mathrm{Row}(c)$ or $\mathrm{Col}(c)$ are of the form $c_C$, where $C$ is a component of one of the two local inputs, and $\mathrm{In}(x, c_C)$ holds exactly for the elements $x \in C$.

Let $C$ be a component of one of the two local inputs.
Since $\pi$ is an isomorphism, its restriction to $C$ is a coordinate map of $C$.
Suppose that $C$ contains an element $x$ with $\mathrm{top}(x)$ and an element $y$ with $\mathrm{bottom}(y)$.
Then $\pi(x)$ lies in row $1$ and $\pi(y)$ lies in row $n$, so the height of $C$ is $n$.
Hence $\mathrm{Row}(c_C)$ holds if and only if $n \in S$.
In the same way, if $C$ contains an element $x$ with $\mathrm{left}(x)$ and an element $y$ with $\mathrm{right}(y)$, then the width of $C$ is $n$, and $\mathrm{Col}(c_C)$ holds if and only if $n \in S$.
Therefore, if $\mathfrak{M} \models \varphi_0$, then $n \in S$.

Conversely, suppose that $n \in S$.
The sets $\pi(D_A)$ and $\pi(D_B)$ partition the cells of $\Hgrid_n$.
By the Hex theorem (Theorem~\ref{thm:hex}), there is a path in $\pi(D_A)$ from the left side to the right side, or there is a path in $\pi(D_B)$ from the top side to the bottom side.
Suppose that there is a path in $\pi(D_B)$ from the top side to the bottom side, as in Figure~\ref{fig:hex-grid-split}.
Since $\pi$ is an isomorphism, the corresponding elements of $\mathfrak{A}$ form a path in $D_B$.
Consecutive elements of this path are adjacent in the local input $\mathfrak{A}[D_B]$, so all of them lie in one component $C$ of this local input.
This component contains an element $x$ with $\mathrm{top}(x)$ and an element $y$ with $\mathrm{bottom}(y)$.
As we have seen, its height is $n$.
Since $n \in S$, the element $c_C$ is in $\mathrm{Row}$.
So $\varphi_0$ holds in $\mathfrak{M}$.
The other case is the same, with $D_A$, the left side, the right side, the width and $\mathrm{Col}$.
This proves~\eqref{eq:hex-verdict}.

\paragraph*{The protocol.}
The local transformation and the sentence $\varphi$ form an $\mathrm{MSO}$ protocol.
By~\eqref{eq:hex-verdict}, it is cut-invariant and it recognizes $\mathcal{P}_S$.
So $\mathcal{P}_S \in \mathsf{RAB}[\mathrm{MSO}] = \RABFO$, by Corollary~\ref{cor:mso-aggregator}.
If $S$ is undecidable, then $\mathcal{P}_S$ is undecidable.
\end{proof}

The first part of $\varphi$ cannot be replaced by an intersection with $\mathcal{G}$ (Proposition~\ref{prop:boolean}), because the sentence $\varphi_0$ alone does not give a cut-invariant protocol.
For example, let $S = \{2\}$ and consider the grid $\Hgrid_{1,2}$, which has two cells.
If Alice receives both cells, then $\varphi_0$ holds: her component has width $2$, and it contains the left side and the right side.
If each party receives one cell, then $\varphi_0$ fails.
It remains to prove the assumption of Theorem~\ref{thm:undecidable-conditional}.

\begin{figure}[htbp]
  \centering
  \begin{tikzpicture}[x=1.3cm,y=1.3cm,>=stealth,
    vertex/.style={circle,fill=black,inner sep=1.8pt},
    edge/.style={->,semithick,shorten <=3pt,shorten >=3pt},
    edge label/.style={midway,sloped,fill=white,inner sep=1.5pt,
      font=\tiny}]
    \foreach \i in {0,...,3} {
      \foreach \j in {0,...,3} {
        \node[vertex] (v-\i-\j) at (\j,-\i) {};
      }
    }
    \foreach \i in {0,...,3} {
      \foreach \j [evaluate=\j as \next using int(\j+1)] in {0,...,2} {
        \draw[edge] (v-\i-\j) -- node[edge label] {$E$} (v-\i-\next);
      }
    }
    \foreach \i [evaluate=\i as \next using int(\i+1)] in {0,...,2} {
      \foreach \j in {0,...,3} {
        \draw[edge] (v-\i-\j) -- node[edge label] {$SE$} (v-\next-\j);
      }
    }
    \foreach \i [evaluate=\i as \prev using int(\i-1)] in {1,...,3} {
      \foreach \j [evaluate=\j as \next using int(\j+1)] in {0,...,2} {
        \draw[edge] (v-\i-\j) -- node[edge label] {$NE$} (v-\prev-\next);
      }
    }
  \end{tikzpicture}
  \caption{A $4\times4$ square grid with $E$-edges pointing right,
    $SE$-edges pointing down, and additional $NE$-edges pointing diagonally up and right.}
  \label{fig:grid-diagonals}
\end{figure}
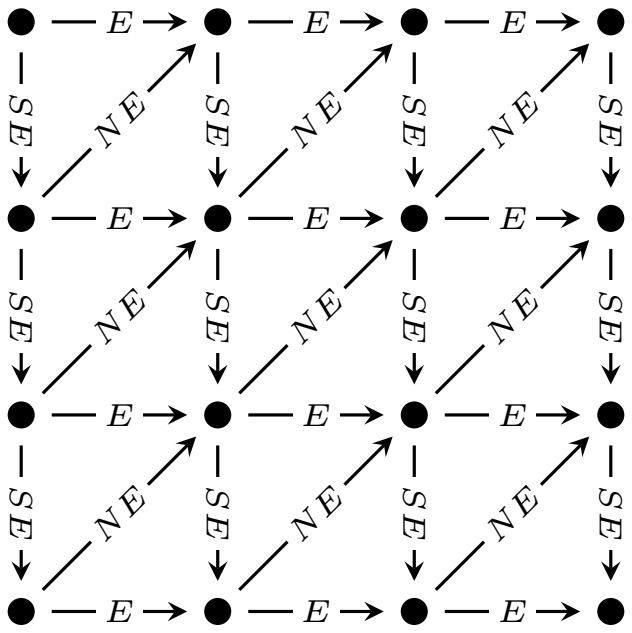

\begin{theorem}[Syntax check]\label{thm:syntax-check}
There is an $\mathrm{MSO}$ sentence $\chi_{\mathrm{hex}}$ over $\vocin$ such that a finite $\vocin$-structure satisfies $\chi_{\mathrm{hex}}$ if and only if it is isomorphic to $\Hgrid_n$ for some $n \geq 1$.
In other words, the class $\mathcal{G}$ of square hexagonal grids is $\mathrm{MSO}$-definable.
\end{theorem}
% !TEX root = main.tex
% Hex MSO syntax check
{
Observe that (by Definition~\ref{def:hexgrid}) a square hexagonal grid is
simply the usual square grid
with additional diagonal edges
(Figure~\ref{fig:grid-diagonals}).
Square grids are MSO-definable
\cite[Proposition~5.14(1)]{courcelle2012graph}.
Moreover, the construction in the cited proof uses a
four-colouring of vertices that distinguishes horizontal
and vertical successor edges, allowing us to represent
these by the separate relations $E$ and $SE$.

The additional diagonal relation can be axiomatized by the following sentence.
\[
  \forall x\forall y\,
  \bigl(NE(x,y) \leftrightarrow
  \exists z\,(SE(z,x)\land E(z,y))\bigr).
\]
}

\begin{corollary}\label{cor:undecidable}
The class $\RABFO$ contains an undecidable structural property.
More precisely, $\mathcal{P}_S \in \RABFO$ for every set $S$ of positive integers.
\end{corollary}

\begin{proof}
This follows from Theorem~\ref{thm:undecidable-conditional} and Theorem~\ref{thm:syntax-check}.
\end{proof}

%The same phenomenon is known for recognizable sets of graphs: every set of square grids is recognizable~\cite[Proposition~4.36]{courcelleEngelfriet2012}, and so there are uncountably many recognizable sets of graphs.
%The reason there is that a square grid cannot be cut into two large parts along a small boundary.
%In our model the cut is an arbitrary partition ?
%\input{syntax_check.tex}

\section{Bounded Budgets}\label{sec:bounded-budgets}
\subsection{Connectivity Needs a Large Budget}\label{sec:conn}

Let $\vocin \coloneqq \{E\}$ with $E$ binary, so that input structures are finite directed graphs.
A graph is \emph{connected} if every two of its elements are joined by a path that may use the edges in both directions.
Let $\mathcal{P}_{\mathrm{CONN}}$ be the class of all connected graphs.

\begin{theorem}\label{thm:conn}
$\mathcal{P}_{\mathrm{CONN}} \notin \RABpoly$.
In particular, $\mathcal{P}_{\mathrm{CONN}} \notin \RABzero$.
\end{theorem}
\noindent
The proof rests on a classical theorem about circuits.
\paragraph*{Circuits.}
A \emph{circuit with $n$ inputs} is specified by the following ingredients, as in~\cite[Definition~6.2]{libkin2004elements}.
\begin{itemize}
\item A finite directed acyclic graph. Its nodes are called \emph{gates}.
\item A label for every gate. The label is one of the input bits $x_1, \dots, x_n$, or one of $\neg$, $\vee$ and $\wedge$.
\item One gate, called the \emph{output gate}.
\end{itemize}
A gate labelled by an input bit has no incoming edge, and a gate labelled by $\neg$ has exactly one.
A gate labelled by $\vee$ or $\wedge$ may have any number of incoming edges.
On an input $x \in \{0,1\}^n$, every gate has a value in $\{0,1\}$.
A gate labelled by $x_i$ has the value $x_i$.
The value of any other gate is computed from the values of the gates that have an edge to it: a $\neg$ gate negates the value, a $\vee$ gate takes the disjunction of the values, and a $\wedge$ gate takes the conjunction.
So with no incoming edge, a $\vee$ gate has the value $0$ and a $\wedge$ gate has the value $1$.
The circuit \emph{outputs} the value of its output gate.
The \emph{size} of a circuit is the number of its gates, and its \emph{depth} is the length of a longest path to the output gate.
A \emph{family of circuits} consists of a circuit $C_n$ with $n$ inputs for every $n \geq 1$.
The family is \emph{non-uniform}: the circuit $C_n$ may depend on $n$ in an arbitrary way.
It has \emph{constant depth and polynomial size} if there are a number $d$ and a polynomial $q$ such that every $C_n$ has depth at most $d$ and size at most $q(n)$.
See also~\cite{vollmer1999}.

For $x \in \{0,1\}^n$, let $\mathrm{parity}_n(x) \coloneqq 1$ if the number of ones in $x$ is odd, and $\mathrm{parity}_n(x) \coloneqq 0$ otherwise.

\begin{theorem}[Furst, Saxe and Sipser~\cite{furstSaxeSipser1984}, Ajtai~\cite{ajtai1983}]\label{thm:parity}
No family of circuits of constant depth and polynomial size computes $\mathrm{parity}_n$ for every $n \geq 1$.
\end{theorem}

Suppose, towards a contradiction, that some protocol with a polynomial budget recognizes $\mathcal{P}_{\mathrm{CONN}}$.
We claim that then a family of circuits of constant depth and polynomial size computes parity, which contradicts Theorem~\ref{thm:parity}.

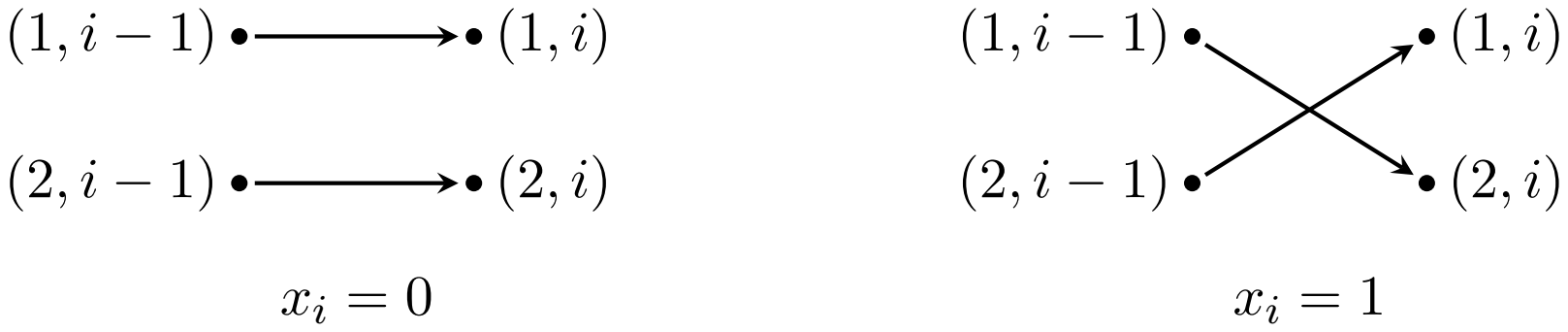
\begin{figure}[ht]
\centering
\begin{tikzpicture}[x=1.6cm, y=1.0cm, >=stealth]
  \foreach \s/\lab in {0/0, 6.5/1} {
    \begin{scope}[xshift=\s cm]
      \fill (0,1) circle (1.6pt) node[left] {\small $(1,i-1)$};
      \fill (0,0) circle (1.6pt) node[left] {\small $(2,i-1)$};
      \fill (1,1) circle (1.6pt) node[right] {\small $(1,i)$};
      \fill (1,0) circle (1.6pt) node[right] {\small $(2,i)$};
      \node at (0.5,-0.8) {\small $x_i = \lab$};
    \end{scope}
  }
  \draw[->, thick, shorten <=3pt, shorten >=3pt] (0,1) -- (1,1);
  \draw[->, thick, shorten <=3pt, shorten >=3pt] (0,0) -- (1,0);
  \begin{scope}[xshift=6.5cm]
    \draw[->, thick, shorten <=3pt, shorten >=3pt] (0,1) -- (1,0);
    \draw[->, thick, shorten <=3pt, shorten >=3pt] (0,0) -- (1,1);
  \end{scope}
\end{tikzpicture}
\caption{The two edges between the columns $i-1$ and $i$. They are parallel if $x_i = 0$, and they cross if $x_i = 1$.}
\label{fig:conn-bits}
\end{figure}

\paragraph*{The graphs.}
Let $n \geq 1$ and $x = x_1 \cdots x_n \in \{0,1\}^n$.
We define a graph $\mathfrak{N}_x$ with the universe
\[
  \{1, 2\} \times \{0, 1, \dots, n\} .
\]
We call $(1,i)$ the \emph{upper} vertex and $(2,i)$ the \emph{lower} vertex of \emph{column} $i$.
The edges follow the bits of $x$.
The bit $x_i$ joins column $i-1$ to column $i$, as in Figure~\ref{fig:conn-bits}.
If $x_i = 0$, the two edges are parallel: upper goes to upper and lower goes to lower.
If $x_i = 1$, the two edges cross: upper goes to lower and lower goes to upper.
Finally, the upper vertex of column $n$ goes to the upper vertex of column $0$, and the lower vertex of column $n$ goes to the lower vertex of column $0$.

\begin{figure}[ht]
\centering
\begin{tikzpicture}[x=2.2cm, y=1.5cm, >=stealth]
  % the two parts of the even--odd split
  \foreach \c in {0,2} {
    \fill[blue!12, rounded corners=6pt] (\c-0.3,-0.35) rectangle (\c+0.3,1.35);
    \node[align=center] at (\c,-1.55) {\small column $\c$\\ \small\color{blue!60!black} Alice};
  }
  \foreach \c in {1,3} {
    \fill[orange!20, rounded corners=6pt] (\c-0.3,-0.35) rectangle (\c+0.3,1.35);
    \node[align=center] at (\c,-1.55) {\small column $\c$\\ \small\color{orange!60!black} Bob};
  }
  % vertices
  \foreach \c in {0,1,2,3} {
    \fill (\c,1) circle (2pt);
    \fill (\c,0) circle (2pt);
  }
  % edges that depend on a bit
  \draw[->, thick, shorten <=4pt, shorten >=4pt] (0,1) -- (1,1);
  \draw[->, thick, shorten <=4pt, shorten >=4pt] (0,0) -- (1,0);
  \draw[->, thick, shorten <=4pt, shorten >=4pt] (1,1) -- (2,0);
  \draw[->, thick, shorten <=4pt, shorten >=4pt] (1,0) -- (2,1);
  \draw[->, thick, shorten <=4pt, shorten >=4pt] (2,1) -- (3,1);
  \draw[->, thick, shorten <=4pt, shorten >=4pt] (2,0) -- (3,0);
  \node at (0.5,0.5) {\small $x_1 = 0$};
  \node at (1.5,1.2) {\small $x_2 = 1$};
  \node at (2.5,0.5) {\small $x_3 = 0$};
  % the two closing edges
  \draw[->, thick, shorten <=4pt, shorten >=4pt] (3,1) .. controls (2.6,2.3) and (0.4,2.3) .. (0,1);
  \draw[->, thick, shorten <=4pt, shorten >=4pt] (3,0) .. controls (2.6,-1.3) and (0.4,-1.3) .. (0,0);
\end{tikzpicture}
\caption{The graph $\mathfrak{N}_{010}$ with the even--odd split. It has one crossing, and it is a single cycle through all eight vertices.}
\label{fig:conn-split}
\end{figure}
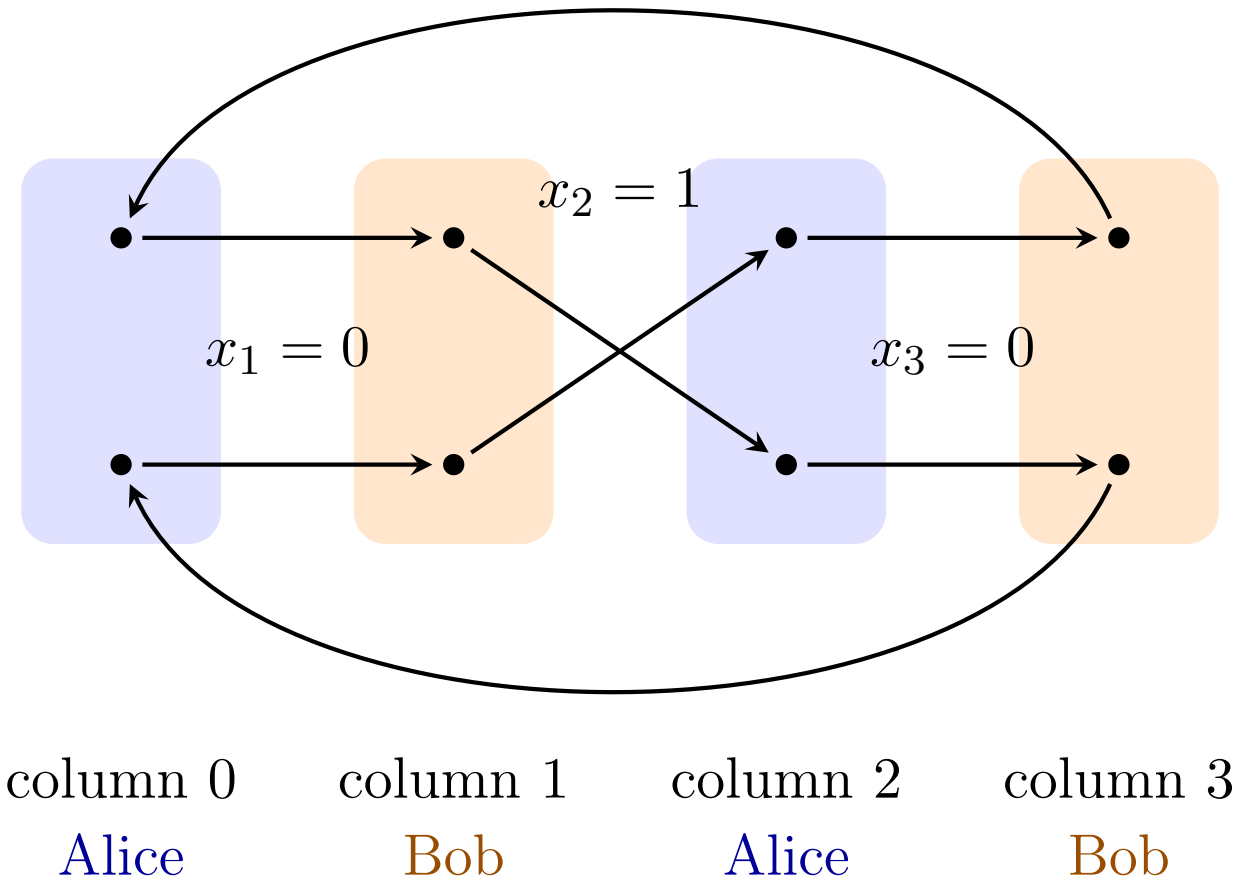

\begin{observation}\label{obs:conn-parity}
The graph $\mathfrak{N}_x$ is connected if and only if $\mathrm{parity}_n(x) = 1$.
\end{observation}

\begin{proof}
Straightforward.
\end{proof}

For example, the graph $\mathfrak{N}_{010}$ of Figure~\ref{fig:conn-split} is one cycle with eight vertices, and the graph $\mathfrak{N}_{000}$ consists of two cycles with four vertices each.

\paragraph*{Bit-dependent families.}
The graphs $\mathfrak{N}_x$ have one more property, and it is the one that matters for circuits.
Whether a pair of vertices is an edge either depends on one bit of $x$, or it depends only on the length of $x$.
We now make this precise for arbitrary vocabularies.

\begin{definition}\label{def:bit-dependent}
Let $\sigma$ be a vocabulary.
A \emph{bit-dependent family} over $\sigma$ consists of a finite nonempty set $M_n$ for every $n \geq 1$, and of a $\sigma$-structure $\mathfrak{M}_x$ with universe $M_n$ for every $x \in \{0,1\}^n$, such that the following holds.
For every $n$, every relation symbol $R$ of $\sigma$ and every tuple $\bar a$ of elements of $M_n$ of the right length, we are in one of two cases.
\begin{enumerate}
\item The tuple \emph{depends on one bit}.
There is an index $i$ such that $\bar a \in R^{\mathfrak{M}_x}$ if and only if $x_i = 1$, for all $x \in \{0,1\}^n$, or such that $\bar a \in R^{\mathfrak{M}_x}$ if and only if $x_i = 0$, for all $x \in \{0,1\}^n$.
\item The tuple \emph{depends only on the length}.
Either $\bar a \in R^{\mathfrak{M}_x}$ for all $x \in \{0,1\}^n$, or $\bar a \notin R^{\mathfrak{M}_x}$ for all $x \in \{0,1\}^n$.
\end{enumerate}
The family is \emph{polynomial} if there is a polynomial $q$ with $|M_n| \leq q(n)$ for every $n$.
\end{definition}

The graphs $\mathfrak{N}_x$ form a polynomial bit-dependent family.
A pair $\bigl( (r, i-1), (r', i) \bigr)$ depends on the bit $x_i$.
The two closing edges are present for every $x$, and every other pair is absent for every $x$.

\begin{lemma}\label{lem:circuit}
Let $(\mathfrak{M}_x)$ be a polynomial bit-dependent family over $\sigma$, and let $\psi$ be a first-order sentence over $\sigma$.
Then there is a family of circuits $(C_n)_{n \geq 1}$ of constant depth and polynomial size such that, for every $n \geq 1$ and every $x \in \{0,1\}^n$,
\[
  C_n \text{ outputs } 1 \text{ on } x
  \quad \Longleftrightarrow \quad
  \mathfrak{M}_x \models \psi .
\]
\end{lemma}

\begin{proof}
This is the standard translation of a first-order sentence into a circuit, see the proofs of~\cite[Theorem~6.4]{libkin2004elements} and~\cite[Theorem~4.69]{vollmer1999}.
Fix $n$.
The circuit $C_n$ has one gate for every subformula of $\psi$ and every choice of elements of $M_n$ for its free variables.
For $\neg$, $\vee$ and $\wedge$ we use a gate with the same label.
%For a quantifier $\exists y$ we use a $\vee$ gate, and for $\forall y$ a $\wedge$ gate, similar to \cite[Theorem~6.4]{libkin2004elements} .
For $\exists y\, \theta(y)$ we use a $\vee$ gate, whose incoming edges come from the gates of $\theta(a)$, one for every $a \in M_n$.
For $\forall y\, \theta(y)$ we use a $\wedge$ gate in the same way.
The only new point is the gate of an atomic formula $R(\bar a)$.
If the tuple $\bar a$ depends on the bit $x_i$, then this gate is the input $x_i$ or its negation.
If the tuple depends only on the length, then its truth value is the same for all $x \in \{0,1\}^n$, and we hard-code it: the gate is a $\wedge$ gate or a $\vee$ gate without incoming edges.
We do the same for an equality between two elements.
Hard-coding is allowed because the family of circuits is non-uniform.

The depth of $C_n$ is at most the number of subformulas of $\psi$ plus one, which does not depend on $n$. The size of $C_n$ is polynomial in $|M_n|$, and hence in $n$.
\end{proof}

\paragraph*{The middle structures.}
We now show that the same property holds after a protocol has run, if the adversary splits the input in the right way.
The \emph{even--odd split} of $\mathfrak{N}_x$ gives the columns with an even number to Alice and the columns with an odd number to Bob, as in Figure~\ref{fig:conn-split}.

\begin{lemma}\label{lem:conn-middle}
Let $(\vocwk, f_A, f_B, \varphi)$ be the ingredients of a protocol $\Pi$ with a polynomial budget.
For $x \in \{0,1\}^n$, let $\mathfrak{M}_x$ be the middle structure of the run of $\Pi$ on $\mathfrak{N}_x$ with the even--odd split.
Then $(\mathfrak{M}_x)$ is a polynomial bit-dependent family over $\vocwk$.
\end{lemma}

\begin{proof}
Fix $n$.
The edges that depend on $x$ join two neighbouring columns, so they join a vertex of Alice and a vertex of Bob.
Hence the local input of Alice is the same for all $x \in \{0,1\}^n$, and so is the local input of Bob.
So the two local outputs are also the same for all $x \in \{0,1\}^n$.
We fix them once.
Their elements form the universe $M_n$ of all the middle structures $\mathfrak{M}_x$.
A local input has at most $n + 2$ elements, and the budget is polynomial.
So $|M_n|$ is bounded by a polynomial in $n$.

Now consider a tuple over $M_n$.
For a symbol of $\vocwk$ other than $E$, the tuples in the relation come from the two local outputs.
So they depend only on the length.
For $E$, the parties cannot add edges, by the read-only condition of Definition~\ref{def:localtrans}.
So the edges of $\mathfrak{M}_x$ are the edges of $\mathfrak{N}_x$, and we have seen that these depend on one bit or only on the length.
\end{proof}

\begin{proof}[Proof of Theorem~\ref{thm:conn}]
Let $(\vocwk, f_A, f_B, \varphi)$ be the ingredients of a cut-invariant protocol $\Pi$ with a polynomial budget that recognizes $\mathcal{P}_{\mathrm{CONN}}$, and let $\mathfrak{M}_x$ be as in Lemma~\ref{lem:conn-middle}.
By Lemma~\ref{lem:conn-middle} and Lemma~\ref{lem:circuit}, applied to the sentence $\varphi$, there is a family of circuits $(C_n)_{n \geq 1}$ of constant depth and polynomial size such that $C_n$ outputs $1$ on $x$ if and only if $\mathfrak{M}_x \models \varphi$.
Hence, for every $x \in \{0,1\}^n$,
\[
  \mathfrak{M}_x \models \varphi
  \quad \Longleftrightarrow \quad
  \mathfrak{N}_x \text{ is connected}
  \quad \Longleftrightarrow \quad
  \mathrm{parity}_n(x) = 1 .
\]
Consequently the circuits $C_n$ compute parity, which contradicts Theorem~\ref{thm:parity}.
\end{proof}

Observe that the proof uses connectivity only through Observation~\ref{obs:conn-parity}.
So the same argument works for every structural property that separates the two cases of that observation.
Examples are strong connectivity, the existence of a Hamiltonian cycle, and reachability of the lower vertex of column $0$ from the upper vertex of column $0$, when these two vertices are marked by unary symbols.

Observe also that the argument must fail for an unbounded budget.
Connectivity is definable in monadic second-order logic, and so $\mathcal{P}_{\mathrm{CONN}} \in \RABFO$ by Theorem~\ref{thm:msoinclusion}.
Hence $\RABpoly \subsetneq \RABFO$, and the exponential number of fresh elements in the proof of Theorem~\ref{thm:msoinclusion} cannot be replaced by a polynomial number.

\subsection{Some Complexity Remarks on \texorpdfstring{$\RABzero$}{RAB0[FO]}}\label{sec:complexity-remarks}

The proof of Theorem~\ref{thm:conn} uses connectivity only at one point.
We now state the method in general, relate it to a classical notion of complexity theory, and apply it to several $\mathrm{NP}$-complete structural properties.

\begin{lemma}[Blind families]\label{lem:blind}
Let $\mathcal{P}$ be a structural property over $\vocin$.
Suppose that for every $n \geq 1$ and every $x \in \{0,1\}^n$ there is a $\vocin$-structure $\mathfrak{A}_x$ such that the following holds.
\begin{enumerate}
\item\label{blind:proj} The structures $\mathfrak{A}_x$ form a polynomial bit-dependent family (Definition~\ref{def:bit-dependent}).
\item\label{blind:parity} There is $d \in \{0,1\}$ such that $\mathfrak{A}_x \in \mathcal{P}$ if and only if $\mathrm{parity}_n(x) = d$.
\item\label{blind:split} For every $n$ there is a split of the common universe such that every tuple that depends on one bit is crossing.
\end{enumerate}
Then $\mathcal{P} \notin \RABzero$.
\end{lemma}

We call the split of item~\ref{blind:split} \emph{blind}, and the family a \emph{blind family} for $\mathcal{P}$.
Consider a tuple whose elements all belong to Alice, or all belong to Bob.
It is not crossing, so by item~\ref{blind:split} it does not depend on a bit: it depends only on the length.
These are exactly the tuples of the two local inputs.
So the two local inputs are the same for all $x \in \{0,1\}^n$, and the parties learn nothing about $x$.

\begin{proof}
Suppose that a protocol $\Pi$ with a constant budget recognizes $\mathcal{P}$, and let $\varphi$ be its sentence.
For $x \in \{0,1\}^n$, let $\mathfrak{M}_x$ be the middle structure of the run of $\Pi$ on $\mathfrak{A}_x$ with the blind split.
The local inputs do not depend on $x$.
So, exactly as in the proof of Lemma~\ref{lem:conn-middle}, the structures $\mathfrak{M}_x$ form a polynomial bit-dependent family.
By Lemma~\ref{lem:circuit}, there are circuits $C_n$ of constant depth and polynomial size such that $C_n$ outputs $1$ on $x$ if and only if $\mathfrak{M}_x \models \varphi$.
By cut-invariance and item~\ref{blind:parity}, this holds if and only if $\mathrm{parity}_n(x) = d$.
If $d = 0$, we add one $\neg$ gate.
So we obtain circuits of constant depth and polynomial size for parity, which contradicts Theorem~\ref{thm:parity}.
\end{proof}

\paragraph*{Polynomial structural projections.}
Lemma~\ref{lem:blind} can be stated with a notion of reduction that we call a polynomial structural projection.
It is a generalization, from Boolean functions to structures, of the $p$-projection of Valiant~\cite[Section~2 ``Definitions'', pages~255--256]{valiant1982}, see also~\cite[Section~4.5.3, page~133]{vollmer1999}.

Let $\sigma$ be a vocabulary and $V$ a set.
A \emph{$\sigma$-fact over $V$} is given by a symbol $R \in \sigma$ and a tuple $\bar a$ of elements of $V$ of length $\mathrm{ar}(R)$.
We write it $R(\bar a)$.
It \emph{holds} in a $\sigma$-structure with universe $V$ if $\bar a$ is in the relation of $R$.
A structure with universe $V$ is determined by the facts that hold in it.

\begin{definition}[Polynomial structural projection]\label{def:projection}
Let $\sigma$ and $\tau$ be vocabularies.
A \emph{polynomial structural projection} $\pi$ from $\sigma$-structures to $\tau$-structures is specified by the following ingredients, for every number $m \geq 1$.
Here $m$ is the number of elements of the input structure.
\begin{itemize}
\item A finite nonempty set $V_m$, the universe of the outputs for the inputs with $m$ elements.
\item A \emph{rule} for every $\tau$-fact $S(\bar b)$ over $V_m$.
A rule speaks about an input structure whose $m$ elements are enumerated as $a_1, \dots, a_m$.
It is of one of four kinds.
\begin{enumerate}
\item[(1)] The fact $S(\bar b)$ always holds.
\item[(2)] The fact $S(\bar b)$ never holds.
\item[(3)] The fact $S(\bar b)$ holds if and only if a given fact $R(a_{i_1}, \dots, a_{i_r})$ of the input holds.
\item[(4)] The fact $S(\bar b)$ holds if and only if a given fact $R(a_{i_1}, \dots, a_{i_r})$ of the input does not hold.
\end{enumerate}
In the kinds~(3) and~(4), the rule gives the symbol $R \in \sigma$ and the indices $i_1, \dots, i_r \in \{1, \dots, m\}$.
\end{itemize}
We require that there is a polynomial $q$ with $|V_m| \leq q(m)$ for every $m$.

Let $\mathfrak{A}$ be a $\sigma$-structure with $m$ elements, and let $a_1, \dots, a_m$ be an enumeration of its elements.
The polynomial structural projection maps $\mathfrak{A}$, with this enumeration, to the $\tau$-structure $\pi(\mathfrak{A})$ with universe $V_m$ in which every fact holds according to its rule.

Let $\mathcal{P}$ be a structural property over $\sigma$ and $\mathcal{Q}$ a structural property over $\tau$.
The polynomial structural projection $\pi$ is a polynomial structural projection \emph{from $\mathcal{P}$ to $\mathcal{Q}$} if, for every $m$, every $\sigma$-structure $\mathfrak{A}$ with $m$ elements and every enumeration of its elements,
\[
  \mathfrak{A} \in \mathcal{P}
  \quad \Longleftrightarrow \quad
  \pi(\mathfrak{A}) \in \mathcal{Q} .
\]
Then we say that $\mathcal{P}$ \emph{reduces to $\mathcal{Q}$ by a polynomial structural projection}, and we write
\[
  \mathcal{P} \leq_{\mathrm{psp}} \mathcal{Q} .
\]
A class $\mathcal{C}$ of structural properties is \emph{closed under polynomial structural projections} if the following holds for all structural properties $\mathcal{P}_1$ and $\mathcal{P}_2$: if $\mathcal{P}_1$ reduces by a polynomial structural projection to $\mathcal{P}_2$, and $\mathcal{P}_2$ is in $\mathcal{C}$, then $\mathcal{P}_1$ is in $\mathcal{C}$.
\end{definition}

Like the $p$-projection of Valiant~\cite[Section~1 ``Introduction'', page~254]{valiant1982}, a polynomial structural projection is non-uniform.
It is given separately for every size $m$, and the rules for different sizes need not be related.

A polynomial structural projection acts on the tuples of the input.
By the rules of kind~(3), a tuple of the input is translated into tuples of the output: if the fact $R(a_{i_1}, \dots, a_{i_r})$ holds in the input, then all facts whose rule refers to it are put into the output.
One tuple of the input may be translated into several tuples of the output.
The rules of kind~(4) do the same for the tuples that are absent from the input.
By the rules of kind~(1), some tuples are added to the output for every input with $m$ elements.
They do not depend on the input.
They are the analogue of the constants that are substituted in~\cite[page~256]{valiant1982}.
No fact of the output depends on two facts of the input, and the universe of the output depends only on the size of the input.

The enumeration $a_1, \dots, a_m$ plays the role of the names of the variables in~\cite{valiant1982}.
The output $\pi(\mathfrak{A})$ may depend on the enumeration.
For a reduction this does no harm, because the condition is required for every enumeration.

In Valiant's definition, a Boolean function $A$ is a projection of a Boolean function $B$ if $A$ is obtained from $B$ by substituting for every variable of $B$ a variable of $A$, or the negation of a variable of $A$, or a constant.
The definition of a projection and of a $p$-projection is on page~255 of~\cite{valiant1982}, and the Boolean version, with the negated variables and the constants, is on page~256.
In our setting the variables of $B$ are the facts of the output, and the variables of $A$ are the facts of the input.
So our rules are exactly these substitutions.
The word ``polynomial'' stands for the bound on $|V_m|$.
Valiant calls a projection with such a bound a $p$-projection.

\paragraph{Bit strings.}
As in Section~\ref{sec:strings}, a string $x \in \{0,1\}^n$ is encoded by the structure $\langle x \rangle_{s}$ over the vocabulary $\{\mathrm{Succ}, U_0, U_1\}$.
We enumerate its elements along the successor relation, so $a_i$ is the $i$-th position.
A \emph{polynomial structural projection from bit strings} to $\tau$-structures is a polynomial structural projection $\pi$ from the structures over this vocabulary to $\tau$-structures.
We apply it to the structures $\langle x \rangle_{s}$, and obtain the structures $\pi(\langle x \rangle_{s})$.
A rule that refers to the fact $U_1(a_i)$ or $U_0(a_i)$ depends on the bit $x_i$, and a rule that refers to a successor fact gives the same answer for all $x$ of length $n$.
Hence these structures form a polynomial bit-dependent family over $\tau$ (Definition~\ref{def:bit-dependent}), and every polynomial bit-dependent family is of this form.

In this setting \emph{parity} is the structural property ``$U_1$ has an odd number of elements'', over the vocabulary $\{\mathrm{Succ}, U_0, U_1\}$.
So $\langle x \rangle_{s}$ is in parity if and only if $\mathrm{parity}_n(x) = 1$.

\paragraph*{Blind families as reductions.}
We can now say what Lemma~\ref{lem:blind} asks for.
Item~\ref{blind:proj} of the lemma says that $x \mapsto \mathfrak{A}_x$ is a polynomial structural projection from bit strings.
This is the part that comes from Valiant's notion.
Item~\ref{blind:parity} says which property is reduced: the polynomial structural projection is a reduction from parity, or from its complement, to $\mathcal{P}$.

Item~\ref{blind:split} of Lemma~\ref{lem:blind} is different.
It is a condition on the shape of the polynomial structural projection.
Consider a polynomial structural projection from bit strings, and fix a length $n \geq 1$.
The structure $\langle x \rangle_{s}$ of a string $x$ of length $n$ has $n$ elements, so $V_n$ is the universe of the outputs for these strings.
Call a fact over $V_n$ \emph{bit-dependent} if its rule refers to one of the facts $U_1(a_i)$ and $U_0(a_i)$, so that it depends on a bit of $x$.
An \emph{Alice--Bob bit-dependent colouring} of $V_n$ gives to every element one of two colours, the colour of Alice or the colour of Bob, such that every bit-dependent fact $S(\bar b)$ has, among the elements of $\bar b$, at least one element of each colour.

\begin{observation}\label{obs:blind-criterion}
A polynomial structural projection from bit strings has a blind split for $n$ if and only if $V_n$ has an Alice--Bob bit-dependent colouring.
\end{observation}
\begin{proof}
Straightforward.
\end{proof}
\noindent
For a structural property $\mathcal{Q}$ we write
\[
  \mathrm{parity} \leq^{\mathrm{AB}}_{\mathrm{psp}} \mathcal{Q}
\]
if there is a polynomial structural projection from parity to $\mathcal{Q}$ that has an Alice--Bob bit-dependent colouring for every length.
With this notation, Lemma~\ref{lem:blind} and Observation~\ref{obs:blind-criterion} say the following.

\begin{corollary}\label{cor:method}
If $\mathrm{parity} \leq^{\mathrm{AB}}_{\mathrm{psp}} \mathcal{Q}$, then $\mathcal{Q} \notin \RABzero$.
The same holds for the complement of parity in place of parity.
\end{corollary}
\begin{proof}
  Straightforward.
\end{proof}
\noindent
The colouring cannot be dropped from Corollary~\ref{cor:method}.
Indeed, $\mathrm{parity} \leq_{\mathrm{psp}} \mathrm{parity}$ by the polynomial structural projection that copies every fact.
But parity is in $\RABzero$: each party counts the elements of $U_1$ in its local input, as in Proposition~\ref{prop:even}.
This is no contradiction, because the bit-dependent facts of this polynomial structural projection are the facts $U_1(a_i)$ and $U_0(a_i)$.
They have only one element, so there is no Alice--Bob bit-dependent colouring.
In general, a polynomial structural projection from bit strings can have an Alice--Bob bit-dependent colouring only if it satisfies one condition: no bit is translated into a unary fact.

We do not know whether, for every $\mathrm{NP}$-complete structural property $\mathcal{Q}$, we have $\mathrm{parity} \leq^{\mathrm{AB}}_{\mathrm{psp}} \mathcal{Q}$.
An Alice--Bob bit-dependent colouring can fail to exist for a given polynomial structural projection, for example when $E(u,v)$, $E(v,w)$ and $E(w,u)$ are bit-dependent facts.
Then one must look for another polynomial structural projection.
In all the cases below a simple one exists.

\begin{theorem}\label{thm:threecol-lower}
For each of the following structural properties $\mathcal{Q}$ we have $\mathrm{parity} \leq^{\mathrm{AB}}_{\mathrm{psp}} \mathcal{Q}$.
Consequently, none of them is in $\RABzero$.
\begin{enumerate}
\item\label{hard:ham} Having a Hamiltonian cycle, for directed graphs and for undirected graphs. Having a Hamiltonian path.
\item\label{hard:col} Having a proper $k$-colouring, for every fixed $k \geq 2$. In particular $\mathcal{P}_{3\mathrm{COL}} \notin \RABzero$.
\item\label{hard:is} Having an independent set that contains at least half of the vertices.
\item\label{hard:vc} Having a vertex cover that contains at most half of the vertices.
\item\label{hard:clique} Having a clique that contains at least half of the vertices.
\item\label{hard:sat} Satisfiability of formulas in conjunctive normal form, even with two literals in every clause.
\end{enumerate}
\end{theorem}
\begin{proof}
  Similar to Section~\ref{sec:conn}
\end{proof}
In item~\ref{hard:sat} of Theorem~\ref{thm:threecol-lower} a formula is a structure over the vocabulary $\{\mathrm{Cl}, \mathrm{Pos}, \mathrm{Neg}\}$.
The unary relation $\mathrm{Cl}$ holds for the clauses, and the other elements are the variables.
The binary relations $\mathrm{Pos}(c, v)$ and $\mathrm{Neg}(c, v)$ say that the variable $v$ occurs in the clause $c$ positively or negatively.

The properties of items~\ref{hard:ham} to~\ref{hard:sat} are $\mathrm{NP}$-complete~\cite{gareyJohnson1979}, with two exceptions that are in $\mathrm{P}$: proper $2$-colourings, and formulas with two literals in every clause.
For items~\ref{hard:is} to~\ref{hard:clique}, the problem in~\cite{gareyJohnson1979} has a number $k$ in the input, and the version with half of the vertices is $\mathrm{NP}$-complete by a standard padding argument.
\begin{remark}[$\mathrm{NP}$-completeness and the order]\label{rem:structural-npc}
An algorithm needs an order on its input.
A Turing machine reads a string from its tape, and the positions of a string are ordered.
So a structure must first be written as a string, and every such encoding forces an order on its elements.
We use the standard encoding~\cite[Section~6.1, pages~87--88]{libkin2004elements}.
For a structure $\mathfrak{A}$ and a linear order $<$ of its universe, the string $\mathrm{enc}(\mathfrak{A}, <) \in \{0,1\}^*$ is the encoding of $\mathfrak{A}$ in which the elements are taken in the order $<$.
The encodings $\mathrm{enc}(\mathfrak{A}, <)$ and $\mathrm{enc}(\mathfrak{B}, <')$ of two structures over the same vocabulary are equal if and only if $(\mathfrak{A}, <)$ and $(\mathfrak{B}, <')$ are isomorphic.
For a structural property $\mathcal{Q}$, let
\[
  \mathrm{enc}(\mathcal{Q}) \coloneqq \{\, \mathrm{enc}(\mathfrak{A}, <) : \mathfrak{A} \in \mathcal{Q} \text{ and } < \text{ is a linear order of } \dom(\mathfrak{A}) \,\} .
\]
In this language every structure of $\mathcal{Q}$ occurs with all its orders.

In the standard definition, an $\mathrm{NP}$-complete problem is a language of strings.
So the order is a part of the definition.
A structural property has no order: it is a class of structures that is closed under isomorphism.
For example,
\[
  \mathcal{P}_{3\mathrm{COL}} = \{\, \mathfrak{G} : \mathfrak{G} \text{ has a proper $3$-colouring} \,\}
\]
is a structural property, and
\[
  \mathrm{enc}(\mathcal{P}_{3\mathrm{COL}}) = \{\, \mathrm{enc}(\mathfrak{G}, <) : \mathfrak{G} \in \mathcal{P}_{3\mathrm{COL}} \text{ and } < \text{ is a linear order of } \dom(\mathfrak{G}) \,\}
\]
is a language of bit strings.
These are two different objects.
Only the second one is an $\mathrm{NP}$-complete problem in the standard definition.
For us the first one matters, because our lower bounds are about structural properties.

We say that $\mathcal{Q}$ is an \emph{$\mathrm{NP}$-complete structural property} if the language $\mathrm{enc}(\mathcal{Q})$ is $\mathrm{NP}$-complete in the standard definition.
That is, $\mathrm{enc}(\mathcal{Q})$ is in $\mathrm{NP}$, and every language in $\mathrm{NP}$ reduces to it by a polynomial-time many-one reduction.
In the same way, $\mathcal{Q}$ is \emph{decidable}, or \emph{in $\mathrm{P}$}, if the language $\mathrm{enc}(\mathcal{Q})$ is.
An algorithm for $\mathrm{enc}(\mathcal{Q})$ reads a structure with one of its orders, and it may use this order.
But its answer does not depend on the order: since $\mathcal{Q}$ is closed under isomorphism, $\mathrm{enc}(\mathfrak{A}, <)$ is in $\mathrm{enc}(\mathcal{Q})$ if and only if $\mathfrak{A} \in \mathcal{Q}$.
\end{remark}

\begin{proposition}\label{prop:npc-barrier}
Suppose that $\mathrm{parity} \leq^{\mathrm{AB}}_{\mathrm{psp}} \mathcal{Q}$ holds for every $\mathrm{NP}$-complete structural property $\mathcal{Q}$, in the sense of Remark~\ref{rem:structural-npc}.
Then $\mathrm{P} \neq \mathrm{NP}$.
\end{proposition}

\begin{proof}
Suppose, towards a contradiction, that $\mathrm{P} = \mathrm{NP}$.
Let $L_0 \coloneqq \{1\}$ be the language whose only string is the string $1$ of length one.
Recall its associated structural property $\mathcal{P}_{L_0}$ from Section~\ref{sec:strings}.
It is the class of all finite structures over the vocabulary $\{\mathrm{Succ}, U_0, U_1\}$ that are isomorphic to $\langle 1 \rangle_{s}$.
We show that $\mathcal{P}_{L_0}$ is an $\mathrm{NP}$-complete structural property, and that it is in $\RABzero$.

\emph{$\mathcal{P}_{L_0}$ is an $\mathrm{NP}$-complete structural property.}
Every structure in $\mathcal{P}_{L_0}$ has one element, so it has only one linear order.
With these orders, all structures in $\mathcal{P}_{L_0}$ are isomorphic.
Hence the language $\mathrm{enc}(\mathcal{P}_{L_0})$ consists of one string.
Since $\mathrm{P} = \mathrm{NP}$, every language in $\mathrm{P}$ other than $\emptyset$ and $\{0,1\}^*$ is $\mathrm{NP}$-complete.
The language $\mathrm{enc}(\mathcal{P}_{L_0})$ is of this kind.

\emph{$\mathcal{P}_{L_0}$ is in $\RABzero$.}
The only element of $\langle 1 \rangle_{s}$ is in $U_1$ and not in $U_0$, and the successor relation is empty.
So $\mathcal{P}_{L_0}$ is defined by the first-order sentence
\[
  \exists u\, \bigl( \forall v\, (v = u) \wedge U_1(u) \wedge \neg U_0(u) \wedge \neg \mathrm{Succ}(u,u) \bigr) .
\]
This sentence does not mention a linear order, so it is order-invariant.
Hence $\mathcal{P}_{L_0} \in \RABzero$ by Proposition~\ref{prop:fo-in-constant}.

Since $\mathcal{P}_{L_0}$ is an $\mathrm{NP}$-complete structural property, the assumption gives $\mathrm{parity} \leq^{\mathrm{AB}}_{\mathrm{psp}} \mathcal{P}_{L_0}$.
Then $\mathcal{P}_{L_0} \notin \RABzero$ by Corollary~\ref{cor:method}.
This is a contradiction.
\end{proof}
\section*{Acknowledgements}
We thank Rafa\l{} Stefa\'nski for his contribution to the undecidability result of Section~\ref{sec:undecidable}.
We are grateful to Miko\l{}aj Boja\'nczyk for his valuable comments and suggestions, and for his encouragement to pursue this work.
We also thank Julien Duron for discussions at an early stage of this work, when the model was first formalized.

\bibliographystyle{alpha}
\bibliography{bib}

\end{document}